\documentclass[11pt,letterpaper]{article}

\usepackage{thmtools}
\usepackage{authblk}

\usepackage[T1]{fontenc}
\usepackage{lmodern}
\usepackage[margin=1in,headheight=16pt]{geometry}

\usepackage{amsmath,amssymb,amsthm,mathtools,bm}
\usepackage{microtype,booktabs,longtable,tabularx,array,enumitem,needspace}
\usepackage[dvipsnames]{xcolor}
\usepackage{fancyhdr,graphicx,listings}
\usepackage{tikz}
\usetikzlibrary{arrows.meta,positioning}
\usepackage[colorlinks=true,linkcolor=MidnightBlue,citecolor=MidnightBlue,urlcolor=MidnightBlue]{hyperref}
\usepackage[nameinlink,noabbrev]{cleveref}
\usepackage{natbib}
\usepackage{color-edits}
\usepackage[noend]{algorithm,algpseudocode}
\usepackage{comment}

\allowdisplaybreaks[2]
\setlist{itemsep=2pt,topsep=4pt,leftmargin=*}
\newtheorem{theorem}{Theorem}[section]
\newtheorem{lemma}[theorem]{Lemma}
\newtheorem{claim}[theorem]{Claim}
\newtheorem{proposition}[theorem]{Proposition}
\newtheorem{corollary}[theorem]{Corollary}
\theoremstyle{definition}\newtheorem{definition}[theorem]{Definition}

\newtheorem{fact}[theorem]{Fact}
\newtheorem*{theorem*}{Theorem}
\theoremstyle{remark}\newtheorem{remark}[theorem]{Remark}
\numberwithin{equation}{section}
\newcommand{\E}{\mathbb E}\newcommand{\Prb}{\mathbb P}\newcommand{\Prob}{\mathbb P}
\newcommand{\F}{\mathcal F}
\newcommand{\ind}{\mathbf 1}
\newcommand{\SW}{\operatorname{SW}}

\newcolumntype{P}[1]{>{\raggedright\arraybackslash}p{#1}}
\crefname{claim}{Claim}{Claims}

\newcommand{\feasible}{\mathcal{F}}

\newcommand{\maxSample}{\textsc{MaxSample}}
\newcommand{\learnPrices}{\textsc{LearnedPricesAuction}}
\newcommand{\initializedWFCA}{\textsc{InitializedWFCA}}
\newcommand{\MSGAwelfare}{\SW_{\textsc{MS}}}
\newcommand{\LPAwelfare}{\SW_{\textsc{LPA}}}

\makeatletter
\renewcommand{\ALG@name}{Auction}
\makeatother

\providecommand{\clockname}[1]{\textnormal{\textsc{#1}}}
\providecommand{\Singleton}{\clockname{Singleton}}
\providecommand{\HalfSample}{\clockname{HalfSample}}
\providecommand{\Window}{\clockname{Window}}
\providecommand{\HeadSample}{\clockname{HeadSample}}
\providecommand{\Disjoint}{\clockname{Disjoint}}
\providecommand{\RoutedDisjoint}{\clockname{RoutedDisjoint}}
\providecommand{\FourBranch}{\clockname{FourBranch}}
\providecommand{\Reveal}{\clockname{Reveal}}

\providecommand{\RetainOnly}{\clockname{RetainOnly}}
\providecommand{\GroupScore}{\clockname{GroupScore}}

\newcounter{auction}
\newcounter{auctionline}

\newcommand{\cD}{\mathcal{D}}
\newcommand{\1}{\mathbf{1}}

\addauthor{VG}{red}
\addauthor{josh}{blue}

\title{\textbf{Tight Approximation Bounds for Clock Auctions}\thanks{Partly supported by NSF CAREER award CCF-2047907 and NSF grant CCF-2210502 (Josh Ascher and Vasilis Gkatzelis), NSF grant CCF-2008280 (Daniel Schoepflin and Vasilis Gkatzelis), NSF grant CCF-1954927 and a David and Lucile Packard Fellowship (Aviad Rubinstein).}}

\author[1]{Mahyar Afshinmehr \thanks{mahyar.afshinmehr@cs.ox.ac.uk}}
\author[2]{Josh Ascher \thanks{ja3443@drexel.edu}}
\author[3]{Arash Ashuri\thanks{aashuri@mpi-inf.mpg.de}}
\author[2]{Vasilis Gkatzelis\thanks{gkatz@drexel.edu}}
\author[4]{Pouria Mahmoudkhan \thanks{pouriamksh@gmail.com}}
\author[5]{Aviad Rubinstein \thanks{aviad@cs.stanford.edu}}
\author[6]{Daniel Schoepflin \thanks{danschoepflin@google.com}}

\affil[1]{University of Oxford}
\affil[2]{Drexel University}
\affil[3]{Max Planck Institute for Informatics}
\affil[4]{Independent Researcher}
\affil[5]{Stanford University}
\affil[6]{Google}

\date{}
\begin{document}
\maketitle

\begin{abstract}
Clock auctions are a central object at the interface of algorithm design and
mechanism design. They are attractive in practice because they are \emph{obviously} strategyproof, credible, and
privacy-preserving, but these properties come with an informational restriction: a clock auction learns about a bidder's value only by raising her price, and a bidder
who rejects the price offered to her permanently drops out of the auction, so \emph{learning is destructive}. We ask how much
welfare this restriction costs in the canonical single-parameter setting with downward-closed feasibility constraints. The best previously known upper bound for clock auctions with $n$ bidders was $O(\log n)$, even if the values are drawn i.i.d. from a known distribution, but no super-constant lower bound was known even for randomized prior-free clock auctions. Whether a constant approximation is possible remained the main open question in this line of work.

We settle this question by showing that the worst-case approximation factor for any clock auction is $\Omega\!\left(\frac{\log(n)}{\log\log(n)}\right)$, even in the known i.i.d.\ setting. In fact, this super-constant lower bound extends to \emph{any} auction that is obviously strategyproof. We complement this result with a randomized prior-free clock auction that achieves a matching upper bound. Since plain strategyproofness can be achieved without any welfare loss in this setting, we thereby precisely characterize the welfare cost of making strategyproofness \emph{obvious} in binary single-parameter allocation problems. We also prove tight bounds with respect to alternative parameterizations, yielding a constant approximation for the well-studied class of instances with disjoint maximal feasible sets. Finally, we prove that the approximation of any deterministic prior-free clock auction is $\Omega(\log n)$, matching the best known upper bound.

\end{abstract}
\thispagestyle{empty}
\newpage
\tableofcontents
\thispagestyle{empty}
\clearpage

\setcounter{page}{1}
\section{Introduction}

We study the design of auctions in the canonical family of binary allocation problems with single-parameter bidders. In these problems there is a set $N$ of $n$ bidders competing for some type of service (this ``service'' could take multiple different forms, such as a product they wish to buy, or a flight they need to board) and the auction needs to determine who to serve and how much to charge them for the service. However, due to scarcity or other limitations, it may be infeasible to serve all the bidders. The auctioneer is facing a feasibility constraint $\feasible \subseteq 2^{N}$ and can serve a set $S\subseteq N$ only if $S\in \feasible$. Each bidder $i\in N$ has a private value $v_i$ for receiving the service, and the goal of the auction is to serve some $S\in \feasible$ such that the social welfare, i.e., $\sum_{i\in S}v_i$, is maximized.

A flagship application of this model is radio frequency spectrum auctions: each broadcaster has a private value for receiving a license to broadcast over some frequency, and complex yet publicly known constraints restrict the set of feasible outcomes (e.g., broadcasters that are geographically close cannot broadcast over the same frequency). Apart from the computational obstacles that the auction faces in choosing a feasible subset with good social welfare, it also faces a crucial information obstacle, which is the focus of this paper: since the value $v_i$ of each bidder $i\in N$ is not a priori known to the auction, the bidder can choose to misrepresent it (e.g., by pretending their value is less than $v_i$) if that could increase their utility (e.g., by reducing their payment).

A classic solution for this problem is the \emph{Vickrey-Clarke-Groves} (VCG) auction which is \emph{strategyproof} (SP), i.e., it is a dominant strategy for bidders to report their true value, and it achieves the optimal social welfare. However, despite its theoretical beauty, this auction is very rarely used in practice \cite{lovelyVCG}, partly due to the fact that \emph{i)} it only works if the auctioneer can efficiently compute the optimal solution, a problem that is often computationally intractable, \emph{ii)} it asks the bidders to report their (possibly sensitive) private value information and trust that the auctioneer will not misuse it, and \emph{iii)} its strategyproofness is not obvious to bidders who may be unable to understand a non-trivial mathematical proof (so bidders may misreport their value anyway \cite{KHL1987}).

To address all of these shortcomings, work in economics proposed the class of \emph{deferred-acceptance clock auctions} (henceforth, \emph{clock auctions}) as a very practical solution for this problem \cite{milgrom2020}.
A clock
auction takes place over a sequence of rounds: each bidder is offered a personalized price that
weakly increases over time and if the price exceeds the amount they are willing to pay (i.e., their value), they can
permanently drop out of the auction and pay nothing. These auctions \emph{i)} do not require an exact solution to work, so they are compatible with approximation algorithms, \emph{ii)} they do not ask the bidders to report their values or to trust the designer, and \emph{iii)} they are not just strategyproof: they are \emph{obviously strategyproof} (OSP). 
Over the past several years, the OSP guarantee has been established as the golden standard for strategic simplicity in mechanism design theory, and clock auctions are arguably the most prominent class of OSP mechanisms.
Due to this unique combination of highly appealing properties, clock auctions were also recently used in the 2017 US FCC Incentive Auction to successfully reallocate radio frequency broadcasting licenses at a very large scale (thousands of bidders and billions of dollars in revenue) \cite{fcc}.

However, the multiple benefits of clock auctions come with a restriction: rather than eliciting all values at once, a clock auction learns about each bidder's value only by raising her price, and a bidder who rejects the price offered to them permanently drops out of the auction. Specifically, clock auctions access values only through increasing threshold queries of the form ``is $v_i\ge p$?'', where a negative answer irreversibly removes bidder $i$ from consideration, so \emph{learning is destructive}. How much welfare this costs is an information-theoretic question, independent of computation, much like the competitive ratios of prophet inequalities and
secretary problems.

    For deterministic clock auctions without prior information, earlier work
    showed that no auction guarantees an $O(\log^{1-\varepsilon} n)$-approximation
    for any fixed $\varepsilon>0$~\cite{dutting2017}, while an $O(\log n)$ upper
    bound holds for every downward-closed constraint~\cite{ChristodoulouGkatzelisSchoepflin2022}.
    We strengthen this picture by identifying the exact optimal deterministic
    factor $\Theta(\log n)$ already on a feasibility system consisting of
    two equally sized disjoint maximal feasible sets
    (\Cref{thm:det-disjoint-harmonic}). Yet a uniformly random choice of one of
    these two sets yields a $2$-approximation. The earlier two-block obstruction motivated work on
    randomized and Bayesian clock auctions, culminating in an
    $O(\log\log k)$-approximation, where $k$ is the number of maximal feasible
    sets~\cite{ChristodoulouGkatzelisSchoepflin2022,FeldmanGkatzelisGravinSchoepflin2025}.
    For the wider class of disjoint maximal feasible sets, prior results give
    $O(\log\log n)$, and a constant is possible with i.i.d.\ values within
    each set~\cite{zhang2025}.

For randomized prior-free auctions,
and even for Bayesian auctions with independent priors, the best known lower
bounds were small constants. Proving more is genuinely difficult: any
constraint with few maximal sets is trivially $O(1)$-approximable, so a hard
instance must be combinatorially rich, and the argument must defeat every
adaptive auction, whose price path may depend on the prior, the constraint and
the entire history of exits. Meanwhile, since $k$ can be exponential in $n$,
no upper bound improved on the deterministic $O(\log(n))$ in the worst case.
This left the central open question of the area:

\begin{center}
\emph{Can randomization or prior information allow clock auctions to achieve a constant\\ factor approximation for every downward-closed feasibility constraint?}
\end{center}

\subsection{Our Results}

We settle the approximation ratio of clock auctions for general
downward-closed constraints with matching upper and
lower bounds with respect to both $n$ (the number of bidders) and an alternative structural parameter of
$\mathcal F$. Let $G_1,\dots,G_k$ be the maximal feasible sets and define the
\emph{overlap}
\[
  d \;:=\; \max_{i\in N}\ \bigl|\{\,j : i\in G_j\,\}\bigr| ,
\]
the largest number of maximal feasible sets that share a bidder. Note that this parameter always satisfies
$d\le k$, and $d\le 2^n$.
 
\begin{theorem*}[Upper bound]\label{thm:intro-ub}
For every downward-closed $\mathcal F$ with overlap $d$, there is a prior-free
randomized clock auction whose expected welfare on any value profile achieves an approximation of
\[
  O\!\left(\frac{\log\log(d)}{\log\log\log(d)}\right).
\]
This implies a $O\!\left(\frac{\log\log(k)}{\log\log\log(k)}\right)$ and
$O\!\left(\frac{\log(n)}{\log\log(n)}\right)$-approximation for every
downward-closed $\mathcal F$.
\end{theorem*}

Note that this is the first asymptotic improvement relative to the $O(\log(n))$ approximation guarantee achieved by all previous clock auctions. We complement this result with a tight lower bound.
 
\begin{theorem*}[Lower bound]\label{thm:intro-lb}
There exist downward-closed constraints $\mathcal F$ and a distribution $D$
such that, when all bidders' values are drawn i.i.d.\ from $D$, the expected welfare obtained by any clock auction is an
$\Omega\!\left(\frac{\log\log(k)}{\log\log\log(k)}\right)$-approximation of the expected optimum. This directly implies a lower bound of $\Omega\!\left(\frac{\log\log(d)}{\log\log\log(d)}\right)$, and the same construction also implies a bound of $\Omega\!\left(\frac{\log(n)}{\log\log(n)}\right)$.
This holds even if the auction knows $D$, randomizes, and has unbounded
computation and rounds.  

Moreover, as we demonstrate in Appendix \ref{app:osp:section}, we can extend this impossibility result to \emph{any} OSP mechanism satisfying no-negative-transfers and (ex-post) individual rationality. Since VCG obtains the optimal welfare under plain strategyproofness, we thereby precisely characterize the exact welfare cost of \emph{obvious} strategyproofness in binary single-parameter allocation problems.
\end{theorem*}
 
By Yao's principle, the lower bound also applies to randomized prior-free
auctions. The two theorems therefore pin down the optimal ratio in
\emph{every} model studied in this line of work: prior-free randomized,
Bayesian with correlated priors, Bayesian with independent priors, and
Bayesian with i.i.d.\ priors. In each case the ratio is
$\Theta\!\left(\frac{\log\log(d)}{\log\log\log(d)}\right)$, or $\Theta\!\left(\frac{\log(n)}{\log\log(n)}\right)$ in terms
of $n$. Several consequences follow.
 
\begin{itemize}
  \item \textbf{The answer to the open question is no.} Neither randomization
  nor prior knowledge, not even an i.i.d.\ prior, allows a clock auction to
  achieve a constant approximation. Obvious strategyproofness carries a
  welfare cost that grows with the market size, even in Bayesian
  single-parameter domains. Plain strategyproofness carries no such cost.
  \item \textbf{The worst-case benefit of randomization is exactly a $\Theta(\log\log n)$ factor.}
  Our deterministic lower bound, together with the general $O(\log n)$
  deterministic upper bound~\cite{ChristodoulouGkatzelisSchoepflin2022},
  establishes a tight $\Theta(\log n)$ deterministic approximation factor.
  In contrast, the optimal randomized prior-free factor is
  $\Theta(\log n/\log\log n)$.
  \item \textbf{Randomization helps dramatically when overlap is small.}
  The upper bound gives an $O(1)$-approximation whenever $d=O(1)$,
  regardless of $n$ and of the number of maximal sets $k$. Our bound improves
  on the previous $O(\log\log(k))$ bound~\cite{FeldmanGkatzelisGravinSchoepflin2025} for every $\mathcal F$,
  since $d\le k$. It is exponentially better when maximal sets are numerous but
  rarely overlap. One example is a family whose maximal sets are the blocks of
  a few partitions of the bidders.
\end{itemize}
 
The most prominent class with $d=1$ is disjoint maximal feasible sets. For this
class we design and analyze a dedicated auction with an explicit
constant.
 
\begin{theorem*}[Disjoint maximal feasible sets]\label{thm:intro-disjoint}
For disjoint maximal feasible sets, there is a prior-free randomized clock
auction that achieves a $19$-approximation (\Cref{sec:disjoint} proves a $32$-approximation and \Cref{app:disjoint-nineteen} improves this factor to $19$). In contrast, for every even
$n=2m$, there is a system consisting of two disjoint maximal feasible sets
of size $m$ each whose optimal deterministic prior-free approximation
factor is $\Theta(\log n)$ on the public grid.
\end{theorem*}

The randomized guarantee improves the previous
$O(\log\log n)$ bound~\cite{FeldmanGkatzelisGravinSchoepflin2025} to a constant, matching in
order the guarantee with i.i.d.\ priors~\cite{zhang2025}.
It gives a strong separation with deterministic clock auctions, which cannot beat $\Omega (\log n)$ on this class. 
This separation contrasts with posted-price mechanisms,
which suffer a logarithmic loss on disjoint sets even with an adaptive
order and i.i.d.\ values~\cite{babaioff2007,rubinstein2016}.
The constant upper bound for disjoint maximal feasible sets is also a building block for our general upper bound.

\section{Additional Related Work}

Clock auctions were introduced by \cite{milgrom2020} to handle the problem of reallocating spectrum for television channels. As such, these auctions were initially studied for \textit{procurement}, i.e. cost minimization, as opposed to value maximization. Such auctions have several desirable properties, like obvious strategy proofness (OSP) \cite{li2017} and credibility \cite{akbarpout2020}, which ensures that the auction designer has no incentive to deviate from the announced auction. We also note that earlier, \cite{babaioff2009} introduced a deterministic ascending price clock auction for combinatorial settings, though they did not use the term ``clock auction.'' 

Subsequent works gave improved results on the welfare guarantees of clock auctions. In particular, \cite{dutting2017} gave an $\Omega\left(\log^{1-\varepsilon} n\right)$ lower bound for deterministic clock auctions without any priors, for any $\varepsilon > 0$. Their hardness instance lies in the class of disjoint maximal feasible set systems. We note throughout that this class of set systems has historically posed a large challenge to clock auctions. Moreover, this feasibility constraint has been a challenge beyond clock auctions, for example in general deterministic OSP mechanisms \cite{ferraioli2025} and posted price mechanisms \citep{babaioff2007,rubinstein2016}.  

On the positive side, \cite{ChristodoulouGkatzelisSchoepflin2022} essentially resolve the problem for deterministic auctions by giving a deterministic clock auction with competitive ratio $O\!\left(\log n\right)$ \textit{for any downward closed constraint}. They complement this result by showing that their auction, the water filling clock auction (WFCA), can also be combined with a random sampling auction to achieve competitive ratio $O\!\left(\sqrt{\log k}\right)$, where $k$ is the number of maximal feasible sets. These auctions and their analysis are particularly relevant to our techniques used for disjoint maximal feasible sets. Additionally, they showed that their auction had competitive ratio $O\!\left(\sqrt{\log n}\right)$ on a class of feasibility systems that include disjoint maximal feasible sets, which again, was the instance used in the lower bound of \cite{dutting2017} and has been repeatedly shown to be tough for both clock auctions and general OSP mechanisms. \cite{FeldmanGkatzelisGravinSchoepflin2025} were later able to improve the analysis of this auction to achieve a competitive ratio of $O\!\left(\log \log k\right)$, the best previously known bound. Their analysis makes use of the ``complementarity'' of the subroutines used in the randomized auction of \cite{ChristodoulouGkatzelisSchoepflin2022}, an idea that we also make use of.

Beyond the standard worst-case (or prior-free) setting, clock auctions have also been studied in various Bayesian settings, where the value profiles of the bidders are drawn from distributions. \cite{FeldmanGkatzelisGravinSchoepflin2025} show that when the bidders have values drawn independently from known distributions, there is a \textit{deterministic} clock auction that is $O\left(\log \log k\right)$-competitive for any downward closed constraint. Recently, \cite{zhang2025} gave a clock auction which achieves constant competitive ratio for disjoint maximal feasible set systems when bidders' values within each given maximal feasible set are drawn i.i.d. from a known distribution. 

We also note that clock auctions have been studied for several other problems that are beyond the scope of this work. \cite{gkatzelis2021priorfreeclockauctionsbidders} examines a setting where agents have both values and signals, and the values of bidders are interdependent. \cite{loertscher2020} study a two-sided market version of our problem and prove that their auction is asymptotically optimal.  Clock auctions have also attracted significant attention in the literature on budget-feasible mechanism design, see, e.g., \cite{balkanski2025,Han2025,han2025improved}, since clock auctions achieve state-of-the-art approximation guarantees in this setting.  Recent work has also focused on the beyond-worst-case analysis of clock auctions by studying them through the lens of learning-augmented algorithms and mechanisms \cite{gkatzelis2025}. Some work has also made some initial steps toward extending clock auctions beyond binary settings~\cite{GMR17}.

\section{Technical Overview}

    In this section, we provide a high-level overview of our results.
    We begin in \Cref{sec:disjoint_overview} with a simple
    constant-approximation auction for disjoint maximal feasible sets,
    together with the intuition behind its analysis. This auction is
    simpler than the one presented in \Cref{sec:disjoint}, which achieves
    a better approximation constant.
    
    In \Cref{sec:lb-overview}, we describe our super-constant
    lower-bound construction and explain the main ideas behind its proof.
    We then turn to general downward-closed feasibility constraints.
    First, in \Cref{upper-bound-overview}, we explain how to obtain
    an $O(\log\log d)$-approximation. Next, in
    \Cref{sec:upper-bound-improvement-overview}, we show how to improve
    this guarantee by a factor of $\Theta(\log\log\log d)$,
    obtaining our tight
    $O(\log\log d/\log\log\log d)$-approximation.
    
    Throughout, we let
    $f(\mathbf{v}):=\max_{S\in\mathcal F}v(S)$
    denote the optimal welfare for value profile $\mathbf{v}$.   
    
    The exact order of deterministic hardness of disjoint groups is established
    separately in \Cref{sec:deterministic-disjoint}: on two equally sized
    groups, the optimal deterministic factor is $H_{n/2}=\Theta(\log n)$,
    whereas choosing one group at random is already a $2$-approximation.
    
\subsection{Upper Bound for Disjoint Maximal Feasible Sets}
\label{sec:disjoint_overview}

We first consider the case where the maximal feasible sets
$G_1,\ldots,G_k$ are pairwise disjoint. Our auction combines two
procedures. With probability $1/3$, \Singleton\ raises prices until only
a highest-valued bidder remains, obtaining welfare $V=\max_i v_i$.
Otherwise, we run \GroupScore, which independently constructs a score
for each group and then serves the surviving bidders of the group with
the largest score.

\paragraph{Sampled values and learned prices.}
In \GroupScore, each bidder is sampled with probability $1/4$ and her
value is revealed, so she leaves the auction. For each group $G_j$,
write $X_j$ and $Y_j$ for its sampled and unsampled welfare. An
independent fair coin determines how the group is scored. In the
\emph{learning mode}, its score is $Z_j=X_j/30$; the unsampled bidders
remain active. In the \emph{pricing mode}, we round the sampled values
down to powers of two and use them to draw a price for each unsampled
bidder. A price level is chosen with probability proportional to its
contribution to the rounded sampled welfare. If $R_j$ is the total
revenue from accepted offers, the group's score is $Z_j=R_j/2$.
The auction selects the group of maximum score and serves its
remaining active bidders.

\paragraph{Why the two modes complement each other.}
A large sampled value need not mean large remaining welfare: sampling
may have removed almost all the valuable bidders in the group.
However, the same samples can help us learn useful prices. For example,
consider two bidders with values $8$ and $13$. Sampling both reveals
substantial value but leaves neither available. Sampling exactly one
instead provides a witness for price $8$, which the other bidder can
afford. More generally, pair bidders whose values lie in the same
dyadic interval. If a group has much more welfare than its largest
individual value, many such pairs must exist: leaving at most one
unpaired bidder at each scale loses only a constant multiple of $V$,
because the scales decrease geometrically. Thus, an extremely
misleading sample must capture most of the group's value, while useful
pricing only requires enough pairs to split into sampled witnesses and
unsampled targets.

\paragraph{Why maximizing the scores is safe.}
This intuition is captured by a local tail comparison. For each group,
and every $t>V$, it can be shown that
\[
    \Prb(X_j-6Y_j\ge 12t)\le \Prb(R_j\ge t).
\]
The two probabilities concern different experiments, not the same
realization. To use this comparison after selecting the largest score,
fix the scores of all other groups. A group is selected exactly when
its own score crosses a threshold. Above every threshold at least
$V/2$, the surviving welfare from pricing outcomes compensates for
any overestimate due to learning. Independence across the disjoint
groups therefore gives
\[
    \E[\SW_{\GroupScore}]
       \ge \E[\max_j Z_j]-\frac V2
       \ge \frac{f(v)}{240}-\frac V2.
\]
Finally, the \Singleton\ branch pays for the additive loss: running it
with probability $1/3$ and \GroupScore\ with probability $2/3$ gives
\[
    \E[\SW_{\Disjoint}]
      \ge \frac V3+
          \frac23\left(\frac{f(v)}{240}-\frac V2\right)
      =\frac{f(v)}{360}.
\]

\subsection{Lower Bound Overview}\label{sec:lb-overview}

\paragraph{Learning is destructive.}
A clock auction learns about a bidder by increasing her price. If she accepts, the auction learns a higher lower bound on her value; if she rejects, she exits permanently. Learning is therefore costly: every test risks losing a bidder who could otherwise have been served. Our lower-bound instance makes this tradeoff unavoidable. 

We construct an i.i.d. distribution over values and an independent random feasibility family, and show that some realization of the family lets the full-information optimum collect roughly $L$ times as much welfare as any clock auction, even one that knows the distribution and the entire family.

\paragraph{Values from coin tosses.}
Imagine generating each bidder's value from a private stack of $L$ independent coins, each showing heads with a small probability $\rho$. Starting from the lowest value $y_L=M^{-L}$, each head before the first tail multiplies her value by $M$. Thus bidders with many initial heads are rare but valuable. We call a bidder of value $y_j=M^{-j}$ a member of \emph{tier} $j$: tier~$0$ consists of bidders with all heads and value $1$, while tier~$L$ contains the most common bidders, of value $M^{-L}$.

\begin{figure}[ht]
\centering
\begin{tikzpicture}[
  st/.style={draw,rounded corners,align=center,font=\small,inner sep=5pt,fill=white},
  >=stealth]
\node[st] (s) at (0,0) {active, value known\\ to be at least $y_j$};
\coordinate (m) at (4.1,0);
\node[st,draw=blue!60!black,very thick,fill=blue!10,anchor=west] (h) at (6.9,1.25) {active, value known\\ to be at least $y_{j-1}=M\,y_j$};
\node[st,anchor=west] (t) at (6.9,-1.25) {inactive\\ (her value was $y_j$)};
\draw[thick] (s.east) -- node[above,font=\footnotesize]{offer price $y_{j-1}$} (m);
\fill (m) circle (1.5pt);
\draw[->,thick] (m) -- node[above,sloped,font=\footnotesize]{head, prob.\ $\rho$} (h.west);
\draw[->,thick] (m) -- node[below,sloped,font=\footnotesize]{tail, prob.\ $1-\rho$} (t.west);
\end{tikzpicture}
\caption{A price test. Offering the next price to a bidder reveals her next coin. Her known value grows by the factor $M$ with the small probability $\rho$, and she leaves otherwise. We choose $\rho=a/M$, so on average a test multiplies her known value by the factor $a$.}
\label{fig:test}
\end{figure}
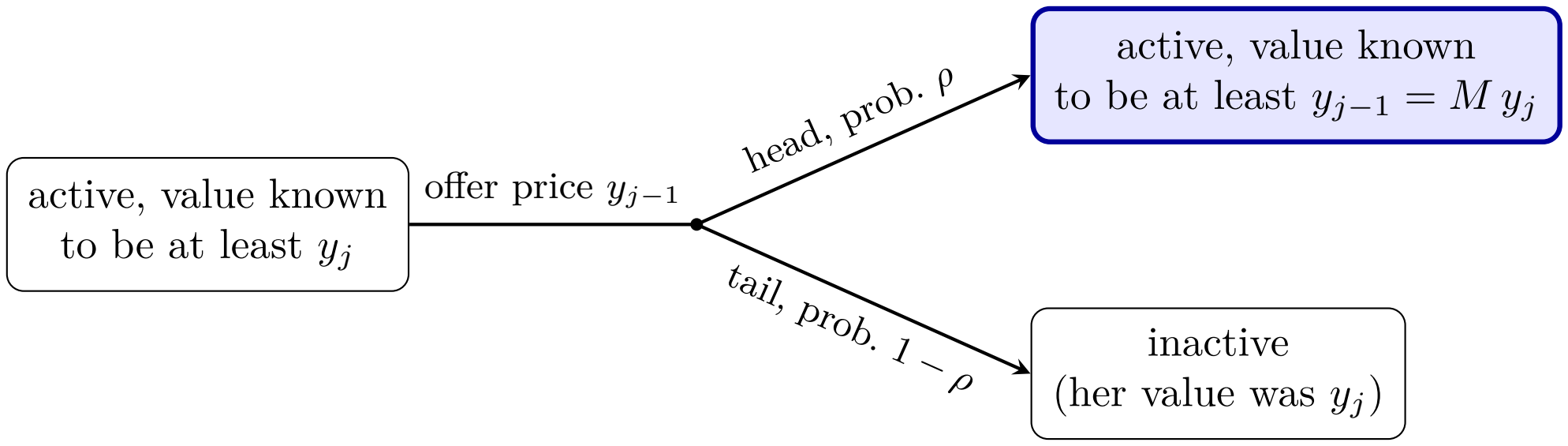

Because values lie in $\{y_0,\ldots,y_L\}$, for the lower-bound analysis it suffices to consider successive price offers at these levels. Conditional on everything observed so far, offering $y_{j-1}$ to an active bidder whose value is known to be at least $y_j$ reveals a fresh coin: with probability $\rho$ she accepts and her known lower bound increases by a factor $M$; otherwise she exits. Although her value is fixed before the auction begins, revealing these coins only when tested is an equivalent way to analyze the auction (Figure~\ref{fig:test}). We set $a:=1/q$ and $\rho:=a/M$, so $M\rho=a$.

\begin{figure}[ht]
\centering
\begin{tikzpicture}[
  club/.style={circle,draw,minimum size=6mm,inner sep=0pt,fill=white},
  good/.style={circle,draw=blue!60!black,very thick,minimum size=6mm,inner sep=0pt,fill=blue!10},
  lab/.style={font=\small}]
\node[good] (R) at (0,0) {};
\node[lab,right=2mm] at (R.east) {root: all bidders};
\foreach \x/\n in {-4.5/a1,-3/a2,-1.5/a3,1.5/a5,3/a6,4.5/a7}
  \node[club] (\n) at (\x,-1.4) {};
\node[good] (a4) at (0,-1.4) {};
\node[lab] at (2.25,-1.4) {$\cdots$};
\foreach \n in {a1,a2,a3,a4,a5,a6,a7} \draw (R) -- (\n);
\foreach \x/\n in {-2.25/b1,-1.5/b2,-0.75/b3,0.75/b5,1.5/b6,2.25/b7}
  \node[club] (\n) at (\x,-2.8) {};
\node[good] (b4) at (0,-2.8) {};
\foreach \n in {b1,b2,b3,b4,b5,b6,b7} \draw (a4) -- (\n);
\draw[dashed] (b4) -- (0,-3.7);
\node[good] (c) at (0,-4.3) {};
\node[lab,right=2mm] at (c.east) {leaf: a feasible set};
\node[lab,align=left,anchor=west] at (3.3,-2.8) {$r$-th split: keeps all\\ of tiers $0,\dots,r-1$};
\end{tikzpicture}
\caption{The hierarchical family. Every club has a huge number of random sub-clubs, each containing every member of its parent independently with a small probability $a$. The highlighted path is the one followed by the optimum: at the $r$-th split it moves to a sub-club that happens to contain every bidder of tiers $0,\dots,r-1$ that it has collected so far.}
\label{fig:tree}
\end{figure}
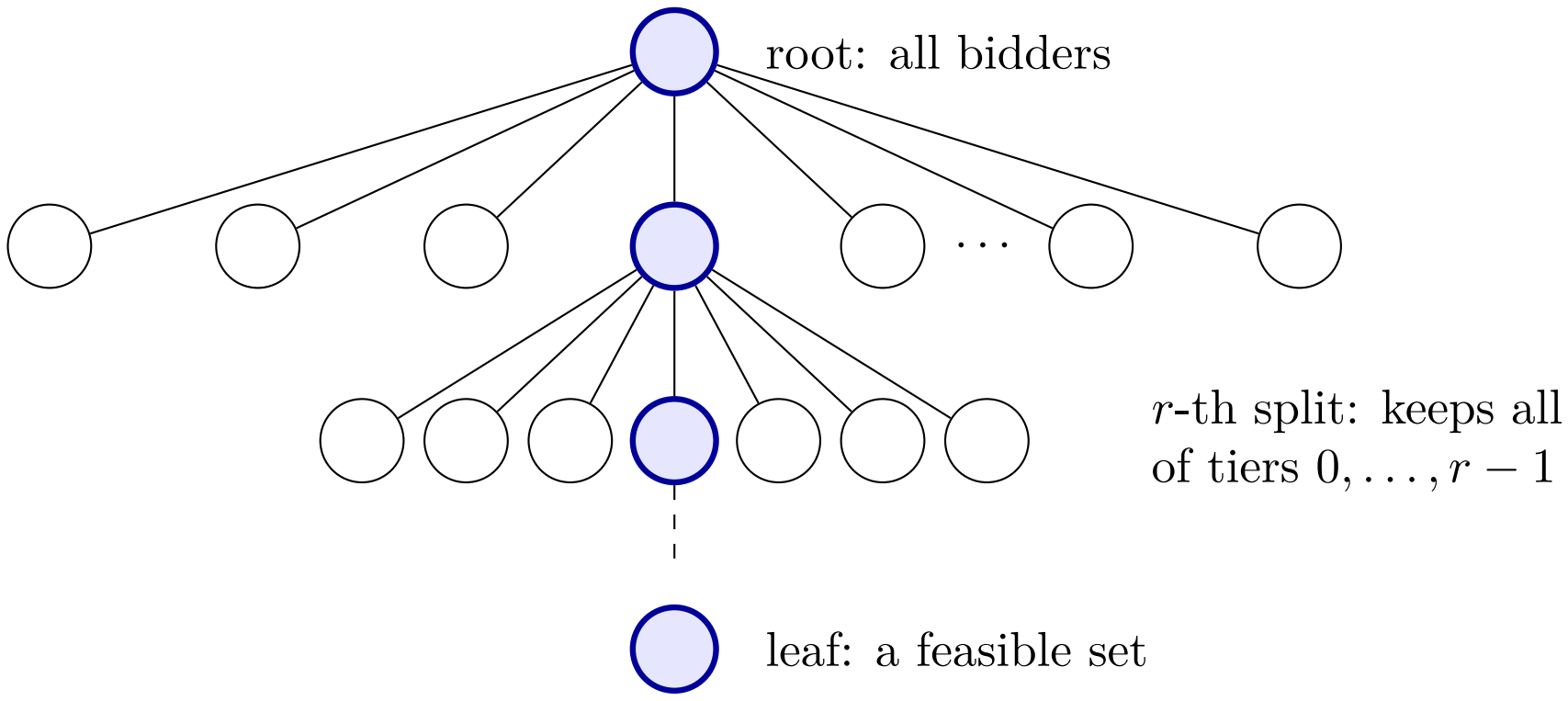

\paragraph{Feasible sets form a family tree.}
Think of the feasible sets as \emph{clubs} in a public family tree. The root club contains all bidders. Every node at depth $r-1$ has $K_r$ children, each formed by independently retaining every member of its parent with probability $a=1/q$. We repeat this for $L$ levels. Only the leaves, and their subsets, are feasible. The entire tree is generated independently of the values and revealed to the auction in advance (\Cref{fig:tree}).

\paragraph{A simplified game.}
To see why $M\rho=a$ matters, consider a game that captures the tradeoff between learning and preserving bidders. The player begins at the root, with every bidder active and a known value lower bound of $y_L$. At each step, she may either test an active bidder at the next price level, or move down one level. A test raises that bidder's known lower bound by a factor $M$ with probability $\rho$, and removes her otherwise. To move from depth $r-1$ to depth $r$, the player is shown $K_r$ independently sampled children of her current club and must choose one, discarding the bidders outside it. The player ultimately serves the bidders remaining in a leaf.

The key comparison is \emph{per bidder}. If her current known lower bound is $p_i$, one price test leaves an expected surviving lower-bound contribution of $\rho Mp_i=ap_i$. A fresh random child also retains her with probability $a$, giving the same expected contribution $ap_i$. These are not equivalent actions: a test reveals information about one bidder, whereas a split affects all bidders, and choosing among $K_r$ children may be much better than taking a random child. Nevertheless, the equality suggests why identifying valuable bidders before choosing a feasible leaf is expensive. This game is only a heuristic: a general clock auction knows the entire tree from the start and need not commit to one path while it learns.

\paragraph{What the optimum gets.}
The full-information optimum can exploit the many children differently. At the root, it identifies the bidders of tier~$0$ and chooses a child containing all of them. It then adds the tier-$1$ bidders present in that child, chooses a child preserving the collected group, and continues in this way. Before tier~$j$ is added, it has passed through $j$ splits selected without using that tier's membership information, so each tier-$j$ bidder survives those splits with probability $a^j$.

Let $B$ denote the target welfare scale of one tier. We choose the population size
\[
    n=B(qM)^L=B\rho^{-L}.
\]
With this normalization, the expected value available when tier $0$ is collected is $B$, and for every tier $j\ge1$ it is $(1-\rho)B$. We call $B$ one \emph{portion}. Thus the optimum can hope to collect one portion from each of the $L+1$ tiers.

Why can it preserve what it has collected? At the $r$-th split, the number of protected bidders is typically of order $BM^{r-1}$. The formal concentration argument ensures it is at most $t_r:=2BM^{r-1}$ except on a negligible event. A fresh child contains all of these bidders with probability at least $q^{-t_r}$. We choose
\[
    K_r=q^{4BM^{r-1}}=q^{2t_r},
\]
so the probability that none of the $K_r$ children contains the group is at most
\[
    (1-q^{-t_r})^{K_r}\le \exp(-q^{t_r}).
\]
Consequently, with high probability the optimum finds a leaf preserving approximately one portion from every tier, yielding welfare at least $LB$ (\Cref{sec:lb-opt}).

\paragraph{What a clock auction gets: the intuition.}
    A clock auction does not know the tiers. For example, to distinguish bidders of tier~$r$ from those of tiers $0,\ldots,r-1$, it must test whether they accept $y_{r-1}$, and almost all bidders tested at cutoff $r$ will exit. On the other hand, without such information it cannot deliberately select a child that preserves the higher-value bidders. At depth $r-1$, a path selected without using tier~$r$ still contains about $(1-\rho)qBM^r$ tier-$r$ bidders, far more than the $O(BM^{r-1})$ bidders that the branching can reliably preserve together. The number $K_r$ of children is sufficient to preserve the relatively small group already identified by the optimum, but not this much larger population in the same way.

    The intuition becomes clearer as $M$ increases.
    Fix $L$ and $q$, and imagine taking $M$ arbitrarily
    large. Since $\rho=1/(qM)$, further price tests
    become increasingly destructive. At the same time,
    each successive tier contains roughly $M$ times as
    many bidders, making it harder to preserve the
    valuable bidders without identifying them first.

    For a rough calculation, imagine an auction that first raises every bidder's price to $y_j$, retaining exactly tiers $0,\ldots,j$, and then follows a path through the first $j$ splits chosen independently of bidder memberships. The expected value remaining at depth $j$, averaged over the random construction, is
    \[
        Ba^j+(1-\rho)B\sum_{s=1}^{j}a^{j-s}
        \le \frac{B}{1-a}.
    \]
    If the remaining bidders can subsequently be protected, this suggests a welfare scale of roughly one portion, compared with the optimum's $L$ portions.

    Thus, for sufficiently large $M$, the simplified
    game suggests that the player can obtain only about
    one portion, whereas the full-information optimum
    collects about $L$ portions. Since $L$ can be
    arbitrarily large, this suggests that no constant
    approximation is possible.
    
    Of course, a real auction may test bidders unevenly, use the public tree to choose favorable children, and change its strategy after every answer. This calculation is an illustration, not an upper bound on such auctions.

\paragraph{The proof overview.}
The intuition above considers relatively simple strategies,
but a clock auction can be much more sophisticated:
it may test different bidders to different depths, adapt
to every answer, and exploit the entire public tree.
Our proof must rule out all such strategies simultaneously.

To do so, we assign each bidder a \emph{credit} at every
node of the tree. At depth $r$, this credit reflects the
welfare the bidder could contribute if required to accept
price $y_r$, given what the auction has learned so far.
If her value is currently known to be at least $y_j$,
we credit her roughly $ay_j$ when $j\le r$.
Otherwise, she must obtain another $j-r$ heads to reach
$y_r$, an event of probability $\rho^{j-r}$, so we credit
her roughly $ay_r\rho^{j-r}$.

We combine these credits into an \emph{account} for each
node, defined as the exponential of the sum of its
bidders' credits minus a small penalty for depth:
\[
    A_S(J)=\exp\left(
        \sum_{i\in S}\ell_r(J_i)-rh
    \right),
\]
where $\ell_r(J_i)$ denotes bidder $i$'s credit at
depth $r$, and $h$ is the penalty per level.
The exact credits are chosen so that these accounts
satisfy three useful properties:
\begin{enumerate}
    \item \emph{Price tests do not increase the expected
    account of a fixed node.} Learning more about a bidder
    risks losing her, and the credits capture this tradeoff.

    \item \emph{A random child typically has a much smaller
    account than its parent.} A high-moment bound controls
    the rare exceptions. Despite the enormous number of
    nodes, with high probability fewer than $n$ nodes
    are exceptional at any possible auction state.

    \item \emph{At a leaf, the credits control conditional
    expected welfare.} Thus, after scaling and restoring
    the depth penalty, the account provides a welfare bound.
\end{enumerate}

\paragraph{One number tracks the auction.}
    We track the accounts of the root and the exceptional
    nodes. Although each fixed node's account does not grow
    in expectation, the auction may shift its attention to
    newly exceptional nodes as it learns. To account for this
    adaptation, we consider the logarithm of the sum of the
    tracked accounts, together with a small reserve assigned
    to active bidders.
    
    Newly exceptional nodes can slightly increase the
    logarithmic account, but each price test removes its
    bidder with high probability, releasing enough reserve
    in expectation to pay for this increase. Consequently,
    the resulting potential does not grow in expectation.
    It starts small and, through the leaf welfare bound,
    shows that every clock auction obtains only about one
    portion, compared with the optimum's $L$ portions.

\paragraph{The resulting bound.}
    The choice $B=L^3$ makes tier fluctuations negligible and provides enough slack to control exceptional nodes uniformly over all auction states. Taking $M=Lq^4$ and fixing $q$ sufficiently large gives $n=L^3(Lq^5)^L$ and therefore $\log n=L\log L+O_q(L)$. The number of maximal feasible sets is at most the number of leaves, $\bar K_L:=\prod_{r=1}^L K_r$, with $\log\log\bar K_L\le L\log L+O_q(L)$. Hence the gap of order $L$ yields lower bounds of order $\log n/\log\log n$ and $\log\log k/\log\log\log k$, respectively. Choosing $q$ and then $L$ sufficiently large makes the leading coefficient arbitrarily close to one.

\subsection{Upper Bound for General Downward-Closed Constraints}\label{upper-bound-overview}

Our auction for downward-closed constraints combines four clock auctions that exploit complementary
structures in the valuation profile.
In this section we start with an easier 
but more intuitive auction that achieves the weaker bound of $O(\log\log(d))$
and we then discuss how to improve this guarantee to get the optimal bound in the next subsection.
The analysis proceeds by progressively restricting the value profiles
not already handled by the preceding auctions.
Our $\RoutedDisjoint$ auction succeeds when many maximal feasible sets are valuable,
Singleton when an individual bidder has substantial value, and
HalfSample when large sampling deviations are sufficiently unlikely.
We then show that if none of these conditions holds, the remaining
profiles must contain a valuable small feasible set.
Our final auction, HeadSample, exploits this structure by learning
an appropriate value window and using calibrated scores to recover
welfare from it.
We describe these ideas in this order.

\paragraph{Exploiting many valuable sets by random routing.}
Our constant-approximation auction for disjoint maximal feasible sets
can also be useful when the maximal feasible sets overlap,
provided sufficiently many of them have substantial welfare.
The \RoutedDisjoint\ auction draws a uniformly random ordering
of all maximal feasible sets and assigns each bidder to the
first set containing her.
This produces disjoint feasible groups $A_j\subseteq G_j$,
using only public membership information, on which we can
run our disjoint-group auction.

The key observation is that when many maximal feasible sets
are valuable, a random ordering allows at least one of them
to retain a substantial fraction of its welfare.
Let $d$ be the maximum number of maximal feasible sets containing
any bidder, 
and suppose that at least $d$ maximal feasible sets
have welfare at least $\alpha f(v)$ for some constant $\alpha>0$.

Fix any collection $H$ of $d$ such sets and let $G_J$ be the
first among them in the random ordering.
Since $G_J$ precedes every other set in $H$, a bidder belonging
to $G_J$ can be assigned elsewhere only if a set outside $H$
containing that bidder appears before $G_J$.
For a bidder $i\in G_j$, where $j\in H$, let $r_i\le d-1$
be the number of such sets outside $H$.
By symmetry of the random ordering,
\[
    \Pr(i\in A_j\mid J=j)
    =\frac{d}{d+r_i}\ge\frac12.
\]
Thus, conditional on being the first valuable set, each group
retains at least half its welfare in expectation.
Since every set in $H$ has welfare at least $\alpha f(v)$,
we obtain
\[
    \E\left[\max_j v(A_j)\right]
    \ge \E[v(A_J)]
    \ge \frac{\alpha f(v)}2.
\]
Consequently, running \RoutedDisjoint\ with probability $1/4$
provides a constant approximation whenever at least $d$
maximal feasible sets have welfare at least $f(v)/5$.
It remains to consider the complementary regime, in which
fewer than $d$ maximal feasible sets have such large welfare.

\paragraph{Singleton Auction.}
We next consider the case in which a single bidder accounts for
a non-negligible fraction of the optimal welfare.
Let $V=\max_i v_i$.
The \Singleton\ auction raises a common clock until only one
bidder remains, obtaining welfare $V$.
By executing it with probability $1/4$, we obtain a constant
approximation whenever $V\ge f(v)/10240$.
Hence, we may restrict attention to profiles satisfying $V<f(v)/10240$.
In this remaining regime, no individual bidder can contribute
substantial welfare on her own, which will allow us to exploit
concentration in the subsequent sampling argument.

\paragraph{Half sampling and selection bias.}
Our next auction, \HalfSample, is a simplification of \maxSample\
that also applies to overlapping feasible sets.
It independently samples each bidder with probability $1/2$,
reveals her value, and selects the maximal feasible set with
the largest sampled welfare, serving only its unsampled bidders.
Unlike \maxSample, revealing sampled values directly allows
the auction to compare overlapping feasible sets, since each
revealed value can be used in evaluating every set containing
that bidder.

For the sample $T$ and each maximal feasible set $G_j$, define
\[
    X_j=v(G_j\cap T),\qquad
    Y_j=v(G_j\setminus T),\qquad
    D_j=X_j-2Y_j.
\]
As before, $X_j$ and $Y_j$ represent the sampled and unsampled
welfare. The deviation $D_j$ measures how much a set is
overrepresented in the sample relative to the welfare it retains.
Here, the deviation is simpler than in \maxSample, since
the auction relies entirely on unsampled bidders for its welfare.

The smallness of $V$ ensures that the sampled welfare of a fixed
optimal set $G_{j^*}$ concentrates around $f(v)/2$.
However, the auction selects the set maximizing sampled welfare,
which may favor a set with an unusually large positive deviation.
Writing $J$ for the selected set, we have
\[
    Y_J=\frac{X_J-D_J}{2}
    \ge\frac{X_{j^*}-\max_jD_j}{2}.
\]
Thus, the auction succeeds whenever the optimal set is
adequately represented in the sample and no feasible set
has an excessively large positive deviation.

In particular, if
\[
    \Pr\left(\max_jD_j\ge\frac{f(v)}5\right)\le\frac12,
\]
then concentration of $X_{j^*}$ implies that \HalfSample\
achieves a constant approximation in expectation.
We therefore execute \HalfSample\ with probability $1/4$
and focus on the complementary regime.

\paragraph{Few valuable sets imply a valuable head.}
Let $m=\lceil\log(8d)\rceil$ and define
\[
    f_m(v)=\max_{\substack{S\in\F\\|S|\le m}}v(S).
\]
Recall that at most $d-1$ maximal feasible sets have value
at least $t=f(v)/5$, yet
$\Pr(\max_j D_j\ge t)>1/2$.
We show that this is possible only if
$f_m(v)\ge f(v)/2560$.

Suppose otherwise that $f_m(v)<t/512$.
Then, even the $m$ highest-valued bidders of any feasible set
contribute little welfare.
Since $D_j$ has negative expectation, a deviation of size $t$
would require an unusually favorable sampling outcome across
many small contributions.
The smallness of $f_m(v)$ allows us to bound the probability
of such an event for any fixed set, giving
\[
    \Pr(D_j\ge t)\le\frac{1}{64d^2}.
\]
Moreover, $D_j\le v(G_j)$, so only the at most $d-1$
valuable sets can exhibit a deviation of size $t$.
A union bound therefore gives
\[
    \Pr(\max_j D_j\ge t)
    \le\frac{d-1}{64d^2}<\frac12,
\]
contradicting our assumption.
Thus $f_m(v)\ge f(v)/2560$, showing that frequent
large deviations among only a few valuable sets
imply the existence of a valuable head.

\paragraph{Learning a valuable window.}
Since $f_m(v)\ge f(v)/2560$, let $O_m$ be a feasible set of
at most $m$ bidders with welfare $f_m(v)$.
Recall also that $V<f(v)/10240$.

Discarding bidders in $O_m$ with value below $V/m$ loses at most $V$, 
leaving $\Omega(f(v))$ welfare in the window $[V/m,V]$.
To learn this window, sample each bidder independently with probability $1/2$ 
and let $g$ be the largest sampled value. 
Fix a bidder with value $V$. With probability $1/2$, 
this bidder is sampled, so $g=V$, 
while every other bidder remains unsampled independently with probability $1/2$. 
Excluding this bidder and values below $V/m$ loses at most $2V$ from $O_m$. 
Thus, the expected welfare remaining in $[g/(4m),g]$ is at least
$(f_m(v)-2V)/4=\Omega(f(v))$.
In \cref{sec:downward-closed}, we use a slightly different mechanism to learn the window.

It remains to design a clock auction that, given a known window $[a,b]$, 
approximates the optimal welfare of feasible heads restricted to that window. 
Crucially, here $b/a=4m$, independently of the original range of bidder values.

\paragraph{Calibrated scores and the window auction.}
We have reduced the problem to a window $[a,b]$ with
$b/a=4m$ that preserves $\Omega(f(v))$ welfare in
expectation. 
Knowing this value window already allows us to
obtain a simple $O(\log(b/a))$-approximation.
To see this, partition the window into
$L=O(\log(b/a))$ dyadic price levels and choose one uniformly
at random.
Offer this price to all remaining bidders and serve a
largest feasible head among those who accept.
For every bidder with value $v_i\in[a,b]$, one of these
prices lies between $v_i/2$ and $v_i$.
Since this price is selected with probability $1/L$,
the expected contribution from any fixed feasible head
is at least a $1/(2L)$ fraction of its welfare.
Thus, with $b/a=4m$ and $m=O(\log(d))$, this simple
procedure already yields an $O(\log\log(d))$-approximation.
Since all the previous branches gave constant approximation ratios,
the combined auction will now also give an $O(\log\log(d))$-approximation.

\subsection{Improving the Upper Bound by a $\log\log\log(d)$ Factor}
\label{sec:upper-bound-improvement-overview}

    Obtaining the additional $\log\log\log(d)$ factor in our
    approximation is a significant technical challenge.
    The purpose of \Window\ is to achieve this improved guarantee.
    Rather than committing to a single randomly chosen price
    scale, we seek to exploit information.
    We now explain how to improve this guarantee by using destructive sampling and screening together.

\paragraph{Using sampling to obtain more informative scores.}
    The main limitation of screening alone is that it does not provide
    a reliable estimate of every bidder's value. A randomly chosen
    price may be much smaller than the bidder's actual value, even
    when the bidder accepts it. If we assign the accepted price as
    her score, then a logarithmic price distribution gives an
    expected score of only $\Theta(v_i/\log(b/a))$ for a bidder
    whose value $v_i$ lies in the window.
    
    Our idea is to improve these scores using destructive sampling.
    For each bidder independently, we perform one of two experiments.
    With probability $2/3$, we screen the bidder by offering a
    logarithmically distributed price, assigning the offered price
    as her score if she accepts. With the remaining probability $1/3$,
    we instead reveal her exact value $v_i$ and assign her the
    deterministic score
    \[
        Z_i=\frac{v_i}{\beta},
    \]
    where $\beta>1$ is a parameter chosen below. The advantage of
    sampling is that we now obtain a score proportional to the
    bidder's actual value with constant probability, rather than
    relying on a randomly offered price to be close to that value.
    The disadvantage is that revealing her value requires her to
    drop out, so this score is not backed by any surviving welfare
    from the sampled bidder herself.
    
\paragraph{Why the sampled scores remain useful.}
    The key observation is that we do not need every score to be
    backed by surviving welfare in the same realization. Instead,
    we only need this property after selecting the feasible set
    with maximum total score.
    
    To understand why this is possible, fix a bidder with value
    $v_i\in[a,b]$. Suppose that we assign her the sampled score
    $v_i/\beta$. Although she leaves the auction in this outcome,
    consider what would have happened had she instead been screened.
    Whenever the offered price lies between $v_i/\beta$ and $v_i$,
    she accepts the offer, remains active, and receives a score
    at least as large as her sampled score. Moreover, the actual
    welfare contributed by this bidder is $v_i$, which can be
    significantly larger than her screening score.
    
    This observation is especially useful because the auction
    selects a feasible set maximizing the sum of the scores.
    Holding the scores of all other bidders fixed, whether bidder
    $i$ belongs to the selected set is determined by whether
    $Z_i$ exceeds some threshold. Consequently, whenever the
    sampled score $v_i/\beta$ would cause her to be selected,
    every larger screening score would also cause her to be
    selected. Hence, we can use the surviving welfare from
    these screening outcomes to compensate for the score assigned
    in the sampling outcome, even though the sampled bidder
    herself is no longer available.

\paragraph{Balancing the two experiments.}
    We choose the screening price from the logarithmic distribution
    on $[a/\beta,b]$, with density proportional to $1/p$. 
    Extending the screening distribution to $[a/\beta,b]$ ensures that $[v/\beta,v]$ lies in its support for every
    $v\in[a,b]$.
    Let
    $\ell=\log\left(\frac{\beta b}{a}\right).$
        
    Including the probability $2/3$ of choosing screening, the
    expected surplus of surviving welfare over score contributed
    by screening prices in $[v_i/\beta,v_i]$ is
    \[
    \begin{aligned}
        \frac{2}{3\ell}
        \int_{v_i/\beta}^{v_i}
            \frac{v_i-p}{p}\,dp
        &=
        \frac{2v_i}{3\ell}
        \left(\log\beta-1+\frac1\beta\right).
    \end{aligned}
    \]
    This is precisely the surplus that can compensate for loss for the
    sampled score, whose expected contribution is
    $v_i/(3\beta)$. In order to cancel their effects together,
    we choose $\beta$ to satisfy
    \[
        \beta\log\beta-\beta+1=\log(b/a).
    \]
    
    This gives the threshold-balance property: writing $A_i$
    for the indicator that bidder $i$ remains active after her
    experiment, for every $t\ge0$ we have
    \[
        \mathbb E\left[
            v_iA_i\mathbf 1_{\{Z_i\ge t\}}
        \right]
        \ge
        \mathbb E\left[
            Z_i\mathbf 1_{\{Z_i\ge t\}}
        \right].
    \]

    \paragraph{Where the improvement comes from.}
    The advantage of the construction is now clear. 
    By adding the sampling experiment, we guarantee
    $\mathbb E[Z_i]\ge\frac{v_i}{3\beta},$
    simply because sampling occurs with probability $1/3$.
    The threshold-balance argument ensures that these larger
    expected scores can still be used to select a feasible set
    without overestimating its expected surviving welfare.
    
    In particular, writing
    $u_i=\min\{v_i,b\}\mathbf 1_{\{v_i\ge a\}}$
    for the values restricted to the window, independence of
    the bidder experiments, threshold balance, and Jensen's
    inequality imply
    \[
        \mathbb E[\mathrm{SW}]
        \ge \mathbb E[f_m(Z)]
        \ge f_m(\mathbb E[Z])
        \ge \frac{f_m(u)}{3\beta}.
    \]
    
    To see the improvement, let $L=\log(b/a)$. Screening alone
    incurs a factor of order $L$, whereas our construction
    incurs a factor of order $\beta$. The defining equation
    of $\beta$ gives
    \[
        \beta=\Theta\left(\frac{L}{\log L}\right).
    \]
    Intuitively, screening prices within a factor $\beta$ of
    a bidder's value occur with probability of order
    $\log\beta/L$. Such outcomes provide enough surviving
    welfare to support a sampled score of order $v_i/\beta$.
    Balancing these quantities gives
    $\beta\log\beta=\Theta(L)$.
    
    Thus, sampling improves the approximation by a factor of
    order $\log L$. Since in our application
    $L=\Theta(\log\log d)$, the improvement is precisely
    a factor of $\Theta(\log\log\log d)$, yielding
    \[
        O\left(\frac{\log\log d}{\log\log\log d}\right).
    \]

\paragraph{Combining the branches.}
    The cases above are exhaustive.  
    Since the combined auction chooses each branch with
    probability $1/4$, the formal bounds yield
    \[
        \E[\mathrm{SW}]\ge\frac{f(v)}{O(\beta_m)},
        \qquad
        \beta_m\log\beta_m-\beta_m+1=\log(4m).
    \]
    With $m=\lceil\log(8d)\rceil$, the approximation factor is
    $O\!\left(\frac{\log\log(d)}{\log\log\log(d)}\right)$.

\section{Preliminaries}\label{sec:prelim}

    We consider a canonical single-parameter auction setting where an auctioneer aims to provide a service among
    a finite set $N=[n]$ of bidders. Bidder $i$ has a
    private value $v_i\in\mathbb{R}_{\ge 0}$ for being served, and we
    write $\mathbf{v}=(v_1,\ldots,v_n)$ for the valuation profile. For a
    set $S\subseteq N$, we denote the utilitarian social welfare of $S$ by
    \[
    v(S):=\sum_{i\in S}v_i.
    \]
    When there is no ambiguity, we suppress boldface and write $v$ instead of $\mathbf{v}$ for
    the valuation profile.
    
    Feasibility is described by a nonempty downward-closed family
    $\mathcal F\subseteq 2^N$: if a set $S\subseteq N$ is feasible, i.e., $S\in\mathcal F$, and $T\subseteq S$,
    then $T\in\mathcal F$. We assume without loss of generality that
    $\{i\}\in\mathcal F$ for every bidder $i$, since we can remove all bidders that can
    never be served before the auction starts.
    
    Let $G_1,\ldots,G_k$ be the distinct maximal sets of $\mathcal F$.
    For each bidder $i$, define
    \[
    \Gamma_i=\{j\in[k]:i\in G_j\},
    \qquad
    d=\max_{i\in N} |\Gamma_i|.
    \]
    Thus, $k$ denotes the number of maximal feasible sets, while $d$
    measures their maximum overlap at a bidder. Since values are
    nonnegative and $\mathcal F$ is downward closed, the first-best
    welfare at profile $\mathbf{v}$ is
    \begin{equation}\label{eq:first-best}
    f(\mathbf{v})
    :=\max_{S\in\mathcal F}v(S)
    =\max_{j\in[k]}v(G_j).
    \end{equation}

    In particular, we restrict attention to mechanisms satisfying the two natural economic desiderata of  \emph{no-negative-transfers} and (ex-post) \emph{individual rationality}.  An auction mechanism $\mathcal{M}$ producing allocation vector $\mathbf{x}(\mathbf{v})$ and payment vector $\mathbf{p}(\mathbf{v})$ on valuation profile $\mathbf{v}$ satisfies no-negative-transfers if for all bidders $i \in N$ and all profiles $\mathbf{v}$ we have $p_i(\mathbf{v}) \geq 0$,
    i.e., no bidder receives money from the auction.  The mechanism $\mathcal{M}$ satisfies individual rationality if for all $i \in N$ and all profiles $\mathbf{v}$ we have that $v_ix_i(\mathbf{v}) - p_i(\mathbf{v}) \geq 0$,
    i.e., no truthful bidder can receive negative utility (and, hence, no bidder is ever harmed by participating in the mechanism).  Clock auctions, which we define formally in the next paragraph, satisfy individual rationality and no-negative-transfers by design.

    \paragraph{Clock auctions.}
    A clock auction starts with every bidder active at price $0$. At any
    point, the auction may offer an active bidder $i$ a price $p$ that is
    at least her previous offer. Bidder $i$ accepts exactly when
    $v_i\ge p$. An accepting bidder remains active, whereas a rejecting
    bidder exits permanently. Prices may be raised adaptively as a
    function of the public random seed and the observed
    acceptance/rejection history, and prices of other bidders may remain
    frozen.
    
    The auction terminates with a feasible set of active bidders, all of
    whom are served. In particular, an active bidder who is not intended
    to be served must be removed through an actual price increase that she
    rejects; bidders cannot be silently deleted or reinstated after
    rejection. Winners pay their last accepted prices, while non-winners
    pay zero.

    For the prior-free upper bounds in \Cref{sec:downward-closed,sec:disjoint},
    we assume that bidder values lie on a public grid,
    $v_i\in\delta\mathbb Z_{\ge0}$ for a public $\delta>0$.
    Every value is finite, but no public upper bound is assumed.
    From a current accepted price $q$, the next grid offer is
    $\delta(\lfloor q/\delta\rfloor+1)$.
    This discretization is purely for ease of exposition.
    All our auctions and their approximation guarantees also extend
    to continuous clock prices.
    
    We use two convenient clock operations.
    $\textsc{Reveal}(i)$ makes successive grid offers to bidder $i$
    until rejection, thereby learning $v_i$ and permanently removing
    the bidder.
    $\textsc{RetainOnly}(S)$ freezes the active bidders in $S$ and
    raises the prices of all other active bidders until they exit,
    without using the values revealed by those exits.
    All ties are broken according to fixed public rules.
    A non-terminating deviation receives no service and makes no payment.
    
    We analyze the formal execution of a clock until its specified output.
    If the model instead requires the auction to stop as soon as its active
    set becomes feasible, we impose that check before every offer. Every
    eventual winner of the formal continuation is still active at such an
    earlier stopping time, so this modification can only increase welfare;
    all welfare guarantees below therefore continue to hold.
    
    For a clock auction $\pi$, a valuation profile $\mathbf{v}$, and
    public random seed $\omega$, let
    $W_\pi(\mathbf{v};\omega)\in\mathcal F$ denote the terminal winner set
    and define its welfare by
    \[
    \operatorname{SW}_\pi(\mathbf{v};\omega)
    :=\sum_{i\in W_\pi(\mathbf{v};\omega)} v_i .
    \]
    We evaluate clocks only through welfare; offered prices are used to
    acquire information and determine which bidders remain available.
    
    \paragraph{Prior-free and Bayesian guarantees.}
    A randomized clock auction is \emph{prior-free} if its rule does not
    depend on a distribution over values. We say that it is a
    $C$-approximation if, for every valuation profile $\mathbf{v}$,
    \begin{equation}\label{eq:prior-free-approx}
    \mathbb E_\omega\!\left[
    \operatorname{SW}_\pi(\mathbf{v};\omega)
    \right]
    \ge \frac{f(\mathbf{v})}{C},
    \end{equation}
    where the expectation is only over the auction's internal randomness.

    In the Bayesian model, the valuation vector
    $\mathbf{X}=(X_1,\ldots,X_n)$ is drawn from a known joint distribution
    $\mathcal D$ over $\mathbb R_{\ge0}^N$. Unless explicitly stated
    otherwise, $\mathcal D$ may contain arbitrary correlation. We use
    \[
    \operatorname{FB}(\mathcal F,\mathcal D)
    :=\mathbb E_{\mathbf{X}\sim\mathcal D}[f(\mathbf{X})]
    \]
    for the expected first-best welfare. A (possibly randomized) clock auction
    $\pi$ is a $C$-approximation for $\mathcal D$ if
    \begin{equation}\label{eq:bayesian-approx}
    \mathbb E_{\mathbf{X}\sim\mathcal D,\omega}
    \!\left[
    \operatorname{SW}_\pi(\mathbf{X};\omega)
    \right]
    \ge
    \frac{\operatorname{FB}(\mathcal F,\mathcal D)}{C}.
    \end{equation}
    We write
    \[
    \operatorname{CB}(\mathcal F,\mathcal D)
    :=
    \sup_{\pi}
    \mathbb E_{\mathbf{X}\sim\mathcal D,\omega}
    \!\left[
    \operatorname{SW}_\pi(\mathbf{X};\omega)
    \right]
    \]
    for the optimal Bayesian welfare achievable by a clock auction.
    The supremum ranges over all adaptive randomized clocks satisfying
    the rules above. Randomization does not improve Bayesian welfare
    for a fixed prior: fixing the public random seed yields a
    deterministic clock, and the expected welfare of a randomized
    clock is an average of the expected welfares of these deterministic
    clocks. Thus, the supremum is unchanged if we restrict attention
    to deterministic clocks.
    
    If $D$ has finite support, this supremum is attained. Indeed,
    write $\operatorname{supp}(D)=
    \{\mathbf v^1,\ldots,\mathbf v^K\}$.
    Each deterministic clock $\pi$ induces a tuple of feasible
    winning sets
    \[
        \bigl(W_\pi(\mathbf v^1),\ldots,
              W_\pi(\mathbf v^K)\bigr)\in\mathcal F^K.
    \]
    Since $\mathcal F^K$ is finite, only finitely many expected-welfare
    values are achievable by deterministic clocks. The largest
    achievable value is therefore attained by a deterministic clock,
    and randomization cannot improve upon it.

    Throughout, $\mathbf{1}_E$ denotes the indicator of event $E$, and
    expectations and probabilities are taken over all random variables
    displayed in the corresponding subscript.
    All logarithms are natural.

\section{Disjoint Maximal Feasible Sets}\label{sec:disjoint}
    
    We first consider the special case in which the maximal feasible sets are pairwise disjoint. 
    As we noted above, this feasibility constraint has received
    significant attention for clock auctions, OSP mechanisms, and prophet inequalities. 
    Despite its simple structure, previous work has noted that this class of constraints provides hard instances 
    for many classes of auctions and mechanisms.
    
    In this setting, the bidders are partitioned into publicly known, 
    pairwise disjoint groups $G_1,\ldots,G_k$, 
    and a set of bidders is feasible if and only if it is contained in one group. 
    For a set $S$ of bidders, let $v(S)=\sum_{i\in S}v_i$ denote its total value. 
    Thus $v(G_j)$ is the welfare of serving all of $G_j$, 
    and the optimal welfare is $f(v)=\max_{j\in[k]}v(G_j)$. The main result of this section is a randomized clock auction that achieves a
    $19$-approximation of this optimal welfare. \Cref{thm:disjoint-main} proves a $32$-approximation for the auction and parameters stated below, and \Cref{app:disjoint-nineteen} shows how we can tweak our parameters and analysis to reduce this approximation ratio to $19$. 
    
    Our auction, $\Disjoint$, runs one of two auctions, each with probability $1/2$. 
    Both auctions start by sampling bidders at random, and the key distinction between them is how they use their samples. 
    In \maxSample, the sampled bidders compete in a clock auction, 
    and their willingness to remain active determines which group is selected. 
    The unsampled bidders, by contrast, are never asked to raise their prices and remain available for the final allocation. 
    This identifies a group with the largest sampled welfare, 
    but the competition between the groups may cause many sampled bidders of this group to drop out. 
    In \learnPrices, the sampled bidders instead reveal their values,
    which are used to learn which price levels contribute substantially to the welfare of each group. 
    These prices are then offered to the unsampled bidders,
    after which a clock auction that preserves the revenue of the accepted offers,
    \initializedWFCA, determines the winning group. 
    This second auction is designed to recover welfare in the situations where the first one performs poorly. 
    We describe the two auctions in turn in \Cref{sec:max-sample} and \Cref{sec:learned-prices} and then present the guarantee of the main combined auction in \Cref{sec:combined-auction}.

\subsection{Max Sample}\label{sec:max-sample}

The objective of \maxSample\ is to select a group with the largest total value
among its sampled bidders, while retaining as much welfare as possible from the
selected group. The auction samples each bidder independently with probability
$3/8$. Only the sampled bidders participate in the competition between the
groups; the unsampled bidders remain active at price $0$ throughout. For the
sample $T$ and a group $G_j$ write
$$
X_j=\sum_{i\in G_j\cap T}v_i,\qquad
Y_j=\sum_{i\in G_j\setminus T}v_i,\qquad
U_j=\max_{i\in G_j\cap T}v_i,
$$
where $U_j=0$ if $G_j\cap T=\varnothing$. Here, $X_j$ is the sampled welfare of
$G_j$, $Y_j$ is its unsampled welfare, and $U_j$ is the largest value among its
sampled bidders.

For each group $G_j$, the auction maintains a common price $a_j$ for the active
sampled bidders of $G_j$, whose set we denote by $A_j$. It also keeps track of
the total value $L_j$ of the sampled bidders of $G_j$ who have already dropped
out. A bidder drops out exactly when the price passes her value, so her value
is known at that moment. Together, these quantities define the running total
of $G_j$, $C_j=L_j+a_j|A_j|.$ In words, $C_j$ is a lower bound on the welfare of sampled bidders in group $G_j$.

Since the active sampled bidders of $G_j$ are exactly those whose value is at
least $a_j$, the running total is the sum of the sampled values of $G_j$, capped
at the current price:
\begin{equation}\label{eq:running-total}
C_j=\sum_{i\in G_j\cap T}\min\{v_i,a_j\}.
\end{equation}
In particular, $C_j$ increases with $a_j$, never exceeds $X_j$, and
reaches $X_j$ when the last sampled bidder of $G_j$ drops out.

The auction repeatedly raises the price of a group with the smallest running
total. As its price increases, some of its sampled bidders may drop out, while
its running total keeps increasing. If the last sampled bidder of the group
drops out, the group is eliminated. Otherwise, when its running total overtakes
that of another group, the auction switches to the group with the smallest
running total. This process continues until only one group with active sampled
bidders remains, and the auction then serves the active bidders of this group.

One can think of this procedure as progressively revealing the sampled welfare
of each group. Because the auction always advances a group with the smallest
running total, a group can be eliminated only when every other participating
group has at least its sampled welfare. Consequently, the surviving group
maximizes the sampled welfare. Identifying this group does not require keeping
all of its sampled bidders, and some of them may have dropped out during the
competition. Nevertheless, two sources of welfare remain available: all
unsampled bidders of the winning group, who have faced price $0$ throughout,
and its highest-valued sampled bidder, who is the last sampled bidder of the
group to drop out because all of them face the same price. These two
contributions form the guarantee of \maxSample.

\begin{algorithm}[ht]
\caption{\maxSample}
\label{alg:maxSample}
\begin{algorithmic}[1]
\Require All bidders active at price 0.
\State $T \gets \emptyset$
\State \textbf{for each} $i\in N$, independently with probability $3/8$ \textbf{do} $T\leftarrow T\cup\{i\}$  
\Comment{no offers are made}
\For{$j\in[k]$}
    \State $A_j\gets T\cap G_j$
    \State $a_j\gets 0$, $L_j\gets 0$,
           $C_j\gets L_j+a_j|A_j|$
\EndFor
\State $\mathcal{G}\gets\{j:A_j\neq\emptyset\}$

\While{$|\mathcal{G}|>1$}
    \State Choose $j'\in\arg\min_{j\in\mathcal{G}}C_j$,
           breaking ties in a fixed order.
    \State $a_{j'}\gets a_{j'}+\delta$
    \State $E\gets\{i\in A_{j'}:
           i\text{ rejects the new price}\}$
    \State $L_{j'}\gets L_{j'}+\left(a_{j'}-\delta\right)|E|$
    \State $A_{j'}\gets A_{j'}\setminus E$
    \State $C_{j'}\gets L_{j'}+a_{j'}|A_{j'}|$
    \If{$A_{j'}=\emptyset$}
        \State $\mathcal{G}\gets\mathcal{G}\setminus\{j'\}$
    \EndIf
\EndWhile

\If{$\mathcal{G}\neq\emptyset$}
    \State Let $j$ be the unique element of $\mathcal{G}$.
    \State $\RetainOnly(G_j)$
\Else
    \State $\RetainOnly(G_1)$ \Comment{serve fixed group when no bidders sampled}
\EndIf
\end{algorithmic}
\end{algorithm}

Let $\MSGAwelfare$ be the welfare of \maxSample. Its guarantee is the
following.

\begin{lemma}[Guarantee of \maxSample]\label{lemma: max sample guarantee}
The group $G_J$ served by Auction~\ref{alg:maxSample} satisfies
$X_J=\max_jX_j$ and
$$
\MSGAwelfare\ge Y_J+U_J.
$$
\end{lemma}

\begin{proof}
If $T=\emptyset$, then $X_j=U_j=0$ for every group, and the auction
serves all bidders in $G_J$. Both claims follow immediately.
Henceforth, assume $T\neq\emptyset$, so the auction terminates with
$\mathcal G=\{J\}$.

We first show that $J$ maximizes sampled welfare. Consider any group
$j'$ that is eliminated. Since the auction raises a group's price only
while its running total is minimum, immediately before the elimination
we have $C_{j'}\le C_j$ for every other participating group $j$.
Moreover, the last sampled bidders of $G_{j'}$ have just exited, so
$C_{j'}=X_{j'}$. Together with $C_j\le X_j$
from~\eqref{eq:running-total}, this gives
$$
    X_{j'}=C_{j'}\le C_j\le X_j
    \qquad
    \text{for every }j\in\mathcal G\setminus\{j'\}.
$$
Thus, whenever a group is eliminated, its sampled welfare is no
greater than that of any remaining group. Every group $j\neq J$
either never participates, in which case $X_j=0$, or is eliminated
while $J$ is still participating. Consequently,
$X_J=\max_j X_j$.

It remains to bound the welfare of the selected group. All unsampled
bidders in $G_J$ remain at price zero and are therefore served,
contributing $Y_J$. Furthermore, $A_J\neq\emptyset$ at termination.
Since all sampled bidders in $G_J$ face the same non-decreasing price,
a highest-valued sampled bidder can only exit after all bidders
with smaller values. Hence at least one sampled bidder of value
$U_J$ remains active and is served. Therefore, $\MSGAwelfare\ge Y_J+U_J.$
\end{proof}

\subsection{Learned Prices}\label{sec:learned-prices}

As mentioned above, the idea of \learnPrices\ is to use the sampled bidders to construct a distribution over each group's values. To construct this distribution, we round values down to powers
of two. Define the dyadic rounding function
\begin{equation}
    q(v):=
    \begin{cases}
        2^{\lfloor\log_2 v\rfloor}, & v>0,\\
        0, & v=0.
    \end{cases}
    \label{eq:rounded-prices}
\end{equation}
The auction independently samples each bidder with probability
$\sigma=1/4$ and reveals the values of the sampled bidders.
Let $T$ denote the resulting sample. For each group $G_j$, define
its rounded sampled welfare by
\begin{equation}
    W_j:=\sum_{i\in T\cap G_j}q(v_i).
    \label{eq:price-dist-sum}
\end{equation}
For each $r\in\mathbb{Z}$, let
\begin{equation}
    c_{j,r}:=
    \left|\left\{
        i\in T\cap G_j:q(v_i)=2^r
    \right\}\right|
    \label{eq:price-counts}
\end{equation}
be the number of sampled bidders whose values round down to $2^r$.

If $W_j>0$, the auction independently offers each unsampled bidder
in $G_j$ a price $2^r$ with probability
\begin{equation}
    p_{j,r}:=\frac{c_{j,r}2^r}{W_j}.
    \label{eq:price-probabilities}
\end{equation}
These probabilities sum to $1$, and each price level is selected with
probability proportional to its contribution to the rounded sampled welfare.
This weighting captures both the number of sampled bidders at a given value
scale and the magnitude of their values. Bidders who accept their offers remain
active at their accepted prices, and bidders who reject them drop out. If
$W_j=0$, the unsampled bidders of $G_j$ instead remain active at price $0$.
Finally, the auction runs \initializedWFCA\ on the active bidders, starting from
their accepted prices.

\begin{algorithm}[ht]
\caption{\learnPrices}
\label{alg:learnedPrices}
\begin{algorithmic}[1]
\Require All bidders active at price 0.
\State $T\gets\varnothing$ \Comment{sampled bidders}
\For{each bidder $i$ with probability $1/4$}
    \State $v_i\gets\Reveal(i)$; $T\gets T\cup\{i\}$
\EndFor

\For{$j\in[k]$}
    \State Let $W_j$ be as described in Equations~\eqref{eq:rounded-prices} and \eqref{eq:price-dist-sum}.
    \State \textbf{if} $W_j=0$ \textbf{then} $A_j\gets G_j \setminus T$, $p_i\gets 0$ for all $i\in G_j \setminus T$
        and continue the loop.
    \State $A_j\gets\varnothing$
    \For{each bidder $i\in G_j\setminus T$}
        \State Let $p_{j,r}$ be as described in Equations~\eqref{eq:price-counts} and \eqref{eq:price-probabilities}.
        \State Draw $r$ with probability $p_{j,r}$ and offer $2^r$ to $i$
        \If{bidder $i$ accepts}
            \State $A_j\gets A_j\cup\{i\}$
            \State $p_i\gets 2^r$
        \EndIf
    \EndFor
\EndFor

\State Run Auction~\ref{alg:WFCA} with active bidders
$A=\bigcup_{j\in[k]}A_j$ and prices $(p_i)_{i\in A}$.
\end{algorithmic}
\end{algorithm}

The offers of \learnPrices\ may leave active bidders in several groups. The
purpose of \initializedWFCA\ is to resolve this infeasibility while preserving
the revenue guaranteed by the accepted prices. For the current active set $A$
and the current prices $(p_i)_{i\in A}$, the current revenue of a group $G_j$ is
$\sum_{i\in A\cap G_j}p_i$. At each step, the auction protects a group with the
largest current revenue. The prices of the bidders in this group remain fixed,
while the lowest prices outside the protected group are advanced to the next grid point. Bidders who reject their updated prices drop out, and the
protected group may change as the auction progresses. The process terminates
when the remaining bidders form a feasible set, that is, when they all belong
to one group. 

The key property is that the maximum current group revenue cannot decrease over a complete outer-loop iteration. 
A group attaining this maximum is always protected, so its revenue remains
unchanged until another group potentially overtakes it. 
Consequently, the final welfare is at least the maximum group revenue at the beginning of the auction.
Moreover, the final welfare is at least the value of every bidder initially active in the auction. 
Indeed, such a bidder either survives and contributes
her value to the allocation, or drops out at the first price that exceeds her value, in which case her last accepted price is her value. 
In the latter case, the revenue of the protected group is at least her current
price, and this revenue guarantee is preserved until termination. 
We formalize both properties in Lemma~\ref{lemma: rev protection}.

\begin{algorithm}[ht]
\caption{\initializedWFCA}
\label{alg:WFCA}
\begin{algorithmic}[1]
\Require Active bidders $A$ and current prices $(p_i)_{i\in A}$.
\While{$A$ is infeasible}
    \State Choose
    $j'\in\arg\max_{j\in[k]}\sum_{i\in A \cap G_j}p_i$.
    \Comment{protected group}
    \State $\ell\gets\min_{i\in A\setminus G_{j'}}p_i$
    \For{each $i\in A\setminus G_{j'}$ with $p_i=\ell$}
        \State $p_i\gets \delta \left\lfloor p_i/\delta\right\rfloor+\delta$
        \If{$i$ rejects the updated price}
            \State $A\gets A\setminus\{i\}$
        \EndIf
    \EndFor
\EndWhile
\State Serve all bidders in $A$.
\end{algorithmic}
\end{algorithm}

Let $\LPAwelfare$ be the welfare of \learnPrices. To state its guarantee, let
$A$ and $(p_i)_{i\in A}$ be the active set and the prices at the start of
Auction~\ref{alg:WFCA}, that is, immediately after the offers of
\learnPrices. For every group $G_j$ let
$$
Z_j=\sum_{i\in A\cap G_j}p_i,\qquad
R_j=\max\Bigl\{Z_j,\ \max_{i\in A\cap G_j}v_i\Bigr\},\qquad
V_j=\max_{i\in G_j}v_i,
$$
where a maximum over the empty set is $0$. Here, $Z_j$ is the accepted-price
revenue of $G_j$, and $R_j$ is the larger of this revenue and the largest value
of an active bidder of $G_j$. Finally, $V_j$ is the largest value in $G_j$.

\begin{lemma}[Guarantee of \learnPrices]\label{lemma: rev protection}
Auction~\ref{alg:learnedPrices} satisfies $\LPAwelfare\ge\max_jR_j$. Moreover,
$\Pr(R_j\ge V_j)\ge3/4$ for every group $G_j$.
\end{lemma}

\begin{proof}
Every bidder who is active during Auction~\ref{alg:WFCA} has accepted her
current price, so $p_i\le v_i$. We first show that the maximum current group
revenue never decreases. In each iteration of the loop, the protected group
$G_{j'}$ attains this maximum. Its bidders receive no offers, so its revenue
does not change during the iteration, and the maximum after the iteration is at
least its revenue. When the auction stops, all active bidders belong to a
single group, so the maximum current group revenue equals $\sum_{i\in A}p_i$,
where $A$ and the prices are now taken at the end. Since the  maximum group revenue at the beginning of \initializedWFCA\ is exactly $\max_j Z_j$, the final welfare
satisfies
$$
\sum_{i\in A}v_i\ \ge\ \sum_{i\in A}p_i\ \ge\ \max_jZ_j.
$$

Next, let $i$ be a bidder who is active at the start of
Auction~\ref{alg:WFCA}. If she is still active at the end, she is served, and
the final welfare is at least $v_i$. Otherwise, consider the iteration of the outer while-loop in which she rejects. Since values lie on the $\delta$-grid and offers advance to the next grid point, her last accepted price equals $v_i$. This is also her price at the start of that iteration. Hence, at the start of the iteration, her group has revenue at least $v_i$, and so does the protected group. The protected group receives no offers throughout the iteration, so its revenue remains unchanged regardless of how many other bidders exit.
Since this maximum never decreases over an outer-loop iteration, the final welfare is again at least $v_i$.
Together with the previous display, this proves $\LPAwelfare\ge\max_jR_j$.

For the second claim, let $i^*$ be a bidder of $G_j$ with $v_{i^*}=V_j$. She is
unsampled with probability $3/4$. In this case, every price offered in $G_j$ is
a level $2^r$ with $c_{j,r}>0$, that is, 
$2^r=q(v_i)\le v_i\le V_j$ 
for some sampled bidder $i$ of $G_j$. Hence $i^*$ accepts her offer, or
remains active at price $0$ if $W_j=0$. In both cases she is active at the
start of Auction~\ref{alg:WFCA}, and therefore $R_j\ge v_{i^*}=V_j$.
\end{proof}

\subsection{The Combined Auction}\label{sec:combined-auction}

The two auctions provide complementary welfare guarantees.
While \maxSample\ identifies a group with maximum sampled welfare,
it may lose a substantial fraction of that welfare as sampled
bidders drop out. In contrast, \learnPrices\ uses sampled values
to identify promising price levels and preserves the revenue
generated by accepted offers. As we will show, the latter provides
a strong guarantee precisely when the former may perform poorly.
Our final auction, \Disjoint, therefore runs each auction with
probability $1/2$.

\begin{algorithm}[ht]
\caption{\Disjoint}
\label{alg:disjoint}
\begin{algorithmic}[1]
\Require All bidders active at price 0.
\State Flip a fair coin before any query.
\If{heads} \maxSample \Comment{Auction~\ref{alg:maxSample}}
\Else{} \learnPrices \Comment{Auction~\ref{alg:learnedPrices}}
\EndIf
\end{algorithmic}
\end{algorithm}

\begin{theorem}\label{thm:disjoint-main}
Auction~\ref{alg:disjoint} is a prior-free $32$-approximation:
for every value profile,
\[
    \E[\SW]\ge\frac1{32}f(v).
\]
\end{theorem}

\paragraph{Reduction to a local tail comparison.}

We begin by reducing the approximation guarantee to a
probabilistic comparison within a single group.

Recall that $X_j$, $Y_j$, and $U_j$ are defined with respect
to the sample of \maxSample. For each group $G_j$, define
$$
    D_j:=X_j-6Y_j-6U_j.
$$
This quantity measures the sampled welfare of $G_j$ that is
not accounted for by six times the welfare guaranteed by
\maxSample. In particular, $D_j$ can be large only when
the sampled welfare substantially exceeds both the unsampled
welfare and the largest sampled value.

By Lemma~\ref{lemma: max sample guarantee}, the group $G_J$
selected by \maxSample\ satisfies
\[
    6\MSGAwelfare
    \ge 6(Y_J+U_J)
    =X_J-D_J.
\]
Thus, since $X_J$ is the maximum sampled welfare, \maxSample\
provides a strong guarantee unless $D_J$ is large.

The key observation is that \learnPrices\ can compensate for
this potential deficit. Recall that its welfare is at least
$\max_jR_j$ by \Cref{lemma: rev protection}. We will
show that, for each group, the upper tail of $R_j$ dominates
that of $D_j$ after scaling by a factor of six. The
following proposition shows that this local comparison is
sufficient for the desired approximation.

\begin{proposition}[Reduction to a local tail comparison]
\label{prop:global-reduction}
Suppose that, for every group $G_j$ and every $t>0$,
\begin{equation}\label{eq:local}
    \Pr\Bigl(R_j\ge\frac t6\Bigr)
    \ge
    \Pr(D_j\ge t).
\end{equation}
Then Auction~\ref{alg:disjoint} is a $32$-approximation.
\end{proposition}

\begin{proof}
Let $G_{j^*}$ be an optimal group, so that
$f(v) = v(G_{j^*})$, and let $G_J$ be the group selected by
\maxSample. Since
$X_J=\max_jX_j\ge X_{j^*}$, \Cref{lemma: max sample guarantee}
gives
$$
    6\MSGAwelfare
    \ge 6(Y_J+U_J)
     =X_J-D_J
    \ge X_{j^*}-\max_jD_j.
$$
Every bidder is sampled by \maxSample\ with probability $3/8$,
so $\E[X_{j^*}]=\frac38f(v)$. Taking expectations yields
\begin{equation}\label{eq:Hglobal}
    6\E[\MSGAwelfare]
    \ge
    \frac38f(v)
    -
    \E\Bigl[\max_jD_j\Bigr].
\end{equation}

We next bound the welfare of \learnPrices. Since sampling
decisions and price offers are independent across groups,
the random variables $R_1,\ldots,R_k$ are independent.
Likewise, $D_1,\ldots,D_k$ are independent.
By~\eqref{eq:local}, for every $t>0$,
$$
\begin{aligned}
    \Pr\Bigl(\max_jR_j<\frac t6\Bigr)
    =\prod_j\Pr\Bigl(R_j<\frac t6\Bigr)
    \le\prod_j\Pr(D_j<t)
    =\Pr\Bigl(\max_jD_j<t\Bigr).
\end{aligned}
$$
Taking complements, we obtain $\Pr\Bigl(\max_jR_j\ge\frac t6\Bigr) \ge \Pr\Bigl(\max_jD_j\ge t\Bigr)$.

By Lemma~\ref{lemma: rev protection},
$\LPAwelfare\ge\max_jR_j$. Integrating the tail inequality over $t > 0$ gives
\begin{equation}\label{eq:Lglobal}
\begin{aligned}
    \E[\LPAwelfare]
    &\ge \E\Bigl[\max_jR_j\Bigr]\\
    &=\int_0^\infty
        \Pr\Bigl(\max_jR_j\ge y\Bigr)\,dy\\
    &=\frac16\int_0^\infty
        \Pr\Bigl(\max_jR_j\ge\frac t6\Bigr)\,dt\\
    &\ge\frac16\int_0^\infty
        \Pr\Bigl(\max_jD_j\ge t\Bigr)\,dt\\
    &\ge\frac16\,
        \E\left[\left(\max_jD_j\right)_+\right]\\
    &\ge\frac16\,
        \E\left[\max_jD_j\right].
\end{aligned}
\end{equation}

Comparing~\eqref{eq:Hglobal} and~\eqref{eq:Lglobal},
we see that the expected contribution of \learnPrices\
offsets the deficit in the guarantee of \maxSample.
Since \Disjoint\ runs each auction with probability $1/2$,
\begin{align*}
    \E[\SW]
    &=\frac12\E[\MSGAwelfare]
      +\frac12\E[\LPAwelfare]\\
    &\ge
      \frac1{12}\left(
        \frac38f(v)
        -\E\Bigl[\max_jD_j\Bigr]
      \right)
      +\frac1{12}
        \E\Bigl[\max_jD_j\Bigr]=\frac1{32}f(v).
    \qedhere
\end{align*}
\end{proof}

It remains to establish the local tail comparison~\eqref{eq:local}
for every group. 
\begin{lemma}
\label{lemma:tail-comp}
For every group $G_j$ and every $t>0$,
\[
    \Pr[R_j\geq t/6]
    \geq
    \Pr[D_j\geq t].
\]
\end{lemma}

We defer the proof of \Cref{lemma:tail-comp} to Appendix \ref{app:tail-comp-proof}. Therefore, we are now ready to prove our main theorem.

\begin{proof}[Proof of \Cref{thm:disjoint-main}]
\Cref{prop:global-reduction} shows that the
local tail comparison is sufficient for a $32$-approximation,
and \Cref{lemma:tail-comp} establishes that comparison.
\end{proof}

\section{A Tight Deterministic Bound for Disjoint Groups}
\label{sec:deterministic-disjoint}

    Our constant-approximation auction for disjoint maximal feasible sets is
    randomized. We now show that randomization is essential: already for two
    \emph{equal-sized} disjoint groups, no deterministic prior-free clock auction
    can achieve an $o(\log n)$-approximation. 
        
    Fix $n=2m$ bidders partitioned into two groups $G_1,G_2$ of size $m$, and
    let
    \[
        \F=2^{G_1}\cup 2^{G_2},
        \qquad
        f(\mathbf v)=\max\{v(G_1),v(G_2)\}.
    \]
    For deterministic auctions we suppress the random seed in $\SW_\pi(\mathbf v)$.
    Write $H_m=\sum_{r=1}^m 1/r$.

\begin{theorem}[Tight Lower Bound for Deterministic Clock Auctions]
\label{thm:det-disjoint-harmonic}
For the above feasibility family and the public-grid valuation domain of
\Cref{sec:prelim}, and for every deterministic clock auction $\pi$ that terminates on
    every finite valuation profile, there exists a fixed grid-valued
    profile $\mathbf v$ such that
    \[
        \SW_\pi(\mathbf v)\le \frac{f(\mathbf v)}{H_m}.
    \]
    This lower bound allows the auction to make arbitrary real-valued,
    personalized offers, not necessarily grid offers.
    Consequently, the worst-case deterministic approximation factor is $\Theta(\log n)$ even when $k=2$ and $d=1$.
\end{theorem}
    
    Fix an arbitrary deterministic clock auction $\pi$. 
    We construct a
    transcript against $\pi$ and then show that the transcript is consistent
    with a single, fixed valuation profile. Let $\delta>0$ denote the public
    grid spacing and choose
    \[
        K=\delta\,\operatorname{lcm}(1,2,\ldots,m).
    \]
    Thus, $K/r\in\delta\mathbb Z_{>0}$ for each $r\in[m]$.
    We can assume that the price does not increase simultaneously for multiple bidders since we could, without loss of generality, serialize these increases.
    Whenever $\pi$ offers price $p$ to a bidder in a group that currently
    contains $r$ active bidders, answer
    \begin{equation}\label{eq:det-disjoint-response}
        \text{accept}\quad\Longleftrightarrow\quad p\le \frac Kr.
    \end{equation}
    On rejection, remove the bidder and record her value as $K/r$.
    The rule is applied independently in the two groups, using the active
    count of the queried bidder's own group. No assumption is made about
    which bidder is queried or how the prices are selected.
    
\begin{lemma}[A fixed profile realizes the transcript]
\label{lem:det-disjoint-consistency}
The simulated execution terminates. Assigning each bidder who rejects
at an active count $r$ the value $K/r$, and each bidder who survives in a
group with $s\ge 1$ final active bidders the value $K/s$, produces a
fixed grid-valued profile $\mathbf v$ on which $\pi$ follows exactly the
simulated transcript.
\end{lemma}

\begin{proof}
First, consider any bidder who rejects when her group has $r$ active
bidders. Every earlier accepted offer to her occurred when her group had
$q\ge r$ active bidders. By \eqref{eq:det-disjoint-response}, each such
offer was at most $K/q\le K/r$. Her rejected offer, in contrast, is
strictly greater than $K/r$. These are exactly the truthful responses
of a bidder with value $K/r$. Similarly, if a bidder survives in a
group with $s$ final active bidders, every offer she accepted was made
when the group had $q\ge s$ active bidders, and hence was at most
$K/q\le K/s$, consistent with assigning her value $K/s$.

It remains to justify termination, since the responses were specified
adaptively. Suppose the simulation were infinite. At most $2m$ bidders
can reject, so there is a time after which no further rejection occurs.
For each group with $s\ge1$ permanently active bidders, assign these
bidders value $K/s$, and give every previously rejected bidder her
recorded value. The preceding inequalities apply to \emph{every} offer,
including all offers after the last rejection, so this fixed finite
profile realizes the entire infinite transcript. Since $\pi$ is
deterministic, it would run forever on that truthful profile, contrary
to its assumed termination. Thus the simulation terminates, and the
same consistency argument, together with determinism, proves the claim.
\end{proof}

\begin{proof}[Proof of \Cref{thm:det-disjoint-harmonic}]
Take the fixed profile supplied by
Lemma~\ref{lem:det-disjoint-consistency}. The auction must terminate with a
feasible active set, so at least one of the two groups, say $G_1$, is
completely eliminated. Its bidders must have rejected, one by one, at
active counts $m,m-1,\ldots,1$. Their assigned values are therefore
$K/m,K/(m-1),\ldots,K$, giving
\begin{equation}\label{eq:det-disjoint-lost-group}
    v(G_1)=K\sum_{r=1}^m\frac1r=K H_m.
\end{equation}
If $G_2$ has $s\ge1$ survivors, each survivor has value $K/s$, so the
welfare of the auction is
\[
    \SW_\pi(\mathbf v)=s\cdot\frac Ks=K.
\]
Thus $f(\mathbf v)\geq K H_m$ while $\SW_\pi(\mathbf v)=K$.
If both groups have been eliminated, the auction has welfare zero, and
\eqref{eq:det-disjoint-lost-group} still gives
$f(\mathbf v)\ge K H_m$. In either case,
$\SW_\pi(\mathbf v)\le f(\mathbf v)/H_m$.
\end{proof}

\begin{remark}[Polynomially bounded values]
\label{rem:det-disjoint-polyvalues}
The exact lower bound above uses the scale $K$ to put all $K/r$ on the
public grid. The asymptotic lower bound does not require large value
magnitudes: replace each threshold $K/r$ in
\eqref{eq:det-disjoint-response} by
$\delta\lfloor m^2/r\rfloor$, and use the same thresholds to assign
values upon exit and at termination. As these thresholds are
nondecreasing when the active count decreases, the proof of
Lemma~\ref{lem:det-disjoint-consistency} is unchanged. An eliminated group
then has value at least
$\delta(m^2H_m-m)$, while the auction's welfare is at most
$\delta m^2$. Hence the approximation factor is at least
$H_m-1/m=\Omega(\log n)$ even when every value belongs to
$[m\delta,m^2\delta]$.
\end{remark}

\section{General Downward-Closed Feasibility Constraints}\label{sec:downward-closed}

    In this section, we provide a randomized clock auction $\FourBranch$, and using that
    we prove our main result for general downward-closed constraints.

    We begin by defining some notation used throughout this section.
    For $m\ge 1$, define the size-restricted family and its optimum by
    \[
    \mathcal F^{(m)}:=\{S\in\mathcal F:|S|\le m\},
    \qquad
    f_m(\mathbf{v}):=\max_{S\in\mathcal F^{(m)}}v(S),
    \qquad
    O_m\in\arg\max_{S\in\mathcal F^{(m)}}v(S).
    \]
    For $m = \lceil \log(8d)\rceil$, let $\beta_m>1$ be the unique solution of
\begin{equation}\label{eq:beta-m-definition}    
    \beta_m\log\beta_m-\beta_m+1=\log(4m).
\end{equation}

\begin{restatable}{theorem}{MainUpperBound}
\label{thm:main}
    For every value profile in the stated public-grid model, $\FourBranch$ is a
    randomized clock auction for $\F$ and satisfies
    $$
    \E[\SW]\ge\frac{f(v)}{122880\beta_m}.
    $$
    In particular, its approximation factor is
    $$
    O\left(\frac{\log\log(d)}{\log\log\log(d)}\right),$$
    which by $d\leq k$ gives 
    $$O\left(\frac{\log\log(k)}{\log\log\log(k)}\right).$$
\end{restatable}

    We now present a randomized clock auction that achieves the stated approximation guarantee. 
    The auction selects uniformly among four subauctions, 
    two of which introduce the main new techniques of our construction. 
    These subauctions are designed to handle different structures in the valuation profile, 
    and their complementary guarantees ensure that at least one performs well on every instance, 
    without requiring the auction to identify the appropriate case in advance.
    
\subsection{The Component Auctions and their Guarantees}

In this subsection we introduce the four main subauctions,
\Singleton, \HalfSample, \HeadSample\ and \RoutedDisjoint\ in order,
with \HeadSample\ using the auction \Window\ as a subroutine.

\subsubsection{Singleton Clock}

This is the simplest auction we employ.
This auction selects the bidders with the largest value by uniformly 
raising the prices of all bidders until a single bidder remains (we serialize ties so that we always output some bidder). 
Hence, the welfare of this auction is exactly $V:=\max_i v_i$. 
We will use this to hedge other auctions that do not work well when a single
bidder has a significant portion of the total value.

\begin{algorithm}[ht]
\caption{\Singleton}
\label{alg:singleton}
\begin{algorithmic}[1]
\Require All bidders active at price $0$, price increment $\delta>0$
\State $A\gets N$
\While{$|A|>1$}
    \For{each $i\in N$ in a fixed order}
        \If{$|A| = 1$} go to line~\ref{line:singleton-finish}
        \ElsIf{$i \in A$}
            \State $p_i\gets p_i +\delta$
            \State \textbf{if} $i$ rejects \textbf{then} $A\gets A\setminus\{i\}$
        \EndIf
    \EndFor
\EndWhile
\State $\RetainOnly(A)$\label{line:singleton-finish}
\end{algorithmic}
\end{algorithm}

\subsubsection{Destructive Half Sampling}
The following auction extends the sampling idea of Auction~\ref{alg:maxSample} 
to the general downward-closed constraint setting. 
Specifically,  this auction independently samples each bidder with probability $1/2$ 
by increasing their clock until they drop out, thereby finding their value.
Using the set of sampled bidders, we then choose a maximal feasible set 
with the most sampled value and serve the unsampled bidders. 
For a fair sample $T$ of $N$ and each label $j$, we retain
the notation of \maxSample\ and define
$$
X_j=\sum_{i\in G_j\cap T}v_i,\qquad
Y_j=\sum_{i\in G_j\setminus T}v_i,\qquad
D_j=X_j-2Y_j.
$$
As before, $X_j$ and $Y_j$ denote the sampled and unsampled welfare
of $G_j$, respectively. The deviation $D_j$ serves a similar purpose
to its counterpart in \maxSample, but takes a simpler form since
\HalfSample\ need only account for the welfare of unsampled bidders.

\begin{algorithm}[ht]
\caption{\HalfSample}
\label{alg:halfsample}
\begin{algorithmic}[1]
\Require All bidders active at price $0$
\State $T\leftarrow\varnothing$
\For{each $i\in N$, independently with probability $1/2$}
    \State $v_i\leftarrow\Reveal(i)$; $T\leftarrow T\cup\{i\}$
\EndFor
\State Select arbitrary $j\in \arg\max_{j\in[k]} \sum_{i\in G_j\cap T}v_i$
\State $\RetainOnly(G_j\setminus T)$ \Comment{these bidders are served at price $0$}
\end{algorithmic}
\end{algorithm}

\begin{lemma}[Guarantee of $\HalfSample$]\label{lem:half}
Running Auction~\ref{alg:halfsample} yields $\SW=Y_j$. Then, for every $t\in(0,f(v)/3)$, we have
\[
\E\left[\SW\right] \geq \frac{f(v)-3t}{6}
\left(1-\frac{9V}{f(v)}-\Pr\left(\max_{j'} D_{j'} \geq t\right)\right),
\]
where recall that $V = \max_i v_i$ is the largest valued bidder.
\end{lemma}

\begin{proof}
Suppose $G_{i^*}$ is the optimal set, and let $j$ be the index returned by Auction~\ref{alg:halfsample}. Since $j$ maximizes the sampled value, $X_j \geq X_{i^*}$. We prove that the expected welfare of Auction~\ref{alg:halfsample} is sufficiently large by showing that it is unlikely for $X_{i^*}$ to be significantly less than $f(v)$. To do so, first note that by the definition of $D_j$, we have
$$
Y_j=\frac{1}{2} \left(X_j-D_j \right) \geq \frac{1}{2} \left(X_{i^*}-\max_j D_j\right).
$$
Since bidders are sampled independently with probability $1/2$,
we have $\E[X_{i^*}]=f(v)/2$. Furthermore, by independence,
the variance of $X_{i^*}$ satisfies
$$
\sigma^2
=\operatorname{Var}\left(\sum_{i\in G_{i^*}}v_i\mathbf{1}_{\{i\in T\}}\right)
=\sum_{i\in G_{i^*}}v_i^2\operatorname{Var}\left(\mathbf{1}_{\{i\in T\}}\right)
=\frac14\sum_{i\in G_{i^*}}v_i^2
\le \frac14Vf(v).
$$
Thus, by Chebyshev's inequality,
\begin{align*}
\Pr\left[X_{i^*}<\frac{1}{3}f(v)\right]
\leq \Pr\left[\left|X_{i^*}-\frac{1}{2}f(v)\right|\geq \frac{1}{6}f(v)\right] \leq \frac{\sigma^2}{\left(\frac{f(v)}{6}\right)^2}
\leq \frac{36}{f(v)^2}\cdot\frac{Vf(v)}{4}=\frac{9V}{f(v)}.
\end{align*}
Additionally, if both $X_{i^*}\geq f(v)/3$ and $\max_{j'} D_{j'} <t$, then $Y_j \geq \frac{f(v)/3-t}{2} = \frac{f(v)-3t}{6}$. Thus, we conclude
\begin{align*}
    \E\left[\SW\right] &\geq \frac{f(v)-3t}{6} \cdot \Pr\left[X_{i^*} \geq f(v)/3, \ \max_{j'} D_{j'} < t\right]\\ &\geq \frac{f(v)-3t}{6} \cdot \left(1-\Pr\left[X_{i^*} < f(v)/3\right] - \Pr\left[\max_{j'} D_{j'} \geq t\right]\right)\\
    &\geq \frac{f(v)-3t}{6} \cdot \left(1-\frac{9V}{f(v)} - \Pr\left[\max_{j'} D_{j'} \geq t\right]\right) \qedhere
\end{align*}
\end{proof}

\subsubsection{Window Auction and Head Sampling}
\label{subsec:window-minimal}

We next develop auctions for recovering welfare from valuable small feasible
sets. We first introduce \Window, which addresses this challenge using
calibrated scores within a known value interval \([a,b]\). We then introduce
\HeadSample, which uses a random sample to identify a suitable value
interval and applies \Window\ to the remaining bidders, eliminating the
need for prior knowledge of the relevant value scale.

The first auction \Window\ relies on a fixed range \([a,b]\) with \(a<b\),
which we obtain through a sampling procedure described later in this
section. As some of the bidders will be lost in this sampling, the auction
also takes as input an active bidder set \(U\).
Let \(\widehat\beta>1\) be the unique solution of the following equation,
and define \(\beta\) by
\begin{equation}
 \widehat\beta\log\widehat\beta-\widehat\beta+1=\log\frac ba,
 \qquad
 \beta=\max\{e,\widehat\beta\}.
 \label{eq:window-minimal-beta}
\end{equation}
The lower bound \(\beta\ge e\) is used in the proof below. In every call
made by \HeadSample, \(b/a=4m\ge12>e\), so
\(\widehat\beta>e\) and \(\beta=\beta_m\), with \(\beta_m\) as in (7.1).
Thus this convention does not change the parameter used by \HeadSample.

Define
\begin{equation}
 \lambda=\log\!\left(\beta\frac ba\right),
 \label{eq:window-minimal-normalizer}
\end{equation}
and let \(H\) be the distribution with density
\begin{equation}
 h(z)=\frac1{\lambda z},
 \qquad z\in[a/\beta,b],
 \label{eq:window-minimal-density}
\end{equation}
and zero density outside this interval. The constant \(\lambda>0\)
normalizes the distribution.

The auction computes a score \(Z_i\) for each bidder either through
screening or destructive sampling. For each bidder in \(U\), independently,
it chooses one of the following experiments.
\begin{itemize}[leftmargin=1.5em,itemsep=3pt,topsep=3pt]
 \item \emph{Screening.} With probability \(2/3\), draw \(p_i\) from \(H\)
 and offer \(\max\{a,p_i\}\) to bidder \(i\), setting \(Z_i=p_i\) on
 acceptance and \(Z_i=0\) otherwise.
 \item \emph{Sampling.} With probability \(1/3\), raise bidder \(i\)'s
 clock until rejection and record \(v_i\). If \(v_i<a\), set \(Z_i=0\).
 Otherwise, set \(Z_i=\min\{v_i,b\}/\beta\).
\end{itemize}
After doing so for all bidders, the auction chooses a set \(S\in\F\)
maximizing \(\sum_{i\in S}Z_i\), breaking ties according to a fixed public
order on feasible sets, and retains only the active bidders from \(S\).
Let \(A_i\in\{0,1\}\) be the indicator that bidder \(i\) remains active
after her screening or sampling experiment, but before this final selection.
For unavailable bidders, set \(A_i=Z_i=0\).
\begin{algorithm}[ht]
\caption{$\Window(a,b;\F,U)$}
\label{alg:window-minimal}
\begin{algorithmic}[1]
\Require Public $0<a<b$; downward-closed $\F$; available set $U$, all active at price $0$

\State Let $\beta$, $\lambda$, and $H$ be chosen by
\Cref{eq:window-minimal-beta,eq:window-minimal-normalizer,eq:window-minimal-density}.

\State $Z_i\leftarrow 0$ for every $i\notin U$

\For{each $i\in U$, independently}
    \If{a coin with success probability $2/3$ succeeds} \Comment{screening}
        \State Draw $p_i$ from $H$ and offer $\max\{a,p_i\}$ to $i$
        \State \textbf{if} $i$ accepts \textbf{then} $Z_i\leftarrow p_i$ \textbf{else} $Z_i\leftarrow 0$
    \Else \Comment{sampling}
        \State $v_i\leftarrow\Reveal(i)$ \Comment{$i$ is now inactive}
        \State \textbf{if} $v_i<a$ \textbf{then} $Z_i\leftarrow 0$
        \State \textbf{else} $Z_i\leftarrow \min\{v_i,b\}/\beta$
    \EndIf
\EndFor

\State Select $S\in\arg\max_{S'\in\F}\sum_{i\in S'}Z_i$, using a fixed public order for ties
\State $\RetainOnly(S)$ \Comment{serves $S\cap\{\text{active bidders}\}$}
\end{algorithmic}
\end{algorithm}

\begin{lemma}
\label{lem:window-minimal-balance}
    Consider an available bidder with value \(v\in\{0\}\cup[a,b]\).
    Let \(A\) and \(Z\) be the activity indicator and score assigned to this
    bidder by Auction~\ref{alg:window-minimal}, respectively.
    Then, for every \(t\ge0\),
    \[
     \E[vA\ind_{\{Z\ge t\}}]\ge\E[Z\ind_{\{Z\ge t\}}],
     \qquad
     \E[vA\ind_{\{Z>t\}}]\ge\E[Z\ind_{\{Z>t\}}].
    \]
\end{lemma}

\begin{proof}
If \(v=0\), then \(Z=0\), and both inequalities hold immediately.
Assume \(v\in[a,b]\), and let \(B_t\) be either of the events
\(\{Z\ge t\}\) and \(\{Z>t\}\).
The sampling experiment produces the single score \(v/\beta\) and
leaves the bidder inactive. Screening produces positive scores in
\([a/\beta,v]\), and on each such outcome the bidder remains active
and \(vA-Z=v-Z\ge0\).

If the threshold test defining \(B_t\) excludes the sampling score
\(v/\beta\), every selected outcome has nonnegative welfare minus score.
Hence \(\E[(vA-Z)\ind_{B_t}]\ge0\).

Otherwise, the test includes the sampling score and all larger screening
scores. The sampled outcome contributes \(-v/(3\beta)\) to the
expectation. We lower-bound the screening surplus by keeping only
scores in \([v/\beta,v]\); all other screening surplus is nonnegative.
The continuous screening distribution places no mass at either endpoint.
Therefore
\[
 \begin{aligned}
 \E[(vA-Z)\ind_{B_t}]
 &\ge \frac2{3\lambda}
       \int_{v/\beta}^{v}\frac{v-z}{z}\,dz-\frac v{3\beta}\\
 &=\frac v{3\lambda}
   \left(2\log\beta-2+\frac2\beta-\frac{\lambda}{\beta}\right).
 \end{aligned}
\]
By~\eqref{eq:window-minimal-beta} and monotonicity of
\(x\log x-x+1\) for \(x>1\),
\[
 \lambda
 =\log\beta+\log(b/a)
 \le(\beta+1)\log\beta-\beta+1.
\]
Consequently,
\[
 \E[(vA-Z)\ind_{B_t}]
 \ge\frac v{3\lambda}
       \left(1-\frac1\beta\right)(\log\beta-1)
 \ge0,
\]
where the last inequality uses \(\beta\ge e\).
This proves both the strict and weak threshold inequalities, including
a threshold equal to the sampling score.
\end{proof}

\begin{lemma}
\label{lem:window-minimal-mean}
Consider an available bidder with value \(v\in\{0\}\cup[a,b]\).
Let \(Z\) be the score assigned to this bidder by
Auction~\ref{alg:window-minimal}. Then
\[
 \E Z\ge\frac{v}{3\beta}.
\]
\end{lemma}

\begin{proof}
All scores are nonnegative. With probability \(1/3\), the bidder is
sampled and receives score \(v/\beta\). This proves the inequality;
when \(v=0\), the score is zero.
\end{proof}

Using these tools, we prove the following lemma, which establishes an
approximation guarantee for Auction~\ref{alg:window-minimal}.

\begin{lemma}[Guarantee of \Window]
\label{lemma:window}
Fix an arbitrary value profile \(v\) and available set \(U\).
For each \(i\in N\), define
\(u_i=\min\{v_i,b\}\ind_{\{i\in U,\ v_i\ge a\}}\).
Then \(\Window(a,b;\F,U)\) satisfies
\[
 \E[\SW]\ge\frac{f(u)}{3\beta}.
\]
\end{lemma}

\begin{proof}
    We first prove the guarantee for \(U=N\) and
    \(v\in(\{0\}\cup[a,b])^n\), and then extend it to arbitrary value
    profiles and available sets.
    
    In the special case, the window auction chooses a feasible set \(S(Z)\)
    maximizing \(\sum_{i\in S}Z_i\) and serves its active bidders.
    Fix a bidder \(i\) and condition on all other bidders' scores. Write
    \[
     c_i=\max_{\substack{S\in\F\\i\in S}}
              \sum_{j\in S\setminus\{i\}}Z_j,
     \qquad
     d_i=\max_{\substack{S\in\F\\i\notin S}}
              \sum_{j\in S}Z_j.
    \]
    These quantities are well-defined because every singleton is feasible
    and \(\varnothing\in\F\). Downward closure gives \(d_i\ge c_i\).
    The best total score among sets containing \(i\) is \(Z_i+c_i\),
    whereas the best total score among sets excluding \(i\) is \(d_i\).
    Since ties follow a fixed public order on feasible sets, the event
    \(i\in S(Z)\) is either
    \(\{Z_i\ge d_i-c_i\}\) or \(\{Z_i>d_i-c_i\}\).
    Both the threshold and the choice at equality depend only on the
    other scores.
    
    Independence leaves the law of \((Z_i,v_iA_i)\) unchanged under this
    conditioning. Applying the corresponding inequality from
    Lemma~\ref{lem:window-minimal-balance} and then averaging gives
    \[
     \E[v_iA_i\ind_{\{i\in S(Z)\}}]
     \ge
     \E[Z_i\ind_{\{i\in S(Z)\}}].
    \]
    Summing over bidders yields
    \[
     \E[\SW]= \E[\sum_{i} v_iA_i\ind_{\{i\in S(Z)\}}]\ge\E\!\left[\sum_{i\in S(Z)}Z_i\right]=\E[f(Z)].
    \]
    Jensen's inequality applies because \(f\) is the maximum of linear
    functions and hence convex. Lemma~\ref{lem:window-minimal-mean},
    monotonicity, and homogeneity of \(f\) therefore imply
    \[
     \E[\SW]\ge\E[f(Z)]\ge f(\E Z)\ge\frac{f(v)}{3\beta}.
    \]
    
    We now turn to arbitrary \(v\) and \(U\), and define
    \[
     u_i=\min\{v_i,b\}\ind_{\{i\in U,\ v_i\ge a\}}.
    \]
    We claim that the joint distribution of the activity indicators and
    scores is unchanged if we replace \(v\) by \(u\) and take the available
    set to be \(N\).
    
    Indeed, bidders outside \(U\), as well as bidders with \(v_i<a\),
    have score and activity indicator zero. For every remaining bidder,
    replacing \(v_i\) by \(\min\{v_i,b\}\) does not affect her scoring
    experiment. Screening offers are at most \(b\), so their acceptance
    is unchanged, while the sampling score already uses the capped value
    \(\min\{v_i,b\}\). Hence, the joint distribution of \((A,Z)\)
    is identical in the two instances.
    
    Since the selected feasible set depends only on \(Z\), and \(v_i\ge u_i\)
    for every bidder, the expected welfare under the original profile is
    at least that obtained under the truncated profile \(u\).
    Applying the special-case guarantee to \(u\) yields
    \[
     \E[\SW]\ge\frac{f(u)}{3\beta},
    \]
    as required.
\end{proof}

    \textbf{Head Sampling:} The \Window\ guarantee applies when a suitable value interval is known.
    We now introduce \HeadSample, which learns such an interval to recover
    welfare from small feasible sets. Let $m=\lceil \log\left(8 d\right)\rceil$ and
    call any feasible set containing at most $m$ bidders a \emph{head}.
    \HeadSample\ auction is formally defined in \cref{alg:head}.
    The auction uses a random sample to estimate an appropriate value
    scale and then applies \Window\ to the remaining bidders, restricting
    attention to heads.

\begin{algorithm}[ht]
\caption{\HeadSample}
\label{alg:head}
\begin{algorithmic}[1]
\Require All bidders active at price $0$; $m=\lceil\log(8d)\rceil$
\State $T\leftarrow\varnothing$
\For{each $i\in N$, independently with probability $1/2$}
    \State $v_i\leftarrow\Reveal(i)$; $T\leftarrow T\cup\{i\}$
\EndFor
\State $g\leftarrow\max\{v(S):S\in\F^{(m)},\ S\subseteq T\}$
\If{$g=0$}
    \State $\RetainOnly(\varnothing)$
\Else
    \State $\Window(g/(4m),g;\F^{(m)},N\setminus T)$
\EndIf
\end{algorithmic}
\end{algorithm}

To prove the required bound for this auction, we use the following probabilistic lemma.

\begin{lemma}\label{lem:truncation}
Let $0\le v_i\le V$ for $i$ in a finite set $I$, and let $T$ be a fair sample
of $I$, containing each element independently with probability $1/2$. Then
$$
\E\left[\sum_{i\in I\setminus T}\max\{0,v_i-v(T)\}\right]\le\frac V2,
$$
where $v(T)=\sum_{j\in T}v_j$.
\end{lemma}

\begin{proof}
For each fixed sample $T$, consider the function
\[
v\longmapsto
\sum_{i\in I\setminus T}
\max\left\{0,v_i-v(T)\right\}.
\]
Each summand is the maximum of two affine functions of $v$,
and is therefore convex. Consequently, its expectation
$\Phi(v)$ over the random choice of $T$ is also convex
on the cube $[0,V]^I$.

We claim that $\Phi$ attains its maximum at a vertex of
this cube. To see this, fix all coordinates except one.
By convexity, the value of $\Phi$ at any point along
this coordinate is at most the maximum of its values
at the two endpoints, $0$ and $V$. Thus, we can replace
this coordinate by either $0$ or $V$ without decreasing
$\Phi$. Repeating this argument for every coordinate
shows that some vertex of the cube maximizes $\Phi$.
It therefore suffices to consider profiles with
$v_i\in\{0,V\}$ for every $i\in I$.

Fix such a profile and let
\[
H=\{i\in I:v_i=V\},
\qquad h=|H|.
\]
If $h=0$, the claim is immediate. Otherwise, consider
whether the sample contains any bidder in $H$.

If $T\cap H=\varnothing$, then every sampled bidder
has value zero, so $v(T)=0$. Moreover, all $h$ bidders
with positive value remain unsampled, and each contributes
$V$ to the sum. Hence the sum equals $hV$.

On the other hand, if $T\cap H\ne\varnothing$, then
$v(T)\ge V$. Since every bidder has value at most $V$,
we have $v_i-v(T)\le0$ for every unsampled bidder.
Consequently, every term in the sum is zero.

Thus, the sum is positive only when none of the $h$
bidders in $H$ is sampled. By independence, this event
occurs with probability $2^{-h}$, giving
\[
\Phi(v)=hV\Pr(T\cap H=\varnothing)
       =h2^{-h}V
       \le\frac V2,
\]
where the last inequality follows from
$h\le 2^{h-1}$ for every integer $h\ge1$.
Since $\Phi$ is maximized at a vertex, the same bound
holds for every $v\in[0,V]^I$.
\end{proof}

\begin{lemma}[Guarantee of $\HeadSample$]\label{lem:head}
    For every value profile, Auction~\ref{alg:head} satisfies
    \[
    \E\left[\SW\right] \geq \frac{f_m(v)-2V}{12\beta_m}.
    \]
\end{lemma}

\begin{proof}
    Fix an arbitrary fair sample $T$, and let $U=N\setminus T$. Let $g$ be as defined in Auction~\ref{alg:head}. First, we show that the following inequality holds:
    \begin{equation}\label{eq:head-conditional}
    \E\left[\SW\mid T\right]\geq\frac{1}{3\beta_m}
    \left(\sum_{i\in O_m\setminus T}\min\{v_i,g\}-\frac{g}{4}\right),
    \end{equation}
    where recall that $O_m\in\arg\max_{S\in\mathcal F^{(m)}}v(S)$ is a maximum value feasible set of size at most $m$.
    
    To prove this, first note that if $g=0$, both sides are zero and the inequality is trivially true. Otherwise, this follows from \Cref{lemma:window} with $a=g/(4m)$ and $b=g$. Values smaller than $a$ can account for at most $ma=g/4$ in a head, while values larger than $b$ contribute their capped values $\min\{v_i,g\}$. Thus, this inequality holds.
    
    Next, note that by definition of how Auction~\ref{alg:head} selects $g$, we have $g\geq v\left(O_m\cap T\right)$ and $g\leq f_m(v)$. Hence, for $i\in O_m\setminus T$,
    \[
    \min\left\{v_i,g\right\} \geq \min\left\{v_i,v\left(O_m\cap T\right)\right\}
    =v_i-\max\left\{0,v_i-v\left(O_m\cap T\right)\right\}.
    \]
    Since $T\cap O_m$ is a fair sample of $O_m$ and $v_i\le V$,
    \Cref{lem:truncation} gives
    \begin{align}
        \E\left[\sum_{i\in O_m\setminus T}\min\{v_i,g\}\right]
        &\ge \E\left[\sum_{i\in O_m\setminus T} v_i \right]
        -\E\left[\sum_{i\in O_m\setminus T}\max\{0,v_i-v(O_m\cap T)\}\right] \nonumber\\
        &\geq \E\left[v(O_m\setminus T)\right]-V/2
        =\frac{f_m(v)-V}{2},
        \label{eq:min-bound}
    \end{align}
    where the final equality uses $\E\left[v(O_m\setminus T)\right] = f_m(v)/2$ since bidders are sampled independently with probability $1/2$. Thus, we conclude
\begin{align*}
    \mathbb{E}[\mathrm{SW}]
    &=\mathbb{E}[\mathbb{E}[\mathrm{SW}\mid T]]\\
    &\geq \frac{1}{3\beta_m}
    \left(
    \mathbb{E}\left[
    \sum_{i\in O_m\setminus T}\min\{v_i,g\}
    \right]
    -\frac{\mathbb{E}[g]}{4}
    \right)\\
    &\geq \frac{1}{3\beta_m}
    \left(
    \frac{f_m(v)-V}{2}
    -\frac{\mathbb{E}[g]}{4}
    \right)\\
    &\geq \frac{f_m(v)-2V}{12\beta_m},
\end{align*}

    where the first inequality follows from \eqref{eq:head-conditional}, the second inequality follows from \eqref{eq:min-bound}, and the final inequality uses $\E\left[g\right]\leq f_m(v)$.
\end{proof}

\begin{remark}
$\F^{(m)}$ may have far more maximal sets than $\F$; this is harmless because
\Cref{lemma:window} does not depend on the number or the overlap of maximal
sets. All overlap estimates in this paper refer only to the labels
$G_1,\ldots,G_k$ of $\F$.
\end{remark}

\subsubsection{Disjoint Auction with Random Routing}

Our final subauction, \RoutedDisjoint, addresses the regime in which
many maximal feasible sets have substantial welfare.
The idea is to leverage the constant-factor guarantee of
Auction~\ref{alg:disjoint}, developed in \Cref{sec:disjoint},
even when the maximal feasible sets overlap.
Importantly, we use this auction only as a black box, and any
constant-factor clock auction for disjoint maximal feasible sets
would suffice.
We achieve this reduction by randomly routing bidders into disjoint groups, 
while ensuring that the presence of sufficiently
many valuable feasible sets prevents too much welfare from being lost.

Specifically, the auction draws a uniformly random ordering
$\sigma$ of the maximal feasible sets $G_1,\ldots,G_k$
and assigns each bidder to the first set in this ordering
that contains her.
For each bidder $i$, let $L_i(\sigma)$ denote the label
of this first set, and define
\[
A_j(\sigma)
=
\{i\in G_j:L_i(\sigma)=j\}
=
G_j\setminus
\bigcup_{\ell\text{ before }j\text{ in }\sigma}G_\ell.
\]
The nonempty sets $A_j(\sigma)$ partition $N$, and each is
contained in a maximal feasible set.
We then run Auction~\ref{alg:disjoint} on these disjoint groups.
Importantly, the routing depends only on publicly known
set memberships and makes no offers to bidders, so all
bidders remain available when the disjoint auction begins.

\begin{algorithm}[ht]
\caption{\RoutedDisjoint}
\label{alg:routing}
\begin{algorithmic}[1]
\Require Public labels $G_1,\ldots,G_k$; all bidders active at price $0$
\State Draw a uniformly random ordering $\sigma$ of $[k]$
\For{each $i\in N$}
    \State $L_i\leftarrow$ first label in $\sigma$ containing $i$
\EndFor
\State $A_j\leftarrow\{i\in N:L_i=j\}$ for each $j\in[k]$
\State Run Auction~\ref{alg:disjoint} on the nonempty $A_j$, using fresh randomness
\end{algorithmic}
\end{algorithm}

Conditional on $\sigma$, the groups and their values are fixed, so the guarantee of Auction~\ref{alg:disjoint} gives
\[
\E\left[\SW\mid\sigma\right] \geq \frac{1}{32} \max_j v\left(A_j\left(\sigma\right)\right).
\]
Since each of the disjoint sets created in the routing step is a subset of some feasible set $F \in \F$ and this auction outputs a single such disjoint set, the output of this auction is always a feasible set. 

The below lemma proves the welfare guarantees of Auction~\ref{alg:routing}.

\begin{lemma}[Random routing]\label{lem:routing}
Let $H \subseteq [k]$ be an arbitrary non-empty set of labels. Then, we have that
\[
\E_\sigma\left[\max_{j} v \left(A_{j}\left(\sigma\right)\right)\right]
\geq \sum_{j\in H}\sum_{i\in G_{j}}\frac{v_i}{\left|H\right|+\left|\Gamma_i\setminus H\right|} \geq\frac{\sum_{j\in H}v\left(G_{j}\right)}{\left|H\right|+d-1},
\]
where recall that $\Gamma_i=\left\{j\in[k]:i\in G_j\right\}$ is the set of labels that contain bidder $i$. Consequently, for any $t>0$, if at least $d$ labels satisfy $v\left(G_j\right) \geq t$, then Auction~\ref{alg:routing} guarantees $\E\left[\SW\right] \geq t/64$.
\end{lemma}

\begin{proof}
Fix an arbitrary set of labels $H \subseteq [k]$, and let $j$ be the first label of $H$ in $\sigma$. For $j'\in H$ and $i\in G_{j'}$, the event $\left\{j=j',L_i=j'\right\}$ occurs exactly when $j'$ is first in $H \cup \Gamma_i$. It therefore occurs with probability
\[
\Pr_\sigma\left[j=j',L_i=j'\right] = \frac{1}{\left|H \cup \Gamma_i\right|}
=\frac{1}{\left|H\right|+\left|\Gamma_i\setminus H\right|}.
\]
Therefore, we have
\begin{align*}
    \E_{\sigma}\left[\max_{j'} v \left(A_{j'}\left(\sigma\right)\right)\right]
    \geq \E_{\sigma}\left[v \left(A_{j}\left(\sigma\right)\right)\right]
    &\geq \sum_{j' \in H} \sum_{i \in G_{j'}} v_i \cdot \Pr_\sigma\left[j=j',L_i=j'\right]\\ &= \sum_{j' \in H} \sum_{i \in G_{j'}} \frac{v_i}{{\left|H\right|+\left|\Gamma_i\setminus H\right|}}\\
    &\geq \sum_{j' \in H} \sum_{i \in G_{j'}} \frac{v_i}{{\left|H\right|+d-1}},
\end{align*}
where the first inequality uses $\max_{j'} v \left(A_{j'}\left(\sigma\right)\right) \geq v\left(A_{j}\left(\sigma\right)\right)$, and the final inequality uses the fact that for $i \in G_{j'}$, we get $j' \in H\cap\Gamma_i$, so $\left|\Gamma_i\setminus H\right|\leq d-1$, where recall that $d = \max_i \left|\Gamma_i\right|$. This proves the first part of the lemma statement.

Finally, if all $\left|H\right| \geq d$ labels have value at least $t$, then
\[
\E_\sigma\left[\max_{j'} v\left(A_{j'}\left(\sigma\right)\right)\right]
\geq \frac{|H| \cdot t}{|H|+d-1}\geq \frac{t}{2}.
\]
So, we conclude
\begin{align*}
    \E\left[\SW\right] \geq \frac{1}{32} \cdot \E_\sigma\left[\max_{j'} v\left(A_{j'}\left(\sigma\right)\right)\right] \geq \frac{1}{32} \cdot \frac{t}{2} = \frac{t}{64},
\end{align*}
where the first inequality uses the guarantee of Auction~\ref{alg:disjoint}. We again note that our improved analysis in \Cref{app:disjoint-nineteen} improves this approximation ratio of the disjoint auction to $19$, but we retain the factor $32$ for simplicity.
\end{proof}

\begin{remark}
A seemingly more natural approach would be to assign each bidder
independently to a uniformly random maximal feasible set containing her.
However, this can scatter the welfare of a valuable group across many
different groups, so that even the most valuable routed group retains
only a small fraction of its original welfare.
For example, consider $d$ groups sharing a large set $C$ of equally
valued bidders, with each group containing one additional private
bidder of value zero.
Independent assignment distributes the bidders in $C$ approximately
evenly among the $d$ groups, leaving each with only about a $1/d$
fraction of their total welfare.
In contrast, a common random ordering assigns all bidders in $C$
to the same group, namely the first one in the ordering.
More generally, the common ordering correlates the assignments of
overlapping bidders, allowing the abundance of valuable groups
to compensate for their overlap, as captured by the factor
$|H|/(|H|+d-1)$ in \Cref{lem:routing}.
\end{remark}

\subsection{Combining the Component Auctions for the Optimal Approximation Bound}

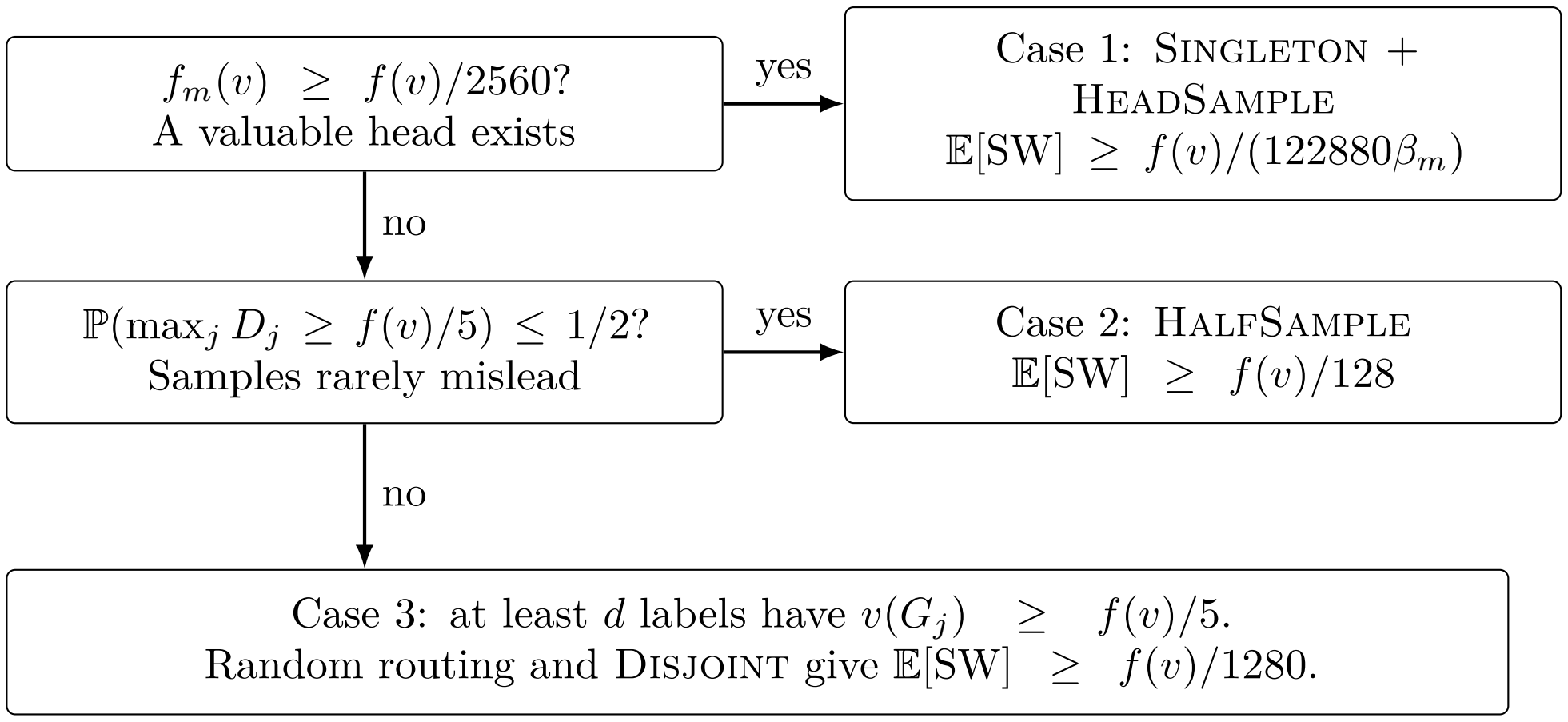
\begin{figure}[htbp]
\centering
\begin{tikzpicture}[
  box/.style={draw,rounded corners=2pt,align=center,inner sep=6pt,font=\small},
  arr/.style={-{Latex[length=2mm]},thick},node distance=9mm and 10mm]
\node[box,text width=5.5cm] (head) {$f_m(v)\ge f(v)/2560$?\\A valuable head exists};
\node[box,text width=5.5cm,right=of head] (caseone) {Case 1: $\Singleton+\HeadSample$\\
$\E[\SW]\ge f(v)/(122880\beta_m)$};
\node[box,text width=5.5cm,below=of head] (sample) {$\Prob(\max_jD_j\ge f(v)/5)\le1/2$?\\Samples rarely mislead};
\node[box,text width=5.5cm,right=of sample] (casetwo) {Case 2: $\HalfSample$\\$\E[\SW]\ge f(v)/128$};
\node[box,text width=12cm,below=12mm of sample.south west,anchor=north west] (casethree)
{Case 3: at least $d$ labels have $v(G_j)\ge f(v)/5$.\\
Random routing and $\Disjoint$ give $\E[\SW]\ge f(v)/1280$.};
\draw[arr] (head)--node[above,font=\small]{yes}(caseone);
\draw[arr] (head)--node[right,font=\small]{no}(sample);
\draw[arr] (sample)--node[above,font=\small]{yes}(casetwo);
\draw[arr] (sample.south)--node[right,font=\small]{no}(sample.south |- casethree.north);
\end{tikzpicture}
\caption{The case analysis behind the main auction. If $f_m(v)\ge f(v)/2560$, the head contributes enough welfare for $\Singleton$ and $\HeadSample$ to obtain the desired bound. Otherwise, if $\Pr\left[\max_j D_j\geq f(v)/5\right]\leq 1/2$, the samples are sufficiently well behaved and $\HalfSample$ achieves a constant fraction of $f(v)$. In the remaining case, \Cref{lem:deviation} implies that many maximal sets have value at least $f(v)/5$, and \Cref{lem:routing} gives the guarantee for
$\RoutedDisjoint$. These cases are exhaustive and are used only in the analysis. The auction does not need to identify which case holds.}
\label{fig:cases}
\end{figure}

Our main auction for this setting picks a uniformly random subroutine auction from among those described above. 
We show that these branches are complementary: we can partition the possible value profiles $v$ into the three cases such that each case is handled by at least one branch. So, the mixture inherits a quarter of the corresponding branch-specific guarantee. We give an overview of this proof in \Cref{fig:cases}.

\begin{algorithm}[ht]
\caption{\FourBranch}
\label{alg:combined}
\begin{algorithmic}[1]
\Require Public family $\F$ (with labels $G_1,\ldots,G_k$); all bidders active at price $0$
\State $m\leftarrow\lceil\log(8d)\rceil$
\State Draw a branch index $\kappa$ uniformly from $\{1,2,3,4\}$ \Comment{two fair coins}
\State \textbf{if} $\kappa=1$ \textbf{then} $\Singleton$ \Comment{Auction~\ref{alg:singleton}}
\State \textbf{if} $\kappa=2$ \textbf{then} $\HeadSample$ \Comment{Auction~\ref{alg:head}}
\State \textbf{if} $\kappa=3$ \textbf{then} $\HalfSample$ \Comment{Auction~\ref{alg:halfsample}}
\State \textbf{if} $\kappa=4$ \textbf{then} $\RoutedDisjoint$ \Comment{Auction~\ref{alg:routing}}
\end{algorithmic}
\end{algorithm}

We first bound the probability of a large sampling deviation when no head
is valuable.

\begin{lemma}[Small-head deviation bound]\label{lem:deviation}
Let $t>0$ and $m=\lceil\log(8d)\rceil$, and suppose that $t \ge  512f_m(v)$.
Let $D_j$ be defined as in $\HalfSample$. Then, for every label $j$,
$$
\Prob(D_j\ge t)\le\frac1{64d^2}.
$$
\end{lemma}

\begin{proof}
Fix a label $j$ and order its bidders by decreasing value,
writing $x_1\ge\cdots\ge x_s$.
If $v(G_j)<t$, then $D_j\le v(G_j)<t$, so the claim is immediate.
We may therefore assume $v(G_j)\ge t$, which implies $s>m$.

Let $h$ be the smallest index such that
$\sum_{\ell=1}^h x_\ell\ge t/2$, and set $z=x_h$.
Since
\[
\sum_{\ell=1}^m x_\ell\le f_m(v)\le\frac{t}{512},
\]
we have $h>m$. Moreover, by the ordering of the values,
\[
mz\le\sum_{\ell=1}^m x_\ell\le\frac{t}{512},
\qquad\text{so}\qquad
z\le\frac{t}{512m}.
\]

Recall that
$D_j=\sum_{\ell=1}^s x_\ell(3B_{i_\ell}-2)$,
where the $B_{i_\ell}$ are independent fair bits.
By the choice of $h$, the first $h-1$ bidders contribute
less than $t/2$ to $D_j$, regardless of their coin outcomes.
Thus, letting
\[
S=\sum_{\ell=h}^s x_\ell(3B_{i_\ell}-2),
\]
we have $\Prob(D_j\ge t)\le\Prob(S>t/2)$.

Write $w=\sum_{\ell=h}^s x_\ell$.
Each summand in $S$ has expectation $-x_\ell/2$
and lies in $[-2x_\ell,x_\ell]$.
Consequently, $\E[S]=-w/2$, and the event $S>t/2$
requires an upward deviation of at least $(t+w)/2$
from its expectation.
Hoeffding's inequality therefore gives
\[
\Prob(S>t/2)
\le
\exp\left(
-\frac{(t+w)^2}{18\sum_{\ell=h}^s x_\ell^2}
\right).
\]
Since $x_\ell\le z$ for every $\ell\ge h$, we have
$\sum_{\ell=h}^s x_\ell^2\le zw$.
Combining this with $(t+w)^2\ge4tw$ yields
\[
\begin{aligned}
\Prob(D_j\ge t)
\le \Prob(S>t/2)
\le \exp\left(-\frac{2t}{9z}\right)
\le e^{-2m}
\le\frac1{64d^2},
\end{aligned}
\]
where the last inequalities follow from
$z\le t/(512m)$ and $m\ge\log(8d)$.
\end{proof}

We can now prove our main result for general downward-closed constraints. 

\MainUpperBound*

\begin{proof}
Fix $v$ and let $\beta_m$ be as defined in \eqref{eq:beta-m-definition}. If $f(v)=0$ there is nothing to prove. Otherwise, let $\SW_\kappa$ be the welfare of branch $\kappa$ when run alone. Since only one branch is executed and welfare is nonnegative,
\begin{equation}\label{eq:branch-mixture}
\E\left[\SW\right]=\frac{1}{4}\sum_{\kappa=1}^4\E\left[\SW_\kappa\right]
\geq\frac{1}{4}\E\left[\SW_\kappa\right],\qquad\text{for each }\kappa.
\end{equation}

We now begin the case analysis described in \Cref{fig:cases}.
\paragraph{Case 1: a valuable head, $f_m(v)\geq f(v)/2560$.}
By the guarantee of Auction~\ref{alg:singleton} and \Cref{lem:head}
\begin{align*}
\mathbb{E}[\mathrm{SW}]
&\geq \frac{1}{4}V
+\frac{1}{4}\cdot
\frac{f_m(v)-2V}{12\beta_m}\\
&=\frac{1}{4}
\left(1-\frac{1}{6\beta_m}\right)V
+\frac{f_m(v)}{48\beta_m}\\
&\geq \frac{f_m(v)}{48\beta_m}\\
&\geq \frac{f(v)}{122880\beta_m}.
\end{align*}
where the second inequality uses $\beta_m>1$, and the final inequality uses $f_m(v)\geq f(v)/2560$.

In the remaining cases assume $f_m(v)<f(v)/2560$. 
Therefore, we also have $V <f(v)/2560$, 
where recall that $V = \max_i v_i$ is the maximum valued bidder. 
Let $t=f(v)/5$ and recall the definition of $D_j=X_j-2Y_j$ as in $\HalfSample$. 

\paragraph{Case 2: samples rarely mislead, $\Pr\left[\max_j D_j\geq t\right]\leq 1/2$.}
Lemma~\ref{lem:half} with $t=f(v)/5$ gives
\[
\E\left[\SW_3\right]
\geq\frac{f(v)/3-f(v)/5}{2}\left(1-\frac{9}{2560}-\frac{1}{2}\right)
=\frac{1271f(v)}{38400}\geq \frac{f(v)}{32}.
\]
Thus, by \eqref{eq:branch-mixture}, $\E\left[\SW\right]\geq f(v)/128\geq f(v)/(122880\beta_m)$.

\paragraph{Case 3: samples often mislead, $\Pr\left[\max_j D_j\geq t\right]>1/2$.}
Let $H:=\left\{j:v\left(G_j\right)\geq t\right\}$ be the sets with large value where $|H| = h$. 
If $j \notin H$, then $D_j\leq v\left(G_j\right)<t$, so $\Prob(D_j\ge t)=0$. 
The hypothesis of \Cref{lem:deviation} holds because $f_m(v)<f(v)/2560=t/512$. 
Consequently, the union bound gives
\[
\frac{1}{2}<\Pr\left[\max_j D_j\geq t\right] \leq \sum_{j\in H}\Prob(D_j\ge t)\leq\frac{h}{64d^2}.
\]
Thus $h>32d^2\geq d$. By \Cref{lem:routing},
$$
\E\left[\SW_4\right]\geq\frac{t}{64}=\frac{f(v)}{320}.
$$
Using \eqref{eq:branch-mixture} once more,
$$
\E[\SW]\ge\frac{f(v)}{1280}\ge\frac{f(v)}{122880\beta_m}.
$$
The three cases exhaust all profiles, proving the welfare bound. 
Since $m=\left\lceil\log(8d)\right\rceil$, 
\eqref{eq:beta-m-definition} gives $\beta_m=\Theta\left(\log\log d/\log\log\log d\right)$. 
This proves the main result.

\end{proof}

\section{An Optimal Super-constant Lower Bound}\label{sec:lower}
    
    By \Cref{thm:main}, the \textsc{FourBranch} algorithm achieves $O(\log\log k/\log\log\log k)$-approximation
    of the first-best welfare. In this section, we show that this is the best possible up to a constant factor: there are downward-closed families on which no randomized clock auction does better, even in the Bayesian model with a known i.i.d.\ prior. 
    We first state our lower bound, then describe the
    construction and prove the result.

\subsection{The Main Result}\label{sec:lb-main}
    
    Recall the Bayesian benchmarks of \Cref{sec:prelim}: for a family $\F$ and a prior $\cD$, $\mathrm{FB}(\F,\cD)=\E_{X\sim\cD}[f(X)]$ is the expected first-best welfare and $\mathrm{CB}(\F,\cD)$ is the best expected welfare achievable by a randomized clock auction. When we bound $\mathrm{CB}$ from above, we let clock auctions be as strong as possible: they know $\F$ and $\cD$, have unlimited computation, may continue to make offers after their active set has become feasible, and may serve any feasible subset of their active bidders.

\begin{restatable}{theorem}{MainLowerBound}
\label{thm:lb}
    For every $\gamma<1$ and every sufficiently large integer $k$, there exists a downward-closed family $\F$ with at most $k$ maximal feasible sets (so every bidder belongs to at most $k$ of them) and an i.i.d.\ prior $\cD$ supported on finitely many points of a public grid, such that
    \[
    \mathrm{FB}(\F,\cD)\  >\ \gamma\,\frac{\log\log k}{\log\log\log k}\ \mathrm{CB}(\F,\cD).
    \]
    Moreover, for every $\gamma<1$ there are such instances with $n$ bidders for arbitrarily large $n$ and $\mathrm{FB}(\F,\cD) >\gamma\,\frac{\log n}{\log\log n}\,\mathrm{CB}(\F,\cD)$.
\end{restatable}

The Bayesian statement implies the prior-free one by averaging.

\begin{restatable}{corollary}{Lowerboundpriorfree}
        [Prior-free lower bound]\label{cor:lb}
    For the instances of Theorem~\ref{thm:lb} and every randomized clock auction $\pi$, there is a value profile $v$ on the grid with
    \[
    \E_\omega[\SW_\pi(v;\omega)]\ <\ \frac{f(v)}{\kappa} \leq \frac{f(v)}{\kappa'},\qquad
    \kappa=\gamma\,\frac{\log\log k}{\log\log\log k},\ \kappa'=\gamma\, \frac{\log\log d}{\log\log\log d}
    \]
    and there is a value profile $v'$ on the grid with
    \[
    \E_\omega[\SW_\pi(v';\omega)]\ < \ \frac{f(v')}{\kappa''},\qquad \kappa''=\gamma\,\frac{\log n}{\log\log n}.
    \]
    Consequently, the approximation factor of \textup{\textsc{FourBranch}} in Theorem~\ref{thm:main} is optimal up to a constant factor.
\end{restatable}

\begin{proof}
    By \Cref{thm:lb}, $\E_{X\sim\cD}\bigl[f(X)/\kappa-\E_\omega[\SW_\pi(X;\omega)]\bigr]\ge\mathrm{FB}/\kappa-\mathrm{CB}>0$, so some profile in the support of $\cD$ makes the expression inside the expectation positive.
    In the same manner, 
     $\E_{X\sim\cD}\bigl[f(X)/\kappa''-\E_\omega[\SW_\pi(X;\omega)]\bigr]\ge\mathrm{FB}/\kappa''-\mathrm{CB}>0$,
     so some profile in the support of $\cD$ makes the expression inside the expectation positive.
\end{proof}
    
    The profile in \Cref{cor:lb} may depend on the auction, but the family $\F$ does not. Since every bidder of $\F$ belongs to at most $k$ maximal sets, \Cref{thm:main} applies to $\F$ and guarantees a factor of at most $O(\beta_m)$ with $m=\lceil\log(8k)\rceil$ (a smaller overlap only helps, because $\beta_m$ increases with $m$). Since $\beta_m=(1+o(1))\log\log k/\log\log\log k$, the two bounds differ by a factor of at most $O(1)$.
    
    The remainder of this section proves \Cref{thm:lb}. \Cref{sec:lb-instance} describes the instance and shows that price tests are coin tosses. \Cref{sec:lb-opt} shows that the optimum collects one portion per tier. \Cref{sec:lb-accounts} to \Cref{sec:lb-potential} bound every clock auction: \Cref{sec:lb-accounts} defines the accounts, \Cref{sec:lb-sparse} shows that few nodes of the tree are exceptional, and \Cref{sec:lb-potential} combines the two into a single potential. \Cref{sec:lb-proof} brings everything together.
    
\subsection{The Instance}\label{sec:lb-instance}

    The instance has two parameters: an integer $q\ge8$, which depends only on the desired constant $\gamma$, and the depth $L$ of the tree, which we take as large as needed for the fixed $q$. We set
    \begin{equation}\label{eq:lb-params}
    a:=\frac1q,\qquad M:=Lq^4,\qquad B:=L^3,\qquad \rho:=\frac aM,\qquad n:=B\rho^{-L}.
    \end{equation}
    
\paragraph{Values from coin tosses.} 
    For $j=0,1,\dots,L$, tier $j$ consists of the bidders with value 
    $$y_j:=M^{-j}.$$
    Every bidder privately tosses $L$ coins in a row, each showing heads with probability $\rho$, independently of everything else. Bidder $i$ belongs to tier $j$, and her value is $X_i=y_j$, when her first $L-j$ coins are heads and her next coin, if any, is a tail. Thus, tier $0$ consists of the bidders with $L$ heads, and the tiers have probabilities
    \begin{equation}\label{eq:iidDistribution}
    p_0=\rho^L,\qquad p_j=(1-\rho)\rho^{L-j}\quad(1\le j\le L).    
    \end{equation}
    Let $\mathcal D$ denote the resulting distribution of bidder values.     

\paragraph{The hierarchical family.} For $r=1,\dots,L$ let $K_r:=q^{4BM^{r-1}}$. The family is generated by Instance~\ref{alg:hier}.

\begingroup
\floatname{algorithm}{Instance}
\begin{algorithm}[ht]
\caption{\textsc{HierarchicalFamily}$(N;\,L,a,K_1,\dots,K_L)$}\label{alg:hier}
\begin{algorithmic}[1]
\State the root (depth $0$) is the set $N$ of all bidders
\For{$r=1,\dots,L$}
  \For{each node $S$ at depth $r-1$}
    \State create $K_r$ children of $S$ \Comment{the sub-clubs of $S$}
    \State each child contains every member of $S$ independently with probability $a$
  \EndFor
\EndFor
\State $\F\gets$ all subsets of the depth-$L$ nodes \Comment{leaves and their subsets}
\end{algorithmic}
\end{algorithm}
\endgroup

    All random choices are independent of each other and of the values. Once generated, the tree is public and fixed; we will show that some realization of it has all the properties we need. Different nodes may contain the same set of bidders, but we still treat them as different nodes. As in the overview, the passage from depth $r-1$ to depth $r$ is the \emph{$r$-th split}.

\paragraph{Price tests are coin tosses.} 
    An active bidder has \emph{cutoff} $j$ if her first $L-j$ coins are known to be heads, so that her value is known to be at least $y_j$. Initially every bidder has cutoff $L$, and an inactive bidder has state $\bot$.
    We may assume that every clock auction is a \emph{single-step clock}: in each step it picks an active bidder with some cutoff $j\ge1$ and offers her the price $y_{j-1}$, which reveals her next coin.
    We call such a step a \emph{price test}.
    With a head she accepts and moves to cutoff $j-1$, and with a tail she declines and becomes inactive (\Cref{fig:test}). Indeed, a price between two values in the support is equivalent to the larger one, a larger price increase can be replaced by successive single steps, simultaneous offers can be serialized, and the auction can ignore any extra information this reveals. An offer that reveals nothing, such as an offer above $1$, can be skipped, because the auction may simply leave that bidder out of the served set. The auction may stop at any time and serve any feasible set of active bidders. Each bidder receives at most $L$ offers, so every run has at most $nL$ steps. This reduction can only increase the welfare of the auction.

    The identity
    \begin{equation}\label{eq:lb-identity}
    M\rho=a
    \end{equation}
    is the heart of the construction: it makes a price test no more useful, on average, than a random split.
    A test multiplies a bidder's known value
    by $M$ with probability $\rho$, so on average it
    multiplies her expected known value by only $M\rho=a$,
    exactly as a random split does. This is a sense in which learning is destructive.

    By~\eqref{eq:lb-params}, \eqref{eq:iidDistribution}, and ~\eqref{eq:lb-identity},
    \begin{equation}\label{eq:lb-balance}
    np_0=B,\qquad np_j\,a^j=(1-\rho)BM^j\quad(1\le j\le L).
    \end{equation}
    Hence, a fraction $a^j$ of tier $j$ has about $BM^j$ members, each of value $M^{-j}$, so it is worth about $B$.

    There are $\bar K_r:=K_1K_2\cdots K_r$ nodes at depth $r$, and
    \begin{equation}\label{eq:lb-nodes}
        \log\bar K_r\ =\ 4B\log q\,\frac{M^r-1}{M-1}\ \le\ 8B\log q\,M^{r-1}.
    \end{equation}
    The maximal feasible sets are among the leaves, so $\F$ has at most $\bar K_L$ maximal sets, and every bidder belongs to at most $\bar K_L$ of them. The number $K_r$ is just large enough for some child to keep all of the about $2BM^{r-1}$ bidders of tiers $0,\dots,r-1$ that the optimum carries into the $r$-th split (\Cref{lem:lb-opt}).

\paragraph{Auction state and history.}
    After $t$ price tests, let $J^t=(J_i^t)_{i\in N}$
    denote the state of the auction, where
    $J_i^t=j\in\{0,\ldots,L\}$ means that bidder $i$
    is active with cutoff $j$, and $J_i^t=\bot$
    means that bidder $i$ is inactive.
    Initially, $J_i^0=L$ for every bidder $i$.
    
    Let $H_t$ denote the complete history after $t$
    price tests, including the realized public tree,
    the auction's random seed, and the sequence of
    tested bidders, offered prices, and acceptance
    or rejection outcomes. In particular, $J^t$
    is determined by $H_t$.

    At each step $t+1$ of a single-step clock, the coin
    revealed by the price test has never been seen before.
    Thus, conditional on $H_t$, the offer is accepted with
    probability exactly $\rho$.

    Similarly, given $H_t$, an active bidder $i$ with
    $J_i^t=j$ has at least $s$ further heads with
    probability $\rho^s$. Let $K$ be the number of
    consecutive further heads, with $K=j$ if all
    remaining coins are heads. Then
    $X_i=y_{j-K}=M^K y_j\le y_j\sum_{s=0}^{K}M^s$.
    Therefore, by~\eqref{eq:lb-identity},
    \begin{align}
    \E[X_i\mid H_t]
    &\le y_j\E\left[\sum_{s=0}^{K}M^s\mid H_t\right]\notag\\
    &=y_j\sum_{s=0}^{j}M^s\Pr(K\ge s\mid H_t)\notag\\
    &=y_j\sum_{s=0}^{j}(M\rho)^s\notag\\
    &\le \frac{y_j}{1-a}.\label{eq:lb-value}
    \end{align}

\subsection{The Optimum Collects One Portion per Tier}
\label{sec:lb-opt}
    
    In this section, we show that with high probability over the tree and bidders' values the optimum can collect roughly one portion of value $B$ from each tier. 
    The idea is to construct a path from the root to a leaf 
    while protecting the bidders collected along the way. 
    At each split, the branching rate is large enough that, 
    with overwhelming probability,
    some child retains all previously collected bidders.

\begin{lemma}[What the optimum gets]\label{lem:lb-opt}
Let $\varepsilon_L:=4/\sqrt B+L\exp(-q^{2B})$.
With probability at least $1-\varepsilon_L$ over the tree and the values,
some leaf contains bidders of total value at least $LB$.
\end{lemma}

\begin{proof}
We construct a path $S_0,S_1,\dots,S_L$ from the root to a leaf,
maintaining a \emph{protected group} of bidders along the way.
Initially, $S_0$ is the root and the group is empty.
For each $r=1,\dots,L$, we add all tier-$(r-1)$ bidders of
$S_{r-1}$ to the group and choose $S_r$ to be the first child
of $S_{r-1}$ containing the entire group.
If no such child exists, we say that the $r$-th split \emph{fails},
choose the first child as $S_r$, and discard from the group
any bidders missing from $S_r$.
After the last split, we also add all tier-$L$ bidders of $S_L$.
The resulting group is contained in $S_L$.

Let $T_j$ be the total number of tier-$j$ bidders and
let $N_j$ denote the number of tier-$j$ bidders in $S_j$.
Conditional on the tier labels and on all membership decisions of bidders in tiers $0,\dots,j-1$, the path through depth $j$ is determined, while the membership decisions of tier-$j$ bidders remain independent.
Each of these bidders survives that path with probability $a^j$.
Hence, conditional on the tier labels, $N_j$ has distribution $\mathrm{Bin}(T_j,a^j)$.
Since $T_j\sim \mathrm{Bin}(n,p_j)$, it follows that $N_j\sim\mathrm{Bin}(n,p_ja^j)$.
By~\eqref{eq:lb-balance}, the means are
$$
\mu_j:=\E[N_j]=
\begin{cases}
B, & j=0,\\
(1-\rho)BM^j, & 1\le j\le L.
\end{cases}
$$
Since $y_j=M^{-j}$, the expected value contributed by each
tier is $y_j\mu_j=B$ for $j=0$ and $(1-\rho)B$ for $j\ge1$.
We first bound the fluctuations in the tier counts. 
Although lower-value tiers contain many more bidders, 
their individual values are correspondingly smaller. 
Thus, what matters is not the deviation in the number of bidders, 
but the value represented by that deviation. 
We measure the total discrepancy in units of welfare:
$$
\Delta:=\sum_{j=0}^L y_j|N_j-\mu_j|.
$$
Since tier $j$ has expected size at most $BM^j$, 
its standard deviation is at most $\sqrt{BM^j}$. 
Each bidder in this tier has value $M^{-j}$, 
so the expected value of its deviation is at most $\sqrt B\,M^{-j/2}$. 
Summing over all tiers gives
$$
\begin{aligned}
\E[\Delta]
\le \sum_{j=0}^L y_j\sqrt{\mathrm{Var}(N_j)}
\le \sqrt B\sum_{j=0}^L M^{-j/2}
\le 2\sqrt B.
\end{aligned}
$$
Thus, even though there are $L+1$ tiers, 
their combined fluctuation is only of order $\sqrt B$, 
whereas each tier contributes expected welfare of order $B$.
By Markov's inequality,
$$
\Pr[\Delta>B/2]\le\frac4{\sqrt B}.
$$
Consequently, with probability at least $1-4/\sqrt B$,
the total loss in welfare due to fluctuations across all
tiers is at most half a portion.

We now turn our attention to bounding the probability of failure in each step.
We will show that, except with a further probability of at most $L\exp(-q^{2B})$, 
every split succeeds whenever $\Delta\le B/2$.
The key is to bound failures using only the deviations observed before each split. 
For $r=1,\dots,L$, define
$$
\Delta_{<r}:=\sum_{j<r}y_j|N_j-\mu_j|,
$$
which is determined before the $r$-th split.
Suppose that $\Delta_{<r}\le B/2$.
At this point, the protected group contains at most
$\sum_{j<r}N_j$ bidders. Since
$y_j\ge M^{-(r-1)}$ for every $j<r$,
$$
\begin{aligned}
\sum_{j<r}N_j
&\le \sum_{j<r}\mu_j+ |N_j -\mu_j| \\
&\le M^{r-1}\Delta_{<r} + \sum_{j<r}\mu_j\\
&\le \frac B2 M^{r-1} + \sum_{j<r}BM^j\\
&\le \left(\frac12 + \frac{M}{M-1}\right)BM^{r-1}\\
&\le 2BM^{r-1}.
\end{aligned}
$$
Thus, whenever the deviation accumulated before the $r$-th split is small, 
the protected group has at most $2BM^{r-1}$ members.
Conditional on the history before this split, 
its children are independent fresh samples. 
Each child contains the entire protected group with probability at least
$$
a^{2BM^{r-1}}=q^{-2BM^{r-1}}.
$$
Since $K_r=q^{4BM^{r-1}}$, the probability that none
of the children contains the group is at most
$$
\begin{aligned}
\left(1-q^{-2BM^{r-1}}\right)^{K_r}
\le \exp\left(-q^{2BM^{r-1}}\right)
\le \exp(-q^{2B}).
\end{aligned}
$$

Let $F_r$ denote the event that the $r$-th split fails.
Because $\Delta_{<r}$ is determined before this split,
the preceding bound implies
$$
\Pr[F_r\text{ and }\Delta_{<r}\le B/2]
\le \exp(-q^{2B}).
$$
Now, $\Delta\le B/2$ implies
$\Delta_{<r}\le B/2$ for every $r$.
Hence, by a union bound,
$$
\begin{aligned}
\Pr[\Delta\le B/2\text{ and some split fails}]
\le
\sum_{r=1}^L
\Pr[F_r\text{ and }\Delta_{<r}\le B/2]
\le L\exp(-q^{2B}).
\end{aligned}
$$
Combining this with the bound on $\Pr[\Delta>B/2]$,
we conclude that, with probability at least
$$
1-\frac4{\sqrt B}-L\exp(-q^{2B}),
$$
the total deviation is at most $B/2$ and no split fails.
On this event, every bidder added to the protected group remains in it until the leaf. 
Consequently, $S_L$ contains bidders of total value at least
$$
\begin{aligned}
\sum_{j=0}^L y_jN_j
\ge \sum_{j=0}^L y_j\mu_j-\Delta
\ge \bigl(1+(1-\rho)L\bigr)B-\frac B2
\ge LB,
\end{aligned}
$$
where the last inequality uses $\rho L=q^{-5}\le1/2$.
This proves the lemma.
\end{proof}

The separation between consecutive tier values is crucial
to the construction. At the $r$-th split, the protected group
contains bidders from tiers $0,\dots,r-1$, but its size is
dominated by the lowest-value tier, which has about
$BM^{r-1}$ bidders. The branching rate $K_r$ ensures that
some child retains this entire group with overwhelming
probability. Repeating this argument through all $L$ splits
collects one portion from each of the $L+1$ tiers, with the
extra portion absorbing the fluctuations in the tier counts
and the factor $1-\rho$ in~\eqref{eq:lb-balance}.

\subsection{Accounts}\label{sec:lb-accounts}
    
    We now turn to upper-bounding the welfare of clock auctions.
    Our main tool is an \emph{account} associated with each node
    of the tree. At depth $r$, each active bidder receives a
    \emph{credit} reflecting the welfare she could contribute
    if required to accept price $y_r$, given the information
    revealed so far. A bidder not yet known to have value at
    least $y_r$ would need further price tests, risking her exit.
    
    The logarithm of a node's account combines these credits
    with a penalty for depth. The accounts are designed to
    behave well under both price tests and random tree splits,
    while controlling conditional expected welfare at the leaves.
    We begin with a simple function that captures the uncertainty
    in whether a bidder's value reaches the scale $y_r$.

\paragraph{Tickets.}
    Suppose a bidder reaches the relevant value scale with
    probability $p$. A natural way to account for this
    uncertainty would be to multiply her credit by $p$.
    However, since our accounts (see below) are exponential, we need
    to control exponential credits rather than just their
    expectations.

    To this end, for $p\in[0,1]$, define
    \begin{equation}\label{eq:lb-ticket}
    C(p):=1+(e^a-1)p.
    \end{equation}
    We interpret $C(p)$ as the expected payoff of a
    \emph{ticket} that pays $e^a$ with probability $p$
    and $1$ otherwise. Taking its logarithm allows us
    to account for uncertainty while controlling
    exponential moments.

    The following two inequalities capture the properties
    we need for price tests and random tree splits.
\begin{lemma}[Tickets]\label{lem:lb-tickets}
    For all $b,p,\alpha\in[0,1]$,
    \begin{equation}\label{eq:lb-jensen}
    1-b+b\,(C(p))^\alpha\le (C(bp))^\alpha.
    \end{equation}
    Moreover, if $z\ge0$ and $Mz\le1$, then
    \begin{equation}\label{eq:lb-concave}
    C(Mz)\le C(z)^M.
    \end{equation}
\end{lemma}

\begin{proof}
    Since $C$ is affine and $C(0)=1$,
    we have $C(bp)=(1-b)C(0)+b\,C(p)=1-b+b\,C(p)$.
    Hence,
    $$ (C(bp))^\alpha = (1-b+b\,C(p))^ \alpha \geq  1-b+b\,(C(p))^\alpha,$$
    where the inequality follows from the concavity
    of $x\mapsto x^\alpha$ for $\alpha\in[0,1]$.
    For~\eqref{eq:lb-concave}, let $u:=(e^a-1)z$.
    Since $M\ge1$, Bernoulli's inequality gives
    $$
    C(z)^M=(1+u)^M\ge1+Mu=C(Mz).\qedhere
    $$
\end{proof}
    
    The first inequality controls the effect of revealing
    whether a ticket succeeds, while the second controls
    the effect of scaling its success probability by $M$.
    Together, they will ensure that neither price tests
    nor random tree splits increase the relevant
    exponential moments.

\paragraph{Credits.}
At depth $r$, the relevant value scale is $y_r=M^{-r}$.
For a bidder with cutoff $j$, define her \emph{credit} by
\begin{equation}\label{eq:lb-credit}
    \ell_r(j):=
    \begin{cases}
        a\,y_j, & j\le r,\\
        y_r\log C(\rho^{j-r}), & j>r,
    \end{cases}
    \qquad \ell_r(\bot):=0.
\end{equation}

When $j\le r$, the bidder is already known to have
value at least $y_r$, so we credit her with $a$ times
her known value. When $j>r$, she must obtain another
$j-r$ heads to reach $y_r$, an event of probability
$\rho^{j-r}$. We account for this uncertainty using
the logarithmic ticket value. The two formulas agree
at $j=r$, since $\log C(1)=a$.

The resulting credit is close to the natural linear
choice. Indeed, for every $p\in[0,1]$, concavity of $\log$ function
and $\log(1+x)\le x$ give
\[
    ap\le\log C(p)\le(e^a-1)p.
\]
Using $y_r\rho^{j-r}=a^{j-r}y_j$, for $j>r$ we obtain
\[
    a^{j-r+1}y_j
    \le \ell_r(j)
    \le \frac{e^a-1}{a}\,a^{j-r+1}y_j.
\]
Thus, the credit discounts the bidder's known value
by approximately one factor $a$ for each additional
level, matching the thinning probability in the tree.
The logarithmic correction is what makes the
exponential-moment bounds possible.

    \paragraph{Accounts.}
    Set
    $$h:=\frac{a^2B}{L}.$$
    For a node $S$ at depth $r$ and an auction state $J$,
    define its \emph{account} by
    \begin{equation}\label{eq:lb-account}
    A_S(J):=\exp\left(\sum_{i\in S}\ell_r(J_i)-rh\right).
    \end{equation}

    Thus the logarithm of the account sums the bidders'
    credits and charges a fee $h$ per level.
    The fee is chosen to offset the number of nodes at each
    depth. More precisely, the sparsity argument in
    Section~\ref{sec:lb-sparse} will use
    $hM^r\ge 3M^r\log n+\log\bar K_r$.
    The total fee along a root-to-leaf path is only
    $Lh=a^2B$, so this control comes at a small cost
    in the final welfare bound.

    We next establish three properties that make the accounts
    useful for bounding clock auctions. 
    First, the accounts are calibrated to welfare:
    the root account is initially small, while the
    credits at a leaf bound its conditional expected
    welfare after scaling and accounting for the
    depth penalty with a small additive term.
    Second, price tests cannot
    increase the account of a fixed node in expectation.
    Finally, random splits satisfy a strong moment bound,
    which will allow us to control the enormous number of
    nodes in the tree. Together, these properties let us
    bound the welfare of an adaptive clock auction by
    tracking the evolution of its accounts.
    
    \begin{lemma}[Account calibration]
\label{lem:lb-account-c}
    Fix any clock auction, and let $J^t$ and $H_t$ denote
    its state and history after $t$ steps, including the
    public tree and the auction's random seed.
    At the initial state, we have
    $\log A_{\mathrm{root}}(J^0)\le(e^a-1)B$
    and for every leaf $S$ and every step $t$,
    $$
    \E\left[\sum_{i\in S\text{ active}}X_i\Bigm|H_t \right]
    \le \frac{\log A_S(J^t)+a^2B}{a(1-a)}.
    $$
\end{lemma}

\begin{proof}
Initially every bidder has cutoff $L$, and the root
has depth $0$. Thus, by~\eqref{eq:lb-balance},
$$
\begin{aligned}
\log A_{\mathrm{root}}(J^0)
=n\log C(\rho^L)
\le n(e^a-1)\rho^L
=(e^a-1)B.
\end{aligned}
$$

At a leaf, every active bidder with cutoff $j$
has credit $\ell_L(j)=a y_j$.
Recall that by~\eqref{eq:lb-value}, 
a bidder with cutoff $j$ has a conditional expected value of at most
$$
\E[X_i\mid H_t] 
\le \frac{y_j}{1-a}
=\frac{\ell_L(j)}{a(1-a)}.
$$
Summing over the active bidders in $S$, and recalling
that inactive bidders have zero credit, gives
$$
\begin{aligned}
\E\left[
\sum_{i\in S\text{ active}}X_i
\Bigm|H_t
\right]
&\le\frac{1}{a(1-a)}
\sum_{i\in S}\ell_L(J_i^t)\\
&=\frac{\log A_S(J^t)+Lh}{a(1-a)}\\
&=\frac{\log A_S(J^t)+a^2B}{a(1-a)}.\qedhere
\end{aligned}
$$
\end{proof}

We next show that an auction cannot increase the expected
account of a fixed node by learning more about bidders.
A price test either removes a bidder, with probability
$1-\rho$, or raises her known value by a factor of $M$,
with probability $\rho=a/M$.
The credits are chosen so that this tradeoff never increases
the expected exponential credit, even when the auction
chooses its tests adaptively.

\begin{lemma}[Price-test stability]\label{lem:lb-account-a}
For every fixed node $S$ and every step $t$,
$$
\E[A_S(J^{t+1})\mid H_t]\le A_S(J^t)
$$
\end{lemma}

\begin{proof}
Fix a node $S$ at depth $r$. Since
$$
A_S(J)=e^{-rh}\prod_{i\in S}e^{\ell_r(J_i)},
$$
it suffices to consider the tested bidder.
If she does not belong to $S$, the account is unchanged.
Otherwise, let $j\ge1$ be her current cutoff.
With probability $\rho$ she advances to cutoff $j-1$,
and with probability $1-\rho$ her credit becomes $0$.

Suppose first that $j>r$, and set $p:=\rho^{j-r-1}$.
By the definition of the credits,
$$
e^{\ell_r(j-1)}=C(p)^{y_r},
\qquad
e^{\ell_r(j)}=C(\rho p)^{y_r},
$$
where the first identity also holds when $j-1=r$,
since $\log C(1)=a$.
Applying~\eqref{eq:lb-jensen} with $b=\rho$
and $\alpha=y_r$, we obtain
$$
\begin{aligned}
\E[e^{\ell_r(J_i^{t+1})}\mid H_t]
=1-\rho+\rho C(p)^{y_r}
\le C(\rho p)^{y_r}
=e^{\ell_r(j)}.
\end{aligned}
$$

If $j\le r$, let $u:=y_{j-1}=My_j\le1$.
By convexity of $u\mapsto e^{au}$ on $[0,1]$,
$$
e^{au}\le1+(e^a-1)u.
$$
Since $e^a-1\le1$ (by $q\geq 8$) and $\rho M=a$,
$$
\begin{aligned}
\E[e^{\ell_r(J_i^{t+1})}\mid H_t]
=1-\rho+\rho e^{au}
\le1+\rho(e^a-1)u
\le1+\rho u
\le e^{\rho u}
=e^{a y_j}
=e^{\ell_r(j)}.
\end{aligned}
$$
Thus, in either case, the tested bidder's expected
exponential credit does not increase.
All other factors remain unchanged, proving the lemma.
\end{proof}

Price-test stability controls how accounts change as the auction learns. 
We must also control how accounts vary
across the tree. Although each child retains only an
$a$-fraction of its parent's bidders in expectation,
some children may retain unusually valuable groups.
Because the auction can choose among enormously many
children, a bound on the expected account of a random
child is not enough. We need a sufficiently strong tail
bound to control these exceptional outcomes.

To obtain such a bound, we control the $M^r$-th moment
of the account ratio at depth $r$. This exponent is
chosen to match the value scale $y_r=M^{-r}$:
multiplying a credit by $M^r$ removes its value scale
and recovers the ticket function. As we will see,
this allows the identity $M\rho=a$ to relate the
accounts of a parent and its random child.

\begin{lemma}[High-moment bound for random splits]
\label{lem:lb-account-b}
Let $S$ be a node at depth $r-1$, fix a state $J$,
and let $D$ be a random child of $S$, containing
each member of $S$ independently with probability $a$.
Then
$$
\E_D\left[
\left(\frac{A_D(J)}{A_S(J)}\right)^{M^r}
\right]\le e^{-hM^r}.
$$
\end{lemma}

\begin{proof}
For each $i\in S$, let $\zeta_i$ indicate whether
bidder $i$ belongs to $D$. These indicators are
independent Bernoulli variables with mean $a$.
By the definition of the accounts,
$$
\left(\frac{A_D(J)}{A_S(J)}\right)^{M^r}
=e^{-hM^r}\prod_{i\in S}
\exp\left(M^r\zeta_i\ell_r(J_i)-M^r\ell_{r-1}(J_i)
\right).
$$
Since the state $J$ is fixed, the only randomness comes
from the independent indicators $\zeta_i$.
For each bidder, the expected contribution to the
numerator is
$$
\E_{\zeta_i}
\left[e^{M^r\zeta_i\ell_r(J_i)}\right]
=1-a+a e^{M^r\ell_r(J_i)}.
$$
Independence therefore gives
$$
\E_D\left[
\left(\frac{A_D(J)}{A_S(J)}\right)^{M^r}\right]
=e^{-hM^r}\prod_{i\in S}\frac{1-a+a e^{M^r\ell_r(J_i)}}{e^{M^r\ell_{r-1}(J_i)}}.
$$
Thus, it suffices to show that each factor in the
product is at most $1$, or equivalently, that
$$
1-a+a e^{M^r\ell_r(j)}
\le e^{M^r\ell_{r-1}(j)}
$$
for every bidder state $j$.

For $j=\bot$, both sides equal $1$.
For $j<r$, the credits agree:
$\ell_r(j)=\ell_{r-1}(j)=a y_j\ge0$,
so the inequality follows from
$1-a+a e^x\le e^x$ for $x\ge0$.

It remains to consider $j\ge r$.
Set $p:=\rho^{j-r}$.
Since $M^ry_r=1$ and $M^ry_{r-1}=M$,
the credit definitions give
$$
e^{M^r\ell_r(j)}=C(p),
\qquad
e^{M^r\ell_{r-1}(j)}=C(\rho p)^M.
$$
Thus, the $M^r$-th power removes the value scale
from the child's credit and leaves a single ticket,
while the parent's credit becomes the $M$-th power
of a ticket with success probability $\rho p$.

The desired inequality now follows from the affinity
of $C$, the identity $M\rho=a$, and the ticket
inequality~\eqref{eq:lb-concave}:
$$
\begin{aligned}
1-a+a e^{M^r\ell_r(j)}
=1-a+aC(p)
=C(ap)
=C(M\rho p)
\le C(\rho p)^M
=e^{M^r\ell_{r-1}(j)}.
\end{aligned}
$$
Every factor in the product is therefore at most $1$,
which proves the lemma.
\end{proof}

The high-moment bound gives the tail estimate we need.
By Markov's inequality, for every $x\ge1$ and
every fixed state $J$,
$$
\Pr_D\left[
A_D(J)>x e^{-h}A_S(J)
\right]\le x^{-M^r}.
$$
Thus, the probability that a random child has an
unusually large account decays with an exponent
that grows with its depth. Together with the fee $h$,
this decay will allow us to control the large number
of nodes in the tree. The next section makes this
uniform over all states, which is essential because
the auction may choose its actions after inspecting
the entire tree.

\subsection{Few Exceptional Nodes}\label{sec:lb-sparse}

The high-moment bound controls the account of a random child at any fixed state. 
To use this bound against a clock auction,
we need a stronger statement, the auction knows the realized
tree and may choose its offers based on its structure.
Consequently, the relevant state may depend on the tree.

We will show that, with high probability, 
the tree has few children whose accounts are unusually large relative to their parents, 
simultaneously at every possible state.
Allowing a small number of such exceptions is important,
while it would be too costly to rule out even one exception at every state, 
the probability of having many exceptions at the same state is small enough to union-bound over all states.

\begin{definition}
Fix a state $J\in\{0,\dots,L,\bot\}^n$.
A node $S$ at depth $r\ge1$ is \emph{exceptional at $J$} if
$$
A_S(J)>\frac{A_{\mathrm{par}(S)}(J)}{n^2},
$$
where $\mathrm{par}(S)$ denotes its parent.

We call a tree \emph{good} if, at every state $J$,
fewer than $n$ nodes are exceptional, and at the initial
state $J^0$ no node is exceptional.
\end{definition}

Thus, at every non-exceptional node, the account decreases by a factor of at least $n^2$ relative to its parent.
The following lemma shows that almost every realization of the tree satisfies this property, 
apart from fewer than $n$ exceptions at each state.

\begin{lemma}[Few exceptional nodes]\label{lem:lb-sparse}
For every fixed $q\ge8$ and all sufficiently large $L$,
the tree is good with probability at least $1-2/n^2$.
\end{lemma}

\begin{proof}
    Fix an arbitrary state $J$, independently of the random tree. 
    Imagine generating the tree one node at a time, 
    in an order in which every parent precedes its children.
    
    Consider a node $D$ at depth $r$, with parent $S$.
    Conditional on all nodes generated before $D$,
    the set $S$ is fixed, while $D$ is still a fresh random child of $S$.
    The high-moment bound of
    Lemma~\ref{lem:lb-account-b} therefore applies.
    By Markov's inequality and Lemma \ref{lem:lb-account-b},
    given the previously generated nodes, 
    the probability that $D$ is exceptional at $J$ is at most
    $$
    \Pr\left[ \left(\frac{A_D(J)}{A_S(J)}\right)^{M^r} >n^{-2M^r} \right]
    \le n^{2M^r}e^{-hM^r}.
    $$
    By~\eqref{eq:lb-nodes} and $M=Lq^4$,
    $$
\begin{aligned}
\frac{\log\bar K_r}{M^r}
\le \frac{8B\log q}{M}
=\frac{8L^2\log q}{q^4}
\le\frac{L^2}{2q^2}
 =\frac h2,
\end{aligned}
$$
where the second inequality uses
$16\log q\le q^2$ for $q\ge8$.
Moreover, since
$
n=B\rho^{-L}=L^3(Lq^5)^L
$,
we have $\log n=L\log L+O(L)$ for fixed $q$.
Thus $h/2=L^2/(2q^2)\ge3\log n$ for
all sufficiently large $L$.
Combining these bounds gives
\begin{equation}\label{eq:lb-fee}
hM^r\ge 3M^r\log n+\log\bar K_r
\qquad (r=1,\dots,L).
\end{equation}
Using this equation, we can bound
$$
n^{2M^r}e^{-hM^r}
\le \frac{n^{-M^r}}{\bar K_r}.
$$
Write
$$
u_r:=\frac{n^{-M^r}}{\bar K_r}.
$$

We next bound the probability of having many exceptional nodes at this fixed state.
For any set $T$ of distinct nonroot nodes, 
exposing its members in generation order and applying the conditional
bound above at each step gives
$$
\Pr[\text{every node in }T\text{ is exceptional at }J]
\le
\prod_{D\in T}u_{\mathrm{depth}(D)}.
$$
This argument does not require the exceptional-node events to be independent, 
the same bound holds conditional on everything revealed before each node.

If at least $n$ nodes are exceptional, 
some set of $n$ nodes must all be exceptional. 
A union bound over such sets therefore shows that
the probability that at least $n$ nodes are exceptional at $J$ is at most
$$
\sum_{\substack{T:\,|T|=n}}
\prod_{D\in T}u_{\mathrm{depth}(D)}
\le \left(\sum_{r=1}^L\bar K_r u_r\right)^n
= \left(\sum_{r=1}^L n^{-M^r}\right)^n
\le\left(Ln^{-M}\right)^n
\le n^{-2n},
$$
where the last inequality uses $n\ge L$ and $M\ge3$.

We can now take the union bound over all states.
Each bidder has $L+2$ possible states:
the cutoffs $0,\dots,L$ and the inactive state $\bot$.
Thus there are $(L+2)^n\le n^n$ possible vectors $J$.
It follows that
$$
\Pr[\text{some state has at least }n\text{ exceptional nodes}]
\le (L+2)^n n^{-2n}
\le n^{-n}
\le n^{-2}.
$$

It remains to rule out exceptional nodes at the
initial state $J^0$.
Applying the same fixed-state bound and summing
over all nodes except the root, we obtain
$$
\begin{aligned}
\E[\text{number of exceptional nodes at }J^0]
\le\sum_{r=1}^L\bar K_r u_r
=\sum_{r=1}^L n^{-M^r}
\le n^{-2}.
\end{aligned}
$$
Hence, by Markov's inequality, the probability that
even one node is exceptional at $J^0$ is at most $n^{-2}$.
Combining the two failure probabilities, 
the tree is good with probability at least
$$
1-n^{-2}-n^{-2}=1-\frac2{n^2}.\qedhere
$$
\end{proof}

The important point is that the conclusion holds
\emph{simultaneously for every state}, rather than
only for a state fixed in advance.
Once a good tree is realized, an auction may inspect
the entire tree and adapt its offers to its structure.
Whatever state it reaches, fewer than $n$ nodes
can be exceptional at that state.

\subsection{One Potential Bounds Every Clock Auction}
\label{sec:lb-potential}

We now combine the account bounds into a single potential
that controls every clock auction on a good tree.
The main difficulty is that an auction may change which
branches it pursues as it learns bidders' values.
Although the account of each fixed node cannot increase
in expectation, the auction may shift its attention to
nodes whose accounts have become unusually large.
We will show that the cost of this adaptation can be
paid for by the bidders who become inactive.

Fix a good tree. At a state $J$, let
$$
\mathcal R(J)
:=\{\mathrm{root}\}
\cup\{S:S\text{ is exceptional at }J\},
\qquad
\mathcal A(J)
:=\sum_{S\in\mathcal R(J)}A_S(J).
$$
We call $\mathcal R(J)$ the \emph{tracked set}.
Since the tree is good, $|\mathcal R(J)|\le n$.

The tracked accounts control every account in the tree.
Indeed, a node $S\notin\mathcal R(J)$ satisfies
$$
A_S(J)\le\frac{A_{\mathrm{par}(S)}(J)}{n^2}
<A_{\mathrm{par}(S)}(J).
$$
Thus a node with maximum account must belong to
$\mathcal R(J)$, and hence
\begin{equation}\label{eq:lb-tracked}
\begin{aligned}
A_S(J)&\le\mathcal A(J)
&&\text{for every node }S,\\
A_S(J)&\le\frac{\mathcal A(J)}{n^2}
&&\text{for every }S\notin\mathcal R(J).
\end{aligned}
\end{equation}

Because every feasible set is contained in a leaf,
\Cref{lem:lb-account-c} and
\eqref{eq:lb-tracked} imply that the conditional
welfare of any feasible set of active bidders
is at most
$$
\frac{\log\mathcal A(J)+a^2B}{a(1-a)}.
$$
It therefore remains to control $\log\mathcal A$
as the auction proceeds.

The obstacle is that the tracked set changes after
a price test. Each test has two possible outcomes,
and the union of their tracked sets contains at most
$2n$ nodes. Any of these nodes that was not previously
tracked had account at most $\mathcal A(J)/n^2$,
by~\eqref{eq:lb-tracked}. Thus switching to newly
tracked nodes can increase the expected tracked mass
by a factor of at most $1+2/n$, or its logarithm
by at most $2/n$.

To cover this cost, we give each active bidder a
reserve of $3/n$. A test makes its bidder inactive
with probability $1-\rho\ge2/3$, so the expected
reserve decreases by at least $2/n$, enough to pay
for the possible increase in the logarithmic account.

Let $\mathrm{act}(J)$ denote the number of active
bidders at state $J$, and define the \emph{potential}
$$
\Phi(J)
:=\log\mathcal A(J)
+\frac{3\,\mathrm{act}(J)}{n}.
$$

\begin{lemma}[The potential does not grow]
\label{lem:lb-potential}
On a good tree, every step of every single-step
clock satisfies
$$
\E[\Phi(J^{t+1})\mid H_t]\le\Phi(J^t).
$$
Moreover,
$$
\Phi(J^0)=\log A_{\mathrm{root}}(J^0)+3.
$$
\end{lemma}

\begin{proof}
Fix the history $H_t$, including the auction's
random seed, so the next tested bidder is determined.
Let $J^+$ and $J^-$ be the states resulting from
a head and a tail, respectively, and set
$$
U:=\mathcal R(J^+)\cup\mathcal R(J^-).
$$
The set $U$ is determined by $H_t$ and has at most
$2n$ nodes. Moreover, whichever outcome occurs,
the next tracked set is contained in $U$.

Since all accounts are positive,
$$
\begin{aligned}
\E[\mathcal A(J^{t+1})\mid H_t]
&\le
\sum_{S\in U}\E[A_S(J^{t+1})\mid H_t]\\
&\le
\sum_{S\in U}A_S(J^t)\\
&\le
\mathcal A(J^t)
+2n\cdot\frac{\mathcal A(J^t)}{n^2}\\
&=
\left(1+\frac2n\right)\mathcal A(J^t).
\end{aligned}
$$
The second inequality follows from
\Cref{lem:lb-account-a}, since $U$
is fixed conditional on $H_t$.
For the third, the nodes already in
$\mathcal R(J^t)$ contribute at most
$\mathcal A(J^t)$, while each of the at most
$2n$ remaining nodes contributes at most
$\mathcal A(J^t)/n^2$ by~\eqref{eq:lb-tracked}.

By Jensen's inequality and $\log(1+x)\le x$,
$$
\E[\log\mathcal A(J^{t+1})\mid H_t]
\le
\log\E[\mathcal A(J^{t+1})\mid H_t]
\le
\log\mathcal A(J^t)+\frac2n.
$$

On the other hand, the tested bidder becomes
inactive with probability $1-\rho$.
Consequently,
$$
\begin{aligned}
\E\left[
\frac{3\,\mathrm{act}(J^{t+1})}{n}
\Bigm|H_t
\right]
&=
\frac{3\,\mathrm{act}(J^t)}{n}
-\frac{3(1-\rho)}{n}\\
&\le
\frac{3\,\mathrm{act}(J^t)}{n}
-\frac2n,
\end{aligned}
$$
where we used $\rho=1/(Lq^5)\le1/3$.
Adding the two inequalities proves
$$
\E[\Phi(J^{t+1})\mid H_t]\le\Phi(J^t).
$$

Finally, because the tree is good, no node is
exceptional at $J^0$. Thus
$\mathcal R(J^0)=\{\mathrm{root}\}$.
All $n$ bidders are initially active, so
$$
\Phi(J^0)
=\log A_{\mathrm{root}}(J^0)+3.
$$
\end{proof}

The lemma shows that each test pays for its own
adaptation. The auction may redirect its attention
toward newly exceptional nodes, but the resulting
increase in expected logarithmic account is covered
by the reserve lost when the tested bidder declines.
Since the initial total reserve is only $3$,
this adaptation incurs only a constant additive cost.

We can now bound the welfare of the entire auction.

\begin{proposition}[Clock bound]\label{prop:lb-clock}
On a good tree, every randomized clock auction has
expected welfare at most
$$
\frac{(e^a-1+a^2)B+3}{a(1-a)}.
$$
\end{proposition}

\begin{proof}
Fix the auction's random seed, so its behavior is
determined by the history of price tests.
By Section~\ref{sec:lb-instance}, it suffices
to consider a single-step clock.

Let $\tau$ be its stopping time. Since each bidder
receives at most $L$ offers, $\tau\le nL$.
By \Cref{lem:lb-potential},
$\Phi(J^t)$ is a supermartingale until the auction
stops. Because $\tau$ is bounded, optional stopping
gives
$$
\E[\Phi(J^\tau)]
\le\Phi(J^0)
\le(e^a-1)B+3,
$$
where the second inequality follows from
\Cref{lem:lb-account-c}.

For completeness, the stopping argument can be
seen directly by keeping the state fixed after
time $\tau$. Since $\{\tau>t\}$ is determined
by $H_t$,
$$
\E\bigl[ \mathbf 1_{\{\tau>t\}}(\Phi(J^{t+1})-\Phi(J^{t}))\bigm|H_t\bigr]
=\mathbf 1_{\{\tau>t\}}\,\E\bigl[\Phi(J^{t+1})-\Phi(J^t)\bigm|H_t\bigr]
\le0.
$$
Summing over $t=0,\dots,nL-1$ yields the
claimed bound on $\E[\Phi(J^\tau)]$.

At termination, the auction serves a feasible
set of active bidders. Choose a leaf $S_\tau$
containing this set. After fixing the auction's
random seed, this choice can be made from the
stopping history $H_\tau$.

By \Cref{lem:lb-account-c}
and~\eqref{eq:lb-tracked},
$$
\begin{aligned}
\E[\SW\mid H_\tau]
&\le
\frac{\log A_{S_\tau}(J^\tau)+a^2B}
{a(1-a)}\\
&\le
\frac{\log\mathcal A(J^\tau)+a^2B}
{a(1-a)}\\
&\le
\frac{\Phi(J^\tau)+a^2B}
{a(1-a)}.
\end{aligned}
$$
Taking expectations and using the bound on the
stopped potential, we obtain
$$
\E[\SW]
\le
\frac{\E[\Phi(J^\tau)]+a^2B}{a(1-a)}
\le
\frac{(e^a-1+a^2)B+3}{a(1-a)}.
$$
This holds for every fixed random seed.
Averaging over the auction's randomization
proves the proposition.
\end{proof}

The bound has three contributions.
The initial root account contributes at most
$(e^a-1)B=aB+O(a^2B)$; the depth fees contribute
$a^2B$; and the reserve contributes only $3$.
After converting credits to welfare, the bound is
$$
\bigl(1+O(a)\bigr)B+O(1/a).
$$
Thus, for fixed $q$ and sufficiently large $L$,
every clock auction obtains approximately one
portion of welfare, whereas the optimum obtains
$L$ portions.

\subsection{Proof of the Main Result}\label{sec:lb-proof}

We now combine the preceding bounds to prove
\Cref{thm:lb}. The optimum obtains welfare
of order $LB$ with high probability, while every
clock auction obtains only $O(B)$ welfare on a good
tree. We first show that some realization of the
tree satisfies both guarantees. We then express
the resulting factor of order $L$ in terms of
the number of bidders and maximal feasible sets.

Recall that $a=1/q$, and define
$$
R_q:=\frac{e^a-1+a^2}{a(1-a)}.
$$
Since $e^a-1+a^2=a+O(a^2)$, we have
$R_q\to1$ as $q\to\infty$. Thus, by choosing
$q$ sufficiently large, the constant in the
clock-auction upper bound can be made arbitrarily
close to one.

\begin{theorem}[Explicit lower bound]
\label{thm:lb-explicit}
Fix an integer $q\ge8$. For all sufficiently
large $L$, some realization $\F$ of
Instance~\ref{alg:hier}, with parameters
as in~\eqref{eq:lb-params}, satisfies
$$
\mathrm{FB}(\F,\cD)\ \ge\ \Bigl(1-\varepsilon_L-\frac2{n^2}\Bigr)LB\qquad\text{and}\qquad\mathrm{CB}(\F,\cD)\ \le\ \Bigl(R_q+\frac3{a(1-a)B}\Bigr)B.
$$
Moreover,
$$
\log n=L\log L+O(L),
\qquad
\log\log\bar K_L\le L\log L+O(L),
$$
where the constants implicit in $O(\cdot)$
depend only on $q$.
\end{theorem}

\begin{proof}
Let $G$ be the event that the random tree is good.
By Lemma~\ref{lem:lb-sparse},
$$
\Pr[G]\ge1-\frac2{n^2}.
$$
On the other hand, \Cref{lem:lb-opt}
shows that, with probability at least
$1-\varepsilon_L$ over the tree and bidders'
values, some leaf has welfare at least $LB$.
Consequently,
$$
\Pr[G\text{ and }f(X)\ge LB]
\ge1-\varepsilon_L-\frac2{n^2}.
$$

We use this joint guarantee to select a fixed tree.
Since the prior is independent of the tree,
the expected first-best welfare, averaged over
good realizations, satisfies
$$
\begin{aligned}
&\E_{\mathrm{tree}}
\left[
\1_G\,\mathrm{FB}(\F,\cD)
\right]\\
&\qquad=
\E_{\mathrm{tree},X}
\left[
\1_G f(X)
\right]\\
&\qquad\ge
LB\cdot\Pr[G\text{ and }f(X)\ge LB]\\
&\qquad\ge
\left(1-\varepsilon_L-\frac2{n^2}\right)LB.
\end{aligned}
$$
Because $\Pr[G]\le1$, there must be a good
realization whose expected first-best welfare
is at least the final expression. Fix such
a realization and let $\F$ be its induced
downward-closed family.

Since the tree is good,
\Cref{prop:lb-clock} bounds the
welfare of every randomized clock auction:
$$
\begin{aligned}
\mathrm{CB}(\F,\cD)
&\le
\frac{(e^a-1+a^2)B+3}{a(1-a)}\\
&=
\left(R_q+\frac3{a(1-a)B}\right)B.
\end{aligned}
$$
Thus both welfare bounds hold for the same
fixed family $\F$.

It remains to estimate the instance size.
By~\eqref{eq:lb-params},
$$
\begin{aligned}
\log n
&=\log B+L\log(1/\rho)\\
&=3\log L+L\log(Lq^5)\\
&=L\log L+O(L).
\end{aligned}
$$
Similarly, by~\eqref{eq:lb-nodes},
$$
\begin{aligned}
\log\log\bar K_L
&\le
\log(8B\log q)+(L-1)\log M\\
&=
\log(8L^3\log q)
+(L-1)\log(Lq^4)\\
&=L\log L+O(L).
\end{aligned}
$$
This proves the theorem.
\end{proof}

We now derive the asymptotic lower bounds.
The explicit theorem gives a welfare ratio
approaching $L/R_q$ for fixed $q$, while the
instance-size parameters grow on the scale
$L\log L$. Choosing $q$ controls the leading
constant, and choosing $L$ determines the
desired instance size.

\begin{proof}[Proof of \Cref{thm:lb}]
Fix $\gamma<1$. Since $R_q\to1$ as
$q\to\infty$, we can choose an integer
$q\ge8$ and constants $\nu,\nu'\in(0,1)$
such that
$$
\frac{(1-\nu)(1-\nu')}{R_q}>\gamma.
$$
Fix these choices for the remainder of the proof.

As $L\to\infty$, we have
$$
\varepsilon_L+\frac2{n^2}\longrightarrow0,
\qquad
\frac3{a(1-a)B}\longrightarrow0.
$$
Therefore, \Cref{thm:lb-explicit}
gives, for every sufficiently large $L$,
an instance satisfying
$$
\begin{aligned}
\frac{\mathrm{FB}(\F,\cD)}
{\mathrm{CB}(\F,\cD)}
&\ge
\frac{1-\varepsilon_L-2/n^2}
{R_q+3/(a(1-a)B)}\,L\\
&\ge
\frac{1-\nu}{R_q}\,L.
\end{aligned}
$$
For these instances, we also have
\begin{equation}\label{eq:lb-ratio}
\begin{gathered}
\frac{\mathrm{FB}(\F,\cD)}
{\mathrm{CB}(\F,\cD)}
\ge\frac{1-\nu}{R_q}\,L,\\
\log n=L\log L+O(L),\\
\log\log\bar K_L\le L\log L+O(L).
\end{gathered}
\end{equation}

\paragraph{Lower bound in terms of $k$.}
Given sufficiently large $k$, set
$$
x:=\log\log k,
\qquad
L:=\left\lfloor(1-\nu')\frac{x}{\log x}\right\rfloor.
$$
Since $L\log L\le(1-\nu')x$ and $O(L)=o(x)$,
\eqref{eq:lb-ratio} gives
$$
\log\log\bar K_L
\le(1-\nu')x+o(x)<x.
$$
Thus $\F$ has at most $\bar K_L\le k$ maximal
feasible sets. Moreover, by~\eqref{eq:lb-ratio},
$$
\frac{\mathrm{FB}(\F,\cD)}{\mathrm{CB}(\F,\cD)}
\ge\frac{1-\nu}{R_q}L
>\gamma\frac{\log\log k}{\log\log\log k}
$$
for all sufficiently large $k$, by our choice
of $q,\nu,\nu'$.

\paragraph{Lower bound in terms of $n$.}
As $L\to\infty$ with $q$ fixed,
\eqref{eq:lb-ratio} implies
$$
\frac{\log n}{\log\log n}=(1+o(1))L.
$$
Hence, for all sufficiently large $L$,
$$
\frac{\mathrm{FB}(\F,\cD)}{\mathrm{CB}(\F,\cD)}
\ge\frac{1-\nu}{R_q}L
>\gamma\frac{\log n}{\log\log n},
$$
again by our choice of $q,\nu,\nu'$.
Since $n\to\infty$, this gives instances
with arbitrarily large numbers of bidders.
\end{proof}

While the lower bounds in this section apply only to clock auctions, in Appendix \ref{app:osp:section} we extend this result to the class of \emph{all} OSP mechanisms.  In particular, we show when bidder value distributions are atomless that for any OSP mechanism (satisfying no-negative transfers and individual rationality) there exists a clock auction achieving weakly higher expected welfare.  We then show how to adapt our lower bound construction to use atomless distributions without affecting the guarantee.  As a result, we are able to conclude the following corollary of \Cref{thm:lb}:

\begin{corollary}
    There exist downward-closed constraints $\F$ with at most $k$ maximal feasible sets over $n$ bidders (so every bidder belongs to at most $k$ of them) and a distribution $D$ such that, when all bidders' values are drawn i.i.d.\ from $D$, the expected welfare obtained by any OSP mechanism is an $\Omega\!\left(\frac{\log{(n)}}{\log\log{(n)}}\right)$-approximation of the expected optimum.  Likewise, there is a construction with the same distribution such that the expected welfare obtained by any OSP mechanism is  an $\Omega\!\left(\frac{\log\log{(k)}}{\log\log\log{(k)}}\right)$-approximation of the expected optimum.
\end{corollary}

We refer the reader to Appendix \ref{app:osp:section} for the formal theorem statements and proof details.

\section*{AI Methodology}
The randomized clock auctions for disjoint maximal feasible sets (\Cref{sec:disjoint}) and the high-level structure of the lower-bound construction (\Cref{sec:lower}) were developed by the authors without AI assistance. Beyond that, we used generative AI tools (GPT-6) to derive the mechanisms for the upper bound of \Cref{sec:downward-closed}, as well as the analysis and on exposition in the rest of the paper. We used the analysis generated by the AI tools as a starting point and went through multiple iterations and transformations until we converged to the final form, aiming to optimize intuition and readability. All proofs and references were checked by the authors, who take full responsibility for the paper.

\bibliographystyle{alpha}
\bibliography{bib}

\appendix

\section{Welfare Lower Bounds for Normalized OSP Mechanisms}
\label{app:osp:section}
    
    We extend the clock-auction lower bound to normalized obviously strategyproof
    (OSP) mechanisms. The argument has two steps. First, under independent
    atomless priors, we simulate the expected welfare of any such mechanism by
    an ascending clock auction. Second, we perturb the finite-support hard prior from \cref{sec:lower}
    so that it becomes atomless while preserving the clock lower bound. The
    result applies to universally OSP mechanisms, including mechanisms that know
    the prior, and yields lower bounds in the number of bidders, the number of
    maximal feasible sets, and their maximum overlap.

    Since our upper bound was obtained through an ascending clock auction which is an OSP mechanism, the result in this section resolves the welfare approximation ratio for randomized OSP mechanisms for binary single-parameter allocation problems.
    
\subsection{Model and Bayesian simulation}
\label{app:osp:model}
We begin by recapping the relevant preliminaries and definitions herein for ease and clarity of presentation.
    Let $N=[n]$, let
    $\mathcal F\subseteq 2^N$ be the nonempty downward-closed feasibility family,
    and let $G_1,\ldots,G_k$ be its distinct maximal feasible sets. Thus
    \[
     v(S)=\sum_{i\in S}v_i,
     \qquad
     f(\mathbf v)=\max_{S\in\mathcal F}v(S)
                 =\max_{j\in[k]}v(G_j),
    \]
    and
    \[
     \Gamma_i=\{j\in[k]:i\in G_j\},
     \qquad d=\max_{i\in N}|\Gamma_i|\le k.
    \]
    When the family varies, we write $k(\mathcal F)$ and $d(\mathcal F)$ for
    these same parameters.
    
    For the simulation, bidder $i$ has value $v_i\in\Theta_i$, where
    $\Theta_i\subseteq\mathbb R_{\ge0}$ is an interval, possibly unbounded
    above. Every individual value is finite.

A deterministic mechanism $\mathcal M$ is an
extensive-form game with prescribed value-dependent
strategies. On a valuation profile $\mathbf v$,
prescribed play produces a feasible allocation
$\mathbf x(\mathbf v)\in\{0,1\}^n$ and payments
$\mathbf p(\mathbf v)$ made by the bidders.
At a terminal history $h$, let $\mathbf x(h)$
denote its allocation vector. Bidder $i$ has utility $v_i x_i(\mathbf{v})-p_i(\mathbf{v})$, and the
social welfare of $\mathcal M$ is
\[
    \mathrm{SW}_{\mathcal M}(\mathbf v)
    =\sum_{i\in N}v_i x_i(\mathbf v).
\]

\begin{definition}[Obvious Strategyproofness (OSP)]
\label{app:osp:definition}
For each bidder $i$ and value $v_i\in\Theta_i$, let
$s_i(v_i)$ denote her prescribed (truth-telling) strategy. Fix an alternative strategy $s_i'$ and an information
set $I$ that is an earliest point of departure of
$s_i(v_i)$ and $s_i'$: both strategies can reach $I$
and prescribe different actions there. The strategy $s_i(v_i)$ is \emph{obviously dominant}
if, for every such $s_i'$ and $I$,
\[
\inf_{\substack{h\in I\\ s_{-i}}}
u_i(h;s_i(v_i),s_{-i})
\;\ge\;
\sup_{\substack{h\in I\\ s_{-i}}}
u_i(h;s_i',s_{-i}),
\]
where $u_i(h;s_i,s_{-i})$ is bidder $i$'s utility,
evaluated at value $v_i$, from the outcome induced
by the specified strategies starting at history $h$.
The comparisons range over all compatible histories
in $I$ and all strategies $s_{-i}$ of the other bidders.

A mechanism is \emph{obviously strategyproof (OSP)}
if the prescribed strategy of every bidder is
obviously dominant for every value in her domain.
\end{definition}

    We assume perfect recall and
    finite prescribed play on every value profile.
     Nonterminating deviations receive no service
    and make no payment. All strategies, outcome rules, and operations below
    are assumed measurable.
    
    We call $\mathcal M$ \emph{normalized} if, for every profile and bidder,
    \begin{equation}\label{app:osp:normalization}
     0\le p_i(\mathbf v)\le v_i x_i(\mathbf v).
    \end{equation}
    This is ex-post individual rationality and no-negative-transfers. In
    particular, a losing bidder pays zero. A randomized mechanism is
    \emph{universally OSP} if it draws a random seed independently of the values
    and every fixed seed induces an OSP mechanism. For such mechanisms,
    normalization, perfect recall, and finite prescribed play are required for
    every fixed seed.
    
    Clock auctions are denoted by $\pi$, their random seed by $\omega$,
    and their terminal winner set by $W_\pi(\mathbf v;\omega)$. Prices start at zero, offers to each bidder are
    nondecreasing, and bidder $i$ accepts price $p$ exactly when $v_i\ge p$.
    A rejecting bidder exits permanently. All bidders still active at
    termination are served and pay their last accepted prices; nonwinners
    pay zero. We allow the formal execution to continue after the active set
    first becomes feasible.

Recall:
\begin{align*}
 \mathrm{FB}(\mathcal F,\mathcal D)
 &=\mathbb E_{\mathbf X\sim\mathcal D}[f(\mathbf X)],\\
 \mathrm{CB}(\mathcal F,\mathcal D)
 &=\sup_{\pi}\mathbb E_{\mathbf X\sim\mathcal D,\omega}
       [\mathrm{SW}_{\pi}(\mathbf X;\omega)],\\
 \mathrm{SW}_{\pi}(\mathbf v;\omega)
 &=\sum_{i\in W_\pi(\mathbf v;\omega)}v_i.
\end{align*}
    The supremum ranges over adaptive randomized clock auctions. 
    Throughout, a seed is independent of the values; its randomness
    is included whenever it appears in the expectation.
    
\begin{theorem}[Bayesian welfare simulation]
\label{app:osp:simulation}
    Let $\mathcal D=\bigotimes_{i\in N}\mathcal D_i$, where each $\mathcal D_i$ is atomless on
    $\Theta_i$ and has finite first moment. For every normalized OSP mechanism
    $\mathcal M$ satisfying the assumptions above, there is a randomized ascending clock
    auction $\pi$, depending on $\mathcal M$ and $\mathcal D$, such that
    \begin{equation}\label{app:osp:simulation-equality}
     \mathbb E_{\mathbf X\sim\mathcal D,\omega}
       [\mathrm{SW}_{\pi}(\mathbf X;\omega)]
     =\mathbb E_{\mathbf X\sim\mathcal D}[\mathrm{SW}_{\mathcal M}(\mathbf X)].
    \end{equation}
    The same holds for normalized universally OSP mechanisms, with expectation
    also over their random seed. In particular, every such mechanism satisfies
    \begin{equation}\label{app:osp:simulation-upper-bound}
     \mathbb E_{\mathbf X\sim\mathcal D,\omega}
       [\mathrm{SW}_{\mathcal M}(\mathbf X;\omega)]
     \le \mathrm{CB}(\mathcal F,\mathcal D).
    \end{equation}
\end{theorem}
    
    We prove the deterministic case first.

    Given an OSP mechanism $\mathcal M$ and a distribution $\mathcal D$,
    we provide a clock auction that simulates the behavior of $\mathcal{M}$.
    The OSP mechanism $\mathcal{M}$ obtains information by observing the output actions of $s_i(v_i)$ at every history in which $i$ is called to act, and these actions can be arbitrary.
    By contrast, a clock auction has to simulate $\mathcal{M}$'s execution only by increasing prices. 
    Hence, the challenge is to simulate bidders' actions with the limited clock trajectory information while avoiding causing the
    bidders to exit the auction.

\subsection{The local structure of a normalized OSP mechanism}
\label{app:osp:local-structure}

Consider an arbitrary OSP mechanism. Fix a history $h$ at which bidder $i$ is called to act and a nonempty product set
$R=\prod_j R_j$ of value profiles that all reach $h$ under prescribed strategy play.
Some factors may be singletons. Write $a_h(t)$ for the action prescribed
to value $t\in R_i$ at $h$, and write $R_{-i}=\prod_{j\ne i}R_j$.
If $a_h(t)\ne a_h(t')$, OSP implies, for every
$\mathbf w,\mathbf w'\in R_{-i}$,
\begin{equation}\label{app:osp:local-inequality}
 t x_i(t,\mathbf w)-p_i(t,\mathbf w)
 \ge t x_i(t',\mathbf w')-p_i(t',\mathbf w').
\end{equation}
The opponents' profiles on the two sides
of \eqref{app:osp:local-inequality} need not coincide.

A value $t\in R_i$ is \emph{potentially winning} if
$x_i(t,\mathbf w)=1$ for some $\mathbf w\in R_{-i}$, and is
\emph{potentially losing} if $x_i(t,\mathbf w)=0$ for some such
$\mathbf w$. A \emph{certain winner} is never losing on $R_{-i}$,
and a \emph{certain loser} is never winning on $R_{-i}$.

\begin{lemma}[Threshold dichotomy]\label{app:osp:threshold}
Suppose $R_i$ is an interval, and let $P\subseteq R_i$ be the nonempty
set of potentially winning values. Set $q=\inf P$. Every $t<q$ in $R_i$
is a certain loser, every $t>q$ in $R_i$ is potentially winning, and at
least one of the following holds:
\begin{enumerate}
 \item Every $t>q$ in $R_i$ is a certain winner.
 \item All values in $P$ take one common action at $h$.
\end{enumerate}
\end{lemma}

\begin{proof}
Fix a profile $\mathbf w$ of the other bidders and two values $s,t$ of
bidder $i$. We show that
\begin{equation}\label{app:osp:dominance}
 t x_i(t,\mathbf w)-p_i(t,\mathbf w)
 \ge t x_i(s,\mathbf w)-p_i(s,\mathbf w).
\end{equation}
The plays of $(t,\mathbf w)$ and $(s,\mathbf w)$ coincide until the first
history at which bidder $i$ moves and the two values choose different
actions. If there is no such history, the two plays coincide, and
\eqref{app:osp:dominance} holds with equality. Otherwise, both strategies
reach this history, so, by perfect recall, its information set is an
earliest point of departure between the truthful strategy of $t$ and the
deviation ``play as $s$''. The two sides of \eqref{app:osp:dominance} are
one truthful outcome and one deviating outcome from this point, both
evaluated at the true value $t$. Since OSP requires the worst truthful
outcome to be at least the best deviating outcome,
\eqref{app:osp:dominance} follows.

\smallskip\noindent
Fix $\mathbf w$ and values $s<t$. Applying \eqref{app:osp:dominance} once
to the truthful value $t$ and once to the truthful value $s$ gives
\begin{align*}
 t x_i(t,\mathbf w)-p_i(t,\mathbf w)
 &\ge t x_i(s,\mathbf w)-p_i(s,\mathbf w),\\
 s x_i(s,\mathbf w)-p_i(s,\mathbf w)
 &\ge s x_i(t,\mathbf w)-p_i(t,\mathbf w).
\end{align*}
Adding these inequalities cancels the payments and gives
$(t-s)\bigl(x_i(t,\mathbf w)-x_i(s,\mathbf w)\bigr)\ge0$. Since $t-s>0$, we get
\begin{equation}\label{app:osp:monotone}
x_i(s,\mathbf w)\le x_i(t,\mathbf w)
 \qquad\text{for every }\mathbf w.
\end{equation}

\smallskip\noindent
The set $P$ is an upper set of $R_i$: if $s\in P$ and $t\in R_i$ with
$t>s$, choose $\mathbf w\in R_{-i}$ with $x_i(s,\mathbf w)=1$; then
\eqref{app:osp:monotone} gives $x_i(t,\mathbf w)=1$, so $t\in P$.
If $t\in R_i$ and $t<q$, then $t\notin P$, because $q$ is a lower bound of
$P$; hence $x_i(t,\mathbf w)=0$ for every $\mathbf w\in R_{-i}$, and $t$ is
a certain loser. If $t\in R_i$ and $t>q$, then $t$ is not a lower bound of
$P$, because $q$ is the greatest one; hence some $s\in P$ satisfies
$s<t$, and $t\in P$ because $P$ is an upper set. This proves the
assertions below and above $q$.

\smallskip\noindent
It remains to show that if the first alternative fails, then the second
one holds. Suppose that some $t>q$ in $R_i$ is not a certain winner, and
fix $\mathbf w_t\in R_{-i}$ with $x_i(t,\mathbf w_t)=0$. Normalization
gives $0\le p_i(t,\mathbf w_t)\le t\cdot0$, so $p_i(t,\mathbf w_t)=0,$
and the truthful value $t$ obtains utility $0$ against $\mathbf w_t$.
For each $r\in P$, fix a winning continuation $\mathbf w_r\in R_{-i}$,
that is, one with $x_i(r,\mathbf w_r)=1$, and set
$\widehat p_r=p_i(r,\mathbf w_r)$. Normalization gives $0\le\widehat p_r\le r.$

\smallskip\noindent
We claim that, for every $r\in P$,
\begin{equation}\label{app:osp:payment-comparison}
 a_h(r)\ne a_h(t)\quad\Longrightarrow\quad \widehat p_r\ge t.
\end{equation}
Suppose that $a_h(r)\ne a_h(t)$, and apply
\eqref{app:osp:local-inequality} to the truthful value $t$ against
$\mathbf w_t$ and the deviation to $r$ against $\mathbf w_r$. Note that we have,
\[
 0
 =t x_i(t,\mathbf w_t)-p_i(t,\mathbf w_t)
 \ge t x_i(r,\mathbf w_r)-p_i(r,\mathbf w_r)
 =t-\widehat p_r,
\]
so $\widehat p_r\ge t$. In words, the truthful value $t$ may lose and get
$0$, while imitating $r$ may let her win at price $\widehat p_r$; OSP rules
out that this imitation is profitable.

\smallskip\noindent
Note that, there is some $s\in P$ with $s<t$ and
$\widehat p_s\le s<t$, so \eqref{app:osp:payment-comparison} rules out
$a_h(s)\ne a_h(t)$. Hence $a_h(s)=a_h(t)$, and we set
$a^*:=a_h(s)=a_h(t)$. 

Suppose, for contradiction, that some $r\in P$ has $a_h(r)\ne a^*$. On the
one hand, $a_h(r)\ne a_h(t)$, so \eqref{app:osp:payment-comparison} gives
$\widehat p_r\ge t$. On the other hand, $a_h(r)\ne a_h(s)$, so
\eqref{app:osp:local-inequality}, applied to the truthful value $r$
against $\mathbf w_r$ and the deviation to $s$ against $\mathbf w_s$,
gives
\[
 r-\widehat p_r
 =r x_i(r,\mathbf w_r)-p_i(r,\mathbf w_r)
 \ge r x_i(s,\mathbf w_s)-p_i(s,\mathbf w_s)
 =r-\widehat p_s,
\]
because both continuations are winning. Hence, we have that,
$\widehat p_r\le\widehat p_s\le s<t$. The two bounds give
$t\le\widehat p_r<t$, a contradiction. Therefore every $r\in P$ takes the
action $a^*$, which is the second alternative.
\end{proof}

\subsection{The clock simulator}
\label{app:osp:simulator}
 
For an interval $I$, write $I^{<q}=I\cap(-\infty,q)$ and
$I^{>q}=I\cap(q,\infty)$. Let
$\mathcal D_i^I$ be the prior
of bidder $i$ conditioned on $I$, that is, her posterior once all that is
known about her value is that it lies in $I$.
 
\paragraph{Idea.}
The simulator runs $\mathcal M$ step by step, but it learns about the
bidders only through price offers, as a clock auction must. By
\cref{app:osp:threshold}, this loses nothing as long as a bidder's
allocation status is still open: a single offer at the threshold $q$ either
determines her status or leaves her next action independent of her exact
value. Once her status is determined, however, $\mathcal M$ may still use
her value, for instance to decide how to treat the other bidders. If she
becomes a certain loser while she is still active (rule~2 below), the
simulator can afford to lose her: it reveals her value by raising her price
until she rejects, and it uses this true value for the rest of the
simulation. In the other cases, the clock cannot learn her value without
cost, because a bidder who has rejected an offer has left, and raising the
price of a certain winner may make her leave. There, the simulator stops
consulting the bidder and feeds $\mathcal M$ an imagined value drawn from
her posterior instead.
Section~\ref{app:osp:resampling} shows that this replacement does not
change the expected welfare.
 
\paragraph{State.}
The simulator maintains a history $h$ of $\mathcal M$, which is the
simulated play so far; a set $U$ of unresolved bidders, whose allocation
status is still open; and, for each $i\in U$, an interval $I_i$ of the
values of $i$ that are consistent with the offers she has accepted so far.
By \emph{resolving} bidder $i$, we record her final
allocation status $B_i\in\{0,1\}$ and her final interval $J_i$, remove her
from $U$, and assign her a proxy value $Y_i\in J_i$, which represents her in
the rest of the simulation. A bidder is resolved in one of two ways.
\begin{itemize}
 \item \emph{By revelation} (rule~2 below): the simulator runs
   $\operatorname{Reveal}(i)$ and sets $Y_i=v_i$, her true value.
 \item \emph{By sampling} (all other resolutions): the simulator draws
   $Y_i$ from $\mathcal D_i^{J_i}$ with fresh randomness. This proxy is
   consistent with everything the simulator has learned about her, and,
   given this information, it has the same distribution as her true value
   (\cref{app:osp:posterior}).
\end{itemize}
After resolution, $\mathcal M$ is simulated with $Y_i$, and the actual
value of $i$ is never queried again; any answers to the terminal cleanup
offers are likewise ignored by the simulation.
 
Initially, $h$ is the root, $U=N$, and $I_i=\Theta_i$: nothing is known
yet, and all bidders are active at price zero. The compatible profile set is
\[
 R=\prod_{i\in U}I_i\times\prod_{i\notin U}\{Y_i\}.
\]
It contains the value profiles that are consistent with everything the
simulator has observed, revealed, or drawn so far: an unresolved bidder may
have any value in her interval, and a resolved bidder is represented by her
proxy value. Potential and certain winners below are defined with respect
to $(h,R)$; for instance, a value of bidder $i$ is a certain winner if
$\mathcal M$ allocates to $i$ for every compatible profile of the other
bidders.
 
\paragraph{Rules.}
At a nonterminal history where bidder $i$ moves, the simulator acts as
follows.
\begin{enumerate}
 \item If $i\notin U$, advance to $(h,a_h(Y_i))$. Her status is already
   resolved, so her move is simulated with her proxy value, and no offer is
   made.
 \item If $i\in U$ and she has no potentially winning value, she loses on
   every compatible profile, so losing her costs nothing. Run
   $\operatorname{Reveal}(i)$, which raises her price continuously from her
   last accepted price until she rejects and thereby reveals her value
   $v_i$. Resolve her by revelation, with $B_i=0$, $J_i=I_i$, and
   $Y_i=v_i$.
 \item Otherwise, let $P$ be her potentially winning values and offer her
   the price $q=\inf P$. By \cref{app:osp:threshold}, every value
   below $q$ is a certain loser and every value above $q$ is potentially
   winning, so this single offer separates the two groups.
   \begin{itemize}
    \item If she rejects, her value is below $q$, so she is a certain loser:
      resolve her by sampling, with $B_i=0$ and $J_i=I_i^{<q}$.
    \item If she accepts and every value in $I_i^{>q}$ is a certain winner,
      she wins whatever happens next: resolve her by sampling, with
      $B_i=1$ and $J_i=I_i^{>q}$.
    \item In the remaining case, her status is still open. However, the
      second alternative of \cref{app:osp:threshold} holds, so all
      her potentially winning values take the same action $a^*$ at $h$.
      The simulator thus knows her move without knowing her exact value:
      it replaces $I_i$ by $I_i^{>q}$ and advances to $(h,a^*)$.
   \end{itemize}
   The value $q$ itself is not classified by the lemma; it has probability
   zero under the atomless prior, so excluding it from both intervals
   changes nothing.
\end{enumerate}
While a bidder is unresolved, the simulator therefore learns about her only
through the offers $q$, and these offers never decrease, since each new
threshold is at least the lower end of her current interval. In this
phase, the simulator behaves exactly like a clock auction. The only
information that $\mathcal M$ uses and a clock cannot obtain concerns the
bidders resolved by sampling, and this is precisely what their proxies
supply.
 
Resolving a bidder leaves $h$ unchanged: her next simulated moves are then
handled by the first rule, using $Y_i$. Since $Y_i\in J_i$, this simulated
move is consistent with everything the simulator has learned about her.
 
\paragraph{Termination and cleanup.}
Upon reaching a terminal history $h$, the allocation of $\mathcal M$ is
determined, so the simulator resolves every remaining bidder $i\in U$ by
sampling, with $B_i=x_i(h)$ and $J_i=I_i$. The simulation of $\mathcal M$
is over at this point, so these new proxies are never used; drawing them only
makes the statements below uniform. Finally, let $S=\{i:B_i=1\}$ be
the set of simulated winners. A clock auction serves every bidder who is
still active at termination, so the simulator must remove all other active
bidders: it runs $\operatorname{RetainOnly}(S)$ and serves $S$ at its
bidders' last accepted prices. Bidders resolved by revelation, and bidders
who rejected an offer, have already left. Every bidder in $S$ is still
active at this point, since a rejection would have resolved her as a loser
(\cref{app:osp:validity}).
 
The simulator aborts if some update produces an interval of zero
$\mathcal D_i$-probability, on which the posterior is undefined, or if a
revealed value $v_i$ lies outside $I_i$, which can happen only if $v_i$
equals a threshold that $i$ accepted earlier. An aborted run executes
$\operatorname{RetainOnly}(\varnothing)$ and serves nobody. Aborting is
only a formal safeguard: we show below that it has probability zero under
$\mathcal D$.
 
\begin{lemma}[Validity and termination]\label{app:osp:validity}
The simulator, including its terminal $\operatorname{RetainOnly}$
operation, is an ascending clock auction that terminates on every value
profile. On every run that is not aborted, the completed proxy profile
$\mathbf Y$ satisfies $B_i=x_i(\mathbf Y)$ for every bidder $i$.
\end{lemma}
 
\begin{proof}
We first show the invariant that, on every run that is not aborted, every
profile in the current product set $R$ reaches the current simulated
history $h$. This holds initially. Resolving a bidder only shrinks $R$,
since $Y_i\in J_i\subseteq I_i$ for both kinds of resolution; for a
resolution by revelation, $Y_i=v_i\in I_i=J_i$ because the run is not
aborted. If a resolved bidder moves, all profiles in $R$ share her proxy
value and therefore take the same action. If an unresolved bidder accepts
and remains unresolved, \cref{app:osp:threshold} gives one common
action for all values in her new interval. Hence every step preserves the
invariant.
 
Next, we show that the simulation terminates. An aborted run stops
immediately. Each execution of $\operatorname{Reveal}(i)$ ends when the
price reaches the finite value $v_i$, and each iteration either resolves a
bidder or extends $h$. Suppose that a run that is not aborted never
terminates. Since there are only $n$ bidders, $h$ then extends along an
infinite path. We construct a single profile $\mathbf z$ that belongs to
$R$ at every step along this path. If bidder $j$ is eventually resolved,
set $z_j=Y_j$; this proxy value lies in $J_j$ and hence in all of her
earlier intervals. If $j$ is never resolved and her interval changes only
finitely often, let $z_j$ be any point of her final interval, which is
nonempty because it has positive probability. Otherwise, her cutoff
thresholds keep increasing, so each of them lies strictly below their
supremum. Since she accepted every offer, her actual value $X_j$ is at
least this supremum and therefore strictly exceeds every threshold; set
$z_j=X_j$. Then $\mathbf z$ belongs to every successive $R$, and by the
invariant, its prescribed play in $\mathcal M$ follows the entire infinite
path. This contradicts the assumption that prescribed play is finite on
every profile.
 
Consequently, every run that is not aborted assigns all proxy values. Each
final proxy value belongs to every earlier interval of its bidder, so the
final vector $\mathbf Y$ belongs to every earlier product set $R$. A bidder
resolved with status zero is a certain loser throughout the product set at
her resolution; this covers both rule~2, where no value of $I_i$ is
potentially winning, and a rejected offer. A bidder resolved with status
one is a certain winner. At a terminal history, the allocation is already
fixed. Since $\mathbf Y$ lies in all of these product sets,
$B_i=x_i(\mathbf Y)$ for every $i$; in particular, the selected set is
feasible.
 
Finally, we check that the simulator is a valid ascending clock auction.
After bidder $i$ accepts a price $q$, her unresolved interval lies strictly
above $q$. Hence any later offer to her satisfies
$\inf P\ge\inf I_i\ge q$, and $\operatorname{Reveal}(i)$ raises her price
continuously from her last accepted price. So the prices of every bidder
are nondecreasing. A bidder who rejects, either an offer $q$ or during
$\operatorname{Reveal}(i)$, is resolved as a loser and never receives
another offer. Therefore every bidder in $S$ remains active until the
terminal cleanup, which freezes all intended winners. The operation
$\operatorname{RetainOnly}(S)$ removes all other active bidders by offers
that they actually reject, terminates on every profile of finite values,
and changes neither the selected set nor the prices of the winners. An
aborted run uses $S=\varnothing$, which is feasible by downward closure.
Hence the terminal active set is exactly the served set, as the
preliminaries require. This proves that the complete clock auction is
valid and terminates.
\end{proof}
 
\subsection{Posterior resampling preserves welfare}
\label{app:osp:resampling}

    The simulation transcript $H$ records the offers and their answers,
    all recorded statuses and intervals, all proxy values, all simulated
    actions, and the observations obtained from revelation operations.
    It ends before the terminal cleanup, so the answers obtained by
    $\operatorname{RetainOnly}$ are not included.
    
    Each ordinary price offer, its answer, and the corresponding interval
    update are recorded together as one entry.
    At each resolution, we first record $(B_i,J_i)$ and set $I_i=J_i$.
    For a resolution by sampling, the next entry records the fresh draw
    $Y_i$.
    For a resolution by revelation, this first entry is recorded before
    revelation begins; the entire operation $\operatorname{Reveal}(i)$,
    together with the assignment $Y_i=X_i$, constitutes one subsequent
    entry, with no intermediate transcript entries.
    A bidder is \emph{unsampled} until the entry assigning her proxy value
    is completed.

\begin{lemma}[Product posterior]\label{app:osp:posterior}
At every transcript entry, almost surely, conditional on $H$, the true
values of the unsampled bidders are independent, and each unsampled bidder
$i$ has conditional distribution $\mathcal D_i^{I_i}$. Moreover, almost surely,
every interval used for sampling has positive prior probability, and every
revealed value lies in the interval of its bidder.
\end{lemma}
 
\begin{proof}
We proceed via induction over the transcript entries, using the convention above.
Initially, the assertion follows from independence of the priors
and $I_i=\Theta_i$ for every bidder.

Suppose that the assertion holds conditional on the current
transcript. If an ordinary price $q$ is offered to an unsampled
bidder $i$, then both $i$ and $q$ are determined by that transcript.
The answer therefore conditions only on
$X_i\ge q$ or $X_i<q$.
Since $D_i^{I_i}$ is atomless,
$\Pr(X_i=q\mid H)=0$.
Thus, almost surely, acceptance replaces the $i$th factor by
$D_i^{I_i>q}$, while rejection replaces it by
$D_i^{I_i<q}$.
The other factors remain unchanged and independent.
These are precisely the interval updates recorded together with
the answers.

Recording a status and interval $(B_i,J_i)$ reveals no additional
information, because these are determined by the preceding
transcript. The same holds for recording a simulated action.

Next consider a resolution by sampling.
Immediately before the draw, bidder $i$ is still unsampled and
her recorded interval is $I_i=J_i$.
Conditional on the transcript, the simulator draws $Y_i$ from
$D_i^{J_i}$ using fresh randomness independent of the true values.
Recording this draw therefore does not change the conditional joint
distribution of the other unsampled bidders.
Removing $i$ from the unsampled set preserves the asserted product
form.

For a resolution by revelation, let $H_-$ denote the transcript
immediately before the revelation entry.
Conditional on $H_-$, the induction hypothesis makes $X_i$
independent of the other unsampled true values and gives it distribution
$D_i^{I_i}$.
In particular, $X_i\in I_i$ almost surely.
Given $H_-$, the entire revelation record, including the assignment
$Y_i=X_i$, is a measurable function of $X_i$ alone.
Conditioning on this record therefore leaves the joint distribution of the
other unsampled bidders unchanged.
Bidder $i$ ceases to be unsampled at the same entry, so no posterior
assertion about her is needed after her value has been revealed.

Finally, at an ordinary price query, an answer whose conditional
probability is zero occurs with probability zero.
Every interval used for sampling is either an initial interval
or is obtained through the preceding interval updates.
Consequently, almost surely, every sampling interval has positive
prior probability.
The induction also shows that every revealed value belongs to its
recorded interval almost surely.
Taking the union of the null exceptional events over the countably
many transcript entries proves the assertions simultaneously and
shows that aborting has probability zero.
\end{proof}

\begin{lemma}[Resampling identity]\label{app:osp:resampling-identity}
The completed proxy profile satisfies $\mathbf Y\sim\mathcal D$, and for
every bidder $i$,
\begin{equation}\label{app:osp:bidder-welfare}
 \mathbb E[B_iX_i]=\mathbb E[B_iY_i].
\end{equation}
\end{lemma}
 
\begin{proof}
At termination, every bidder $i$ is either resolved by revelation or sampling.
If bidder $i$ is resolved by revelation, then $Y_i=X_i$. If she is resolved
by sampling, let $K_i$ be the transcript immediately after $(B_i,J_i)$ is
recorded and before $Y_i$ is drawn. Conditional on $K_i$,
\cref{app:osp:posterior} gives $X_i\sim\mathcal D_i^{J_i}$, while the
sampling rule draws $Y_i\sim\mathcal D_i^{J_i}$ independently. The fresh
proxy is also conditionally independent of the other unsampled true values.
These conditional statements are taken at a random time, namely the
resolution of $i$. This causes no difficulty: we can condition separately on
each possible entry index, which is finite by
\cref{app:osp:validity}.
 
To prove $\mathbf Y\sim\mathcal D$, let $\sigma(1),\ldots,\sigma(n)$ be the
order in which the proxy values are assigned, and let $\mathbf Z^\ell$ be
the vector that consists of the proxy values of
$\sigma(1),\ldots,\sigma(\ell)$ and the true values of the remaining
bidders. Thus $\mathbf Z^0=\mathbf X$ and $\mathbf Z^n=\mathbf Y$. If
$\sigma(\ell)$ is resolved by revelation, then
$Y_{\sigma(\ell)}=X_{\sigma(\ell)}$, so $\mathbf Z^\ell=\mathbf Z^{\ell-1}$.
Otherwise, conditional on the transcript just before the $\ell$th
assignment, the earlier proxy values are fixed, and the remaining true
values are independent with their truncated distributions. Replacing the true value
of $\sigma(\ell)$ by its fresh proxy therefore preserves the conditional
joint distribution of the whole vector. In both cases, $\mathbf Z^{\ell-1}$ and
$\mathbf Z^\ell$ have the same unconditional distributions. Iterating over $\ell$
proves $\mathbf Y\sim\mathcal D$.
 
Finally, if $i$ is resolved by revelation, then
\eqref{app:osp:bidder-welfare} holds trivially, because $Y_i=X_i$; in fact,
both sides vanish, since $B_i=0$. Otherwise, $B_i$ is $K_i$-measurable,
and $X_i$ and $Y_i$ have the same conditional distribution given $K_i$. Thus
\[
 \mathbb E[B_iX_i]
 =\mathbb E\bigl[B_i\mathbb E[X_i\mid K_i]\bigr]
 =\mathbb E\bigl[B_i\mathbb E[Y_i\mid K_i]\bigr]
 =\mathbb E[B_iY_i].
\]
Integrability follows from the finite first moments. Note that the
conditioning must take place before $Y_i$ is drawn: later simulated moves
can reveal information about $Y_i$ that they do not reveal about $X_i$.
\end{proof}
 
\begin{proof}[Proof of Theorem~\ref{app:osp:simulation}]
Since aborting has probability zero, Lemmas~\ref{app:osp:validity}
and~\ref{app:osp:resampling-identity} give
\begin{align*}
 \mathbb E[\mathrm{SW}_{\pi}(\mathbf X;\omega)]
 &=\sum_i\mathbb E[B_iX_i]
 =\sum_i\mathbb E[B_iY_i] = \mathbb E [\sum_i x_i(\mathbf Y) Y_i]\\
 &=\mathbb E[\mathrm{SW}_{\mathcal M}(\mathbf Y)]
 =\mathbb E_{\mathbf X\sim\mathcal D}[\mathrm{SW}_{\mathcal M}(\mathbf X)].
\end{align*}
For a universally OSP mechanism, first draw its random seed $\omega_0$
independently of the values, and then apply the deterministic construction
to $\mathcal M_{\omega_0}$. Each resulting clock auction terminates, and
averaging its welfare equality over $\omega_0$ proves the randomized
assertion. Finally, \eqref{app:osp:simulation-upper-bound} follows because
$\pi$ is a clock auction in the format over which $\mathrm{CB}$ is defined.
\end{proof}

\subsection{Removing atoms from the hard prior}
\label{app:osp:smoothing-section}
 
The hard prior of the clock lower bound has finite support, so
Theorem~\ref{app:osp:simulation} does not apply to it directly. We now show
that adding arbitrarily small independent noise makes the prior atomless,
while the first-best welfare does not decrease and the welfare of every
clock auction increases by at most a small, uniform amount.
 
\begin{lemma}[Additive smoothing]\label{app:osp:smoothing}
Let $\mathbf X\sim\mathcal D_0$ be a prior on nonnegative values with finite
first moments, and fix $\varepsilon>0$. Independently of $\mathbf X$,
sample independent noise terms $\eta_i\sim\operatorname{Unif}[0,\varepsilon]$
for all $i$, set $\widetilde X_i=X_i+\eta_i$, and let
$\mathcal D_\varepsilon$ be the distribution of $\widetilde{\mathbf X}$. Then
\begin{align}
 \mathrm{FB}(\mathcal F,\mathcal D_0)
 &\le\mathrm{FB}(\mathcal F,\mathcal D_\varepsilon)
 \le\mathrm{FB}(\mathcal F,\mathcal D_0)+n\varepsilon,
 \label{app:osp:smoothing-fb}\\
 \mathrm{CB}(\mathcal F,\mathcal D_\varepsilon)
 &\le\mathrm{CB}(\mathcal F,\mathcal D_0)+n\varepsilon.
 \label{app:osp:smoothing-cb}
\end{align}
If $\mathcal D_0$ is a product prior, then $\mathcal D_\varepsilon$ is a
product prior and atomless; if $\mathcal D_0$ is i.i.d., then
$\mathcal D_\varepsilon$ is i.i.d. and atomless.
\end{lemma}
 
\begin{proof}
For every $\mathbf v\ge0$ and $\boldsymbol{\eta}\in[0,\varepsilon]^n$,
adding $\boldsymbol{\eta}$ increases the value of every set by at most
$n\varepsilon$, so
$f(\mathbf v)\le f(\mathbf v+\boldsymbol{\eta})\le f(\mathbf v)+n\varepsilon$.
Taking expectations proves \eqref{app:osp:smoothing-fb}.
 
For \eqref{app:osp:smoothing-cb}, fix any ascending clock auction $\pi$ for
the perturbed prior. We construct an ascending clock auction
$\widehat\pi$ on the original values, which samples $\boldsymbol{\eta}$
internally and simulates $\pi$. Whenever $\pi$ offers bidder $i$ the
virtual price $p$, $\widehat\pi$ offers her the actual price
$\widehat p=\max\{0,p-\eta_i\}$. Since $X_i\ge0$,
\begin{equation}\label{app:osp:translated-offer}
 X_i\ge\max\{0,p-\eta_i\}
 \quad\Longleftrightarrow\quad X_i+\eta_i\ge p.
\end{equation}
Thus every simulated offer receives exactly the answer that $\pi$ would
receive on $\mathbf X+\boldsymbol{\eta}$, and by induction, the simulated
histories, rejections, active bidders, and final served sets coincide as
well. For a fixed $\eta_i$, the translated price is nondecreasing in $p$, so
$\widehat\pi$ makes nondecreasing offers. If $\pi$ runs
$\operatorname{Reveal}(i)$, then $\widehat\pi$ runs
$\operatorname{Reveal}(i)$ from the translated price and passes the virtual
value $X_i+\eta_i$ to its simulation of $\pi$; by
\eqref{app:osp:translated-offer}, this is exactly what $\pi$ observes on
$\mathbf X+\boldsymbol{\eta}$. It charges its winners their last
accepted actual prices, so it is a valid ascending clock auction, and it
terminates whenever $\pi$ does. In particular, $\widehat\pi$ never needs to
know $X_i$ directly.
 
Let $\omega$ be the seed of $\pi$, and let
$\widehat\omega=(\boldsymbol{\eta},\omega)$ be the seed of
$\widehat\pi$. The two auctions have the common winner set
$S=W_\pi(\mathbf X+\boldsymbol{\eta};\omega)
   =W_{\widehat\pi}(\mathbf X;\widehat\omega)$.
Thus, pathwise,
\[
 \mathrm{SW}_{\pi}(\mathbf X+\boldsymbol{\eta};\omega)
 =\sum_{i\in S}(X_i+\eta_i)
 \le\mathrm{SW}_{\widehat\pi}(\mathbf X;\widehat\omega)+n\varepsilon.
\]
Taking expectations and then the supremum over $\pi$ proves
\eqref{app:osp:smoothing-cb}. The bound is uniform over all clock
auctions, including those designed specifically for $\mathcal D_\varepsilon$.
 
Independence is preserved, since the pairs $(X_i,\eta_i)$ are independent
across bidders whenever the $X_i$ are. For every real $t$,
$\Pr[X_i+\eta_i=t]=\mathbb E[\Pr[\eta_i=t-X_i\mid X_i]]=0$, so each
smoothed marginal is atomless. Finally, identical original marginals and
identical noise distributions give identical smoothed marginals.
\end{proof}

\subsection{The OSP lower bound}
\label{app:osp:lower-bound-section}
 
\begin{theorem}[Transfer of a strict clock lower bound]
\label{app:osp:transfer}
Let $\mathcal D_0$ be a finitely supported product prior on nonnegative
values, and suppose that, for some $\beta>0$,
\begin{equation}\label{app:osp:strict-clock-gap}
 \mathrm{FB}(\mathcal F,\mathcal D_0)
 >\beta\mathrm{CB}(\mathcal F,\mathcal D_0).
\end{equation}
Then there is a single product atomless prior $\mathcal D$ such that every
normalized universally OSP mechanism $\mathcal M$ on $\mathbb R_{\ge0}^n$
satisfying the assumptions of Section~\ref{app:osp:model} obeys
\begin{equation}\label{app:osp:bayesian-lower-bound}
 \mathbb E_{\mathbf X\sim\mathcal D,\omega}[\mathrm{SW}_{\mathcal M}(\mathbf X;\omega)]
 <\frac{\mathbb E_{\mathbf X\sim\mathcal D}[f(\mathbf X)]}{\beta}.
\end{equation}
Consequently, each such $\mathcal M$ has a value profile $\mathbf v$ with
$f(\mathbf v)>0$ and
\begin{equation}\label{app:osp:pointwise-lower-bound}
 \mathbb E_\omega[\mathrm{SW}_{\mathcal M}(\mathbf v;\omega)]<\frac{f(\mathbf v)}{\beta}.
\end{equation}
If $\mathcal D_0$ is i.i.d., then $\mathcal D$ can be chosen to be i.i.d.
If $\mathcal D_0$ is supported on strictly positive profiles, the same
statement holds for mechanisms whose type domains are $\mathbb R_{>0}$.
\end{theorem}
 
\begin{proof}
Write $F_0=\mathrm{FB}(\mathcal F,\mathcal D_0)$ and
$C_0=\mathrm{CB}(\mathcal F,\mathcal D_0)$. Since $\mathcal D_0$ has finite
support, both quantities are finite, and \eqref{app:osp:strict-clock-gap}
gives $F_0/\beta-C_0>0$. Choose
\[
 \varepsilon=\frac{F_0/\beta-C_0}{2n}>0
\]
and apply \cref{app:osp:smoothing}. The resulting prior
$\mathcal D=\mathcal D_\varepsilon$ is product and atomless, has finite
first moments, and satisfies
\begin{align}
 \mathrm{CB}(\mathcal F,\mathcal D)
 &\le C_0+n\varepsilon
 =\frac{C_0+F_0/\beta}{2}\notag\\
 &<\frac{F_0}{\beta}
 \le\frac{\mathrm{FB}(\mathcal F,\mathcal D)}{\beta}.
 \label{app:osp:smoothed-gap}
\end{align}
For every admissible $\mathcal M$, Theorem~\ref{app:osp:simulation} bounds
its expected welfare by $\mathrm{CB}(\mathcal F,\mathcal D)$, so
\eqref{app:osp:smoothed-gap} proves \eqref{app:osp:bayesian-lower-bound}.
The same prior works for every $\mathcal M$, because $\varepsilon$ depends
only on $\mathcal F$, $\mathcal D_0$, and $\beta$.
 
For the pointwise statement, let
$w_{\mathcal M}(\mathbf v)=\mathbb E_\omega[\mathrm{SW}_{\mathcal M}(\mathbf v;\omega)]$.
All quantities are integrable, and \eqref{app:osp:bayesian-lower-bound}
gives
\[
 \mathbb E_{\mathbf X\sim\mathcal D}
 \left[\frac{f(\mathbf X)}{\beta}-w_{\mathcal M}(\mathbf X)\right]>0.
\]
Hence the expression inside the expectation is positive on a set of
positive $\mathcal D$-measure. Every profile in this set satisfies
\eqref{app:osp:pointwise-lower-bound}, and it has $f(\mathbf v)>0$ because
$0\le w_{\mathcal M}(\mathbf v)\le f(\mathbf v)$. The final assertions hold
because smoothing preserves identical marginals and strictly positive
values. Note that the construction changes only the prior: the family
$\mathcal F$ and its parameters $n$, $k$, and $d$ remain unchanged.
\end{proof}
 
\begin{corollary}[OSP lower bounds in $k$, $d$, and $n$]
\label{app:osp:lower-bound}
Fix $\gamma\in(0,1)$. In each of the three cases below, there are a
nonempty downward-closed family $\mathcal F\subseteq2^{[n]}$ with the stated
restriction and an i.i.d. atomless prior $\mathcal D$ on strictly positive
values such that every normalized universally OSP mechanism $\mathcal M$
satisfying the assumptions of Section~\ref{app:osp:model}, with type
domains $\mathbb R_{>0}$, obeys
\begin{equation}\label{app:osp:parameter-bayesian}
 \mathbb E_{\mathbf X\sim\mathcal D,\omega}[\mathrm{SW}_{\mathcal M}(\mathbf X;\omega)]
 <\frac{\mathrm{FB}(\mathcal F,\mathcal D)}{\beta},
\end{equation}
where $\beta$ is the factor given in that case. Moreover, for every such
$\mathcal M$, there is a profile $\mathbf v$ with $f(\mathbf v)>0$ such that
\begin{equation}\label{app:osp:parameter-pointwise}
 \mathbb E_\omega[\mathrm{SW}_{\mathcal M}(\mathbf v;\omega)]
 <\frac{f(\mathbf v)}{\beta}.
\end{equation}
The three cases are:
\begin{enumerate}
 \item For every sufficiently large integer $\bar k$, one can choose
   $\mathcal F$ with $k(\mathcal F)\le \bar k$ and
   \[
    \beta=\gamma\frac{\log\log \bar k}{\log\log\log \bar k}.
   \]
 \item For every sufficiently large integer $\bar d$, one can choose
   $\mathcal F$ with $d(\mathcal F)\le \bar d$ and
   \[
    \beta=\gamma\frac{\log\log \bar d}{\log\log\log \bar d}.
   \]
 \item For arbitrarily large integers $n$, one can choose
   $\mathcal F\subseteq2^{[n]}$ and
   \[
    \beta=\gamma\frac{\log n}{\log\log n}.
   \]
\end{enumerate}
Moreover, the first two lower bounds also hold in terms of the actual
parameters of $\mathcal F$: there are hard families with
$d=d(\mathcal F)\to\infty$ and $k=k(\mathcal F)\to\infty$ for which the same
prior satisfies \eqref{app:osp:parameter-bayesian} with both factors
\begin{equation}\label{app:osp:actual-parameter-factors}
 \beta_k=\gamma\frac{\log\log k}{\log\log\log k},
 \qquad
 \beta_d=\gamma\frac{\log\log d}{\log\log\log d}.
\end{equation}
For each fixed $\mathcal M$, a single profile satisfies
\eqref{app:osp:parameter-pointwise} with both $\beta_k$ and $\beta_d$.
Thus, even if the mechanisms know the hard prior, no such family of
mechanisms has a worst-case approximation guarantee of
$o(\log\log k/\log\log\log k)$, of $o(\log\log d/\log\log\log d)$, or of
$o(\log n/\log\log n)$, respectively.
\end{corollary}
 
\begin{proof}
For sufficiently large $t$, write
\[
 g(t)=\frac{\log\log t}{\log\log\log t},
 \qquad h(t)=\frac{\log t}{\log\log t}.
\]
For every sufficiently large $\bar k$, the main clock-auction lower bound in
\cref{sec:lower} provides a fixed family $\mathcal F$ with
$k(\mathcal F)\le \bar k$ and an i.i.d. finite-support prior
$\mathcal D_0$ on strictly positive values such that
\[
 \mathrm{FB}(\mathcal F,\mathcal D_0)
 >\gamma g(\bar k)\,
   \mathrm{CB}(\mathcal F,\mathcal D_0).
\]
Applying Theorem~\ref{app:osp:transfer} with $\beta=\gamma g(\bar k)$ proves
the first assertion, since smoothing preserves $\mathcal F$ and identical
marginals. For the second assertion, take $\bar k=\bar d$. The resulting
family satisfies $d(\mathcal F)\le k(\mathcal F)\le \bar d$, so its overlap
is at most $\bar d$, and its factor is $\gamma g(\bar d)$.
 
For the third assertion, the bidder-count version of the clock lower bound
provides arbitrarily large $n$ and fixed pairs $(\mathcal F,\mathcal D_0)$,
where $\mathcal D_0$ is an i.i.d. finite-support prior on strictly positive
values, such that
\[
 \mathrm{FB}(\mathcal F,\mathcal D_0)
 >\gamma h(n)\,\mathrm{CB}(\mathcal F,\mathcal D_0).
\]
Apply Theorem~\ref{app:osp:transfer} with $\beta=\gamma h(n)$. In all three
cases, the clock inequality is strict, so the transfer keeps the same
constant $\gamma$.
 
It remains to express the first two bounds in terms of the actual
parameters. Consider the clock instances indexed by $\bar k\to\infty$.
Their ratios $\mathrm{FB}/\mathrm{CB}$ exceed $\gamma g(\bar k)$ and
therefore tend to infinity. On the other hand, the clock-auction upper bound
proved in the main text is bounded whenever $d(\mathcal F)$ is bounded.
Consequently, the actual overlaps $d(\mathcal F)$ tend to infinity along
these instances, and so do the numbers $k(\mathcal F)\ge d(\mathcal F)$.
The function $g$ is increasing for all sufficiently large arguments: writing
$x=\log\log t$, the derivative of $x/\log x$ is $(\log x-1)/(\log x)^2$,
which is positive when $x>e$. Hence, for all sufficiently large $\bar k$,
\[
 g(d(\mathcal F))\le g(k(\mathcal F))\le g(\bar k).
\]
The smoothed prior obtained with the stronger factor $\gamma g(\bar k)$
therefore satisfies the Bayesian inequality with both
$\beta_k=\gamma g(k(\mathcal F))$ and $\beta_d=\gamma g(d(\mathcal F))$.
For each fixed mechanism, take a profile that witnesses the pointwise
inequality with factor $\gamma g(\bar k)$; by the same monotonicity, this
profile also witnesses both inequalities in the actual parameters. This
proves the final assertions.
\end{proof}

\section{Proof of Lemma \ref{lemma:tail-comp}}\label{app:tail-comp-proof}

In this section we prove the remaining lemma that completes our 32-approximation for disjoint maximal feasible sets.

Because groups are disjoint, the inequality in Lemma \ref{lemma:tail-comp} depends only on the group $G_j$. Thus, for the remainder of this section, we will fix an arbitrary group $G_j$, and suppress the subscript $j$ (i.e. we will refer to this group simply as $G$). Recall that we let $V = \max_{i \in G} v_i$ be the highest valued bidder in $G$, and that we let $v(G) = X + Y$ be the total welfare of group $G$, where $X$ and $Y$ are the sampled and unsampled welfare of $G$, respectively. We also assume that $V \neq 0$, as otherwise the lemma becomes immediate.

Fix $t > 0$. We distinguish between two main cases:

\begin{itemize}
    \item \textbf{Case 1. $V \ge t/6$.}
    \item \textbf{Case 2. $V < t/6$.}
\end{itemize}

\begin{lemma}\label{lem:tail-comp-case1}
    In Case 1, defined above, we have $\Pr[R \ge t/6] \ge \Pr[D \ge t]$.
\end{lemma}
\begin{proof}
    By Lemma~\ref{lemma: rev protection}, we have $\Pr\left[R \geq t/6\right] \geq \Pr\left[R \geq V\right]
\geq \frac{3}{4},$ since the largest valued bidder $V$ is unsampled by Auction~\ref{alg:learnedPrices} with probability $3/4$. On the other hand, since $v(G)=X+Y$, the event $D \geq t$ implies $X-6 Y-6 U\geq t$.
Since $U \geq 0$, we have $7X \geq t+6 v(G)$, or equivalently, $X \geq \frac{t + 6v(G)}{7}$. Therefore, by Markov's inequality and $\E\left[X\right]=3v(G)/8$, since bidders are sampled by Auction~\ref{alg:maxSample} independently with probability $p=3/8$, we have
\[
\Pr\left[D\geq t\right]
\leq
\Pr\left[X \geq \frac{t+6 v(G)}{7}\right] 
\leq
\frac{\frac{3}{8} \cdot 7v(G)}{t+6 v(G)}
\leq 
\frac{3}{8} \cdot \frac{7}{6}
= \frac{7}{16} < \frac{3}{4},
\]
Completing the proof.
\end{proof}

We now consider the more interesting case and divide Case 2 into two subcases, where again one of them is relatively easy.

\begin{itemize}
    \item \textbf{Subcase 2.1. Case 2 and $V > \frac{v(G) - t}{6}$.}
    \item \textbf{Subcase 2.2. Case 2 and $V \le \frac{v(G) - t}{6}$.}
\end{itemize}

\begin{lemma}\label{lem:tail-comp-case2.1}
    In Subcase 2.1, defined above, we have $\Pr[R \ge t/6] \ge \Pr[D \ge t]$.
\end{lemma}
\begin{proof}
    Note that we always have $D\leq v(G)-6 V$. Indeed, if a highest-valued bidder is sampled, then $U=V$; otherwise $Y\geq V$. Hence, if $V > \frac{v(G)-t}{6}$ then $D \leq v(G) - 6 V < t$. So, $\Pr\left[D\geq t\right]=0$. 
\end{proof}

\paragraph{Subcase 2.2.} In this subcase, we begin by identifying pairs of bidders with comparable values (i.e. bidders whose values lie in the same interval $\left[2^r, 2^{r+1}\right)$, for some $r \in \mathbb{Z}$). In Auction~\ref{alg:learnedPrices}, if one bidder in a given pair is sampled, the other bidder will be offered the price $2^r$ with positive probability (and they will accept this price if offered because their value is at least $2^r$). We call such a $2^r$ the \textit{pair price}. 

The above idea is formalized as follows. Order the values in group $G$ as $V=v_1 \geq v_2 \geq \cdots$ and let $h$ be the smallest index such that $\sum_{i=1}^{h} v_i \geq \frac{2}{3}t+4V$. Note that the prefix exists because the sum of the bidders values is $v(G)\geq t+6 V > \frac{2}{3}t + 4V$. By the minimality of $h$, $\sum_{i=1}^{h-1} v_i< \frac{2}{3}t+4V$. The goal will be to show the following lemma holds.

\begin{lemma}
\label{lemma:pair-extraction}
In Subcase~2.2, there exist $\ell \geq 2$ pairwise disjoint pairs
among the first $h$ bidders such that the two values in each pair
lie in the same dyadic interval $[2^r,2^{r+1})$, for some
$r \in \mathbb{Z}$. Additionally, let $B$ denote the sum
of their pair prices and $q^*$ the minimum pair price. Then, $\frac{t}{6} \leq B < \frac{t}{6}+q^*.$
\end{lemma}

We prove Lemma \ref{lemma:pair-extraction} constructively. Consider the geometrically increasing bins $\left[2^r,2^{r+1}\right)$ for $r \in \mathbb{Z}$. Within each bin, pair the prefix bidders falling in the same bin consecutively, leaving at most one bidder unpaired. If $n_r$ prefix bidders lie in bin $r$, this produces $\lfloor n_r/2\rfloor$ pairs. Recall that we call the lower endpoint of bin $r$ the pair price. So, each has pair price $2^r$. Then, summing over the values in each bin $\left[2^r, 2^{r+1}\right)$, gives a total pair price at least
\begin{align*}
\sum_{r:n_r>0} \left\lfloor\frac{n_r}{2}\right\rfloor 2^r \geq_{(1)} \sum_{r:n_r>0} \left(\frac{n_r}{2}-\frac{1}{2}\right) 2^r &= 
\frac{1}{2}\sum_{r:n_r>0} n_r 2^r - \frac{1}{2}\sum_{r:n_r>0} 2^r\\
&\geq_{(2)} \sum_{i=1}^{h} \frac{v_i}{4} - V \\
&\geq_{(3)} \frac{1}{4} \cdot \left(\frac{2}{3}t + 4 V\right) - V\\
&= \frac{t}{6},
\end{align*}
where $(1)$ uses $\left\lfloor\frac{n_r}{2}\right\rfloor \geq \frac{n_r}{2} - \frac{1}{2}$, $(2)$ uses the fact that a bidder $i$ in bin $r$ has value $v_i \leq 2^{r+1}$, and the geometric-series bound $\sum_{r:n_r>0} 2^r \leq \sum_{r \leq r_{\text{max}}} 2^{r} = 2^{r_{\text{max}}+1} \leq 2 V$, where $r_{\text{max}}$ is the largest $r$ with $n_r >0$.  $(3)$ uses the fact that $\sum_{i=1}^{h} v_i \geq \frac{2}{3}t+ 4V$. 

The above argument proves that finding $\ell$ disjoint pairs such that the sum of their pair prices is at least $t/6$ is possible. Now, we prove the desired lemma.

\begin{proof}[Proof of Lemma \ref{lemma:pair-extraction}]
We show that among the pairs constructed above, we can find $\ell \ge 2$ pairs satisfying the desired bound, i.e., $\frac{t}{6} \leq B < \frac{t}{6}+q^*,$ where $B$ denotes the sum of their pair prices and $q^*$ the minimum pair price. We greedily pick our $\ell$ pairs. Starting from the highest-price pair, i.e., the highest bin containing a pair ($\max\left\{r:n_r \geq 2\right\}$), select pairs until their total pair price first reaches $t/6$. Let $\ell$ be the number of selected pairs, $B$ their total pair price, and $q^*$ the smallest selected pair price. By the minimality of the selected collection, $B<\frac{t}{6}+q^*$. Additionally, note that every pair price is at most $V<t/6$, so $\ell\geq 2$ (note also that since the selected pairs use $2\ell$ prefix bidders, $h \geq 2\ell$).
\end{proof}

Next, using the selected pairs in Lemma \ref{lemma:pair-extraction}, we bound the probabilities in Lemma \ref{lemma:tail-comp}. To do so, we begin by two probabilistic claims that we use throughout.

\begin{claim}
\label{claim:small-mgf}
Let $\xi$ be a discrete random variable that takes value $1$ with probability $\frac{3}{8}$, and $-6$ otherwise. Then, for every $u\in[0,1]$, 
$\E\left[e^{\xi u/2}\right] \leq e^{-2u/5}$.
\end{claim}

\begin{proof}
Fix $u \in [0,1]$. Then, we have
\begin{align*}
    \E\left[e^{\xi u/2}\right] = \E\left[\left(e^{\xi/2}\right)^u\right] \leq \left(\E\left[e^{\xi/2}\right]\right)^u = \left(\frac{3}{8}e^{1/2} + \frac{5}{8}e^{-3}\right)^u \leq \left(e^{-2/5}\right)^u = e^{-2u/5},
\end{align*}
where the first inequality follows from Jensen's inequality since $f(x) = x^u$ is concave for $u \in [0,1]$.
\end{proof}

\begin{claim}
\label{claim:prefix}
Let $u_1 \geq \cdots \geq u_m \ge 1$, with $m \geq 3$. Independently let $\xi_i$ take value $1$ with probability $\frac{3}{8}$, and $-6$ otherwise. Call a coordinate $u_i$ sampled if $\xi_i = 1$. Let $U$ be the largest sampled coordinate, i.e., $U = \max_{i : \xi_i = 1} u_i$, or zero if no coordinate
is sampled. Then,
\begin{equation}
\E\left[\exp\left(
\frac{1}{2}\left[
\sum_{i=1}^m\xi_i u_i-6 U
\right]
\right)\right]
\leq
\exp\left(
\frac{1}{2} \sum_{i=1}^m u_i
-3 u_1
-\frac{9}{10}m
+\frac{1}{100}
\right).
\label{eq:prefix-moment}
\end{equation}
\end{claim}

\begin{proof}
Let $\alpha=\frac{5}{8}e^{-7/2}$, and  $F=\frac{3}{8}+\alpha$. First, note that we have $F = \frac{3}{8} + \frac{5}{8}e^{-7/2} < 0.4 < e^{-9/10}$. 
 
Let
\[
\Lambda = \frac{1}{2}\left[
\sum_{i=1}^m\xi_i u_i-6 U
\right] - \left[\frac{1}{2} \sum_{i=1}^m u_i
-3 u_1\right]
\]
denote the normalized exponent. Since $\frac{1}{2} \sum_{i=1}^m u_i - 3 u_1$ is deterministic, dividing both sides of \eqref{eq:prefix-moment} by $\exp\left(\frac{1}{2} \sum_{i=1}^m u_i - 3 u_1\right)$ shows that \eqref{eq:prefix-moment} is equivalent to
\begin{align}
\E\left[e^{\Lambda}\right] = \E\left[\exp\left(
\frac{1}{2}\left[
\sum_{i=1}^m\xi_i u_i-6 U
\right] - \left[\frac{1}{2} \sum_{i=1}^m u_i
-3 u_1\right]
\right)\right] \leq e^{-9m/10+1/100}.
\label{eq:normalized-goal}
\end{align}
The goal is therefore to show \eqref{eq:normalized-goal}. We refer to $\E[e^{\Lambda}]$ as the normalized expectation, and, for an event $\mathcal{E}$, to $\E[e^{\Lambda}\mathbf{1}_{\mathcal{E}}]$ as the normalized contribution of $\mathcal{E}$.
 
To prove this, we split according to the first sampled coordinate. For $r\in\{1,\ldots,m\}$, let $\mathcal{E}_r$ be the event that $\xi_1 = \cdots = \xi_{r-1} = -6$ and $\xi_r = 1$, i.e., that $r$ is the first sampled coordinate, and let $\mathcal{E}_0$ be the event that no coordinate is sampled. The events $\mathcal{E}_0, \mathcal{E}_1, \ldots, \mathcal{E}_m$ partition the sample space, so
\begin{equation}
\E\left[e^{\Lambda}\right] = \sum_{r=0}^m \E\left[e^{\Lambda}\mathbf{1}_{\mathcal{E}_r}\right],
\label{eq:event-split}
\end{equation}
and we bound each normalized contribution separately.
 
Fix $r\in\{1,\ldots,m\}$ and suppose that $\mathcal{E}_r$ occurs. Every sampled index is then at least $r$, and $u_1 \geq \cdots \geq u_m$, so $U = u_r$, i.e., $u_r$ is the largest sampled coordinate $u_i$.  Thus $u_1,\ldots,u_{r-1}$ are unsampled, $u_r$ is sampled, and the sampling decisions of $r+1,\ldots,m$ remain independent. On this event, we have
\[
\frac{1}{2}\left(
\sum_{i=1}^m\xi_i u_i-6 U
\right)
= -3\sum_{i<r}u_i +\frac{u_r}{2}
+\frac{1}{2}\sum_{i>r}\xi_i u_i
-3 u_r,
\]
since $\xi_i = 1$ when $u_i$ is sampled and $\xi_i = - 6$ when $u_i$ is unsampled. Thus, on $\mathcal{E}_r$, the normalized exponent $\Lambda$ satisfies
\begin{align*}
\nonumber
\frac{1}{2}\left(
\sum_{i=1}^m\xi_i u_i-6 U
\right) - \left(\frac{1}{2} \sum_{i=1}^m u_i
-3 u_1 \right)
&=-3\sum_{i<r}u_i +\frac{u_r}{2} +\frac{1}{2}\sum_{i>r}\xi_i u_i
-3 u_r
-\left(\frac{1}{2}\sum_{i=1}^m u_i
-3 u_1
\right)\\
&=
-\frac{7}{2}\sum_{i<r} u_i
-3 u_r +3 u_1+\frac{1}{2}\sum_{i>r}(\xi_i-1)u_i,
\end{align*}
where the left-hand side is exactly $\Lambda$. The first three terms on the right-hand side are deterministic. If $r=1$, we trivially have $-\frac{7}{2}\sum_{i<r}u_i -3 u_r +3 u_1 = 0$. Otherwise, for $r>1$, we have
\begin{align*}
-\frac{7}{2}\sum_{i<r}u_i -3 u_r +3 u_1
=
-\frac{1}{2} u_1 -\frac{7}{2}\sum_{i=2}^{r-1}u_i
-3 u_r.
\end{align*}
Since every $u_i\geq 1$,
\begin{align*}
-\frac{1}{2} u_1 -\frac{7}{2}\sum_{i=2}^{r-1}u_i -3u_r
\leq -\frac{1}{2} -\frac{7(r-2)}{2}-3
= -\frac{7}{2}(r-1).
\end{align*}
Since for $r = 1$ both sides of the following inequality are zero, we conclude that for every $r \in \{1, \ldots, m\}$,
\begin{align}
-\frac{7}{2}\sum_{i<r}u_i -3 u_r +3 u_1 \leq -\frac{7}{2}(r-1).
\label{eq:penalty-inequality}
\end{align}

The probability that coordinates $1,\dots,r-1$ are unsampled and coordinate $r$ is sampled is exactly $\Pr[\mathcal{E}_r] = \left(5/8\right)^{r-1} \cdot 3/8$, since each coordinate is sampled independently with probability $3/8$. Combining this probability with the preceding exponential penalty of \eqref{eq:penalty-inequality} gives
\[
\left(5/8\right)^{r-1} \cdot 3/8 \cdot e^{-7(r-1)/2} =
\frac{3}{8} \cdot
\left(
\frac{5}{8} \cdot e^{-7/2}
\right)^{r-1} = \frac{3}{8}\alpha^{r-1}.
\]
 
It remains to account for coordinates $i>r$.  For such a coordinate,
its contribution to the normalized exponential is $e^{(\xi_i-1)u_i/2}$. Taking expectation, we have
\begin{align*}
\E\left[e^{(\xi_i-1)u_i/2}\right] =
\frac{3}{8}+\frac{5}{8}e^{-7u_i/2}
\leq \frac{3}{8}+\frac{5}{8}e^{-7/2} = F,
\end{align*}
where the inequality uses $u_i\geq 1$ for each $i$, as $e^{-7u_i/2}$ is decreasing in $u_i$.
 
Formally, by the expression for $\Lambda$ on $\mathcal{E}_r$ and \eqref{eq:penalty-inequality}, we have, pointwise,
\[
e^{\Lambda}\mathbf{1}_{\mathcal{E}_r}
\leq e^{-7(r-1)/2}\,\mathbf{1}_{\mathcal{E}_r}\prod_{i>r} e^{(\xi_i-1)u_i/2}.
\]
The indicator $\mathbf{1}_{\mathcal{E}_r}$ depends only on $\xi_1, \ldots, \xi_r$, and the $i$-th factor of the product depends only on $\xi_i$. Since the later sampling decisions are independent of each other and of $\xi_1, \ldots, \xi_r$, the expectation of the right-hand side factors, and so the total normalized contribution of the event that $r$ is the first sampled coordinate is therefore at most
\begin{equation}
\E\left[e^{\Lambda}\mathbf{1}_{\mathcal{E}_r}\right]
\leq e^{-7(r-1)/2}\Pr[\mathcal{E}_r]\prod_{i>r}\E\left[e^{(\xi_i-1)u_i/2}\right]
\leq
\frac{3}{8}\alpha^{r-1} \cdot \prod_{i> r} F = \frac{3}{8}\alpha^{r-1} \cdot F^{m-r},
\label{eq:first-r-contribution}
\end{equation}
where the empty product (for $r = m$) equals $1$.
 
Summing \eqref{eq:first-r-contribution} over
$r=1,\ldots,m$ gives
\begin{align}
\sum_{r=1}^m
\frac{3}{8}\alpha^{r-1}F^{m-r} =
(F-\alpha)
\sum_{r=1}^m
\alpha^{r-1}F^{m-r} =
F^m-\alpha^m.
\label{eq:first-r-sum}
\end{align}

It remains to consider the event $\mathcal{E}_0$ that no coordinate is sampled. This event has probability $(5/8)^m$, and on this event $U = 0$ and $\xi_i = -6$ for every $i$, so $\Lambda = -3\sum_{i=1}^m u_i - \left(\frac{1}{2}\sum_{i=1}^m u_i - 3u_1\right)$ is deterministic. Its normalized contribution is therefore
\begin{align*}
\E\left[e^{\Lambda}\mathbf{1}_{\mathcal{E}_0}\right]
=
(5/8)^m
\exp\left(-\frac{7}{2}\sum_{i=1}^m u_i +3 u_1\right)
= (5/8)^m \exp\left(-\frac{u_1}{2} -\frac{7}{2}\sum_{i=2}^m u_i\right).
\end{align*}
Since every $u_i\ge1$,
\begin{align*}
-\frac{u_1}{2} -\frac{7}{2}\sum_{i=2}^m u_i
\leq -\frac{1}{2}-\frac{7}{2}(m-1) = -\frac{7}{2}m+3.
\end{align*}
Thus the no-sample contribution is at most
\begin{align}
(5/8)^m e^{-7m/2+3} &= \alpha^m e^{3}.
\label{eq:no-sample-contribution}
\end{align}
 
Combining \eqref{eq:event-split}, \eqref{eq:first-r-sum} and
\eqref{eq:no-sample-contribution}, the normalized expectation is at
most
\begin{align}
F^m-\alpha^m+\alpha^m e^{3}
= F^m\left[1+\left(\frac{\alpha}{F}\right)^m
\left(e^{3}-1\right)\right]
\leq F^m \left[1+\left(\frac{\alpha}{F}\right)^m e^{3}
\right].
\label{eq:prefix-final-bracket}
\end{align}
 
Since $F=3/8+\alpha\geq 3/8$, and since $0 < \alpha < F$, we have $0 < \alpha/F < 1$, so $(\alpha/F)^m \leq (\alpha/F)^3$ as $m \geq 3$. Therefore,
\begin{align*}
\left(\frac{\alpha}{F}\right)^m e^{3}
\leq \left(\frac{\alpha e}{F}\right)^3
\leq \left(\frac{8\alpha e}{3}\right)^3=
\left(\frac{5}{3}\right)^3 e^{-15/2} < \frac{1}{100}.
\end{align*}

Consequently,
\[
F^m\left[1+\left(\frac{\alpha}{F}\right)^m e^{3}\right]
\leq F^m \left[1+1/100\right] \leq F^m e^{1/100} \leq e^{-9m/10+1/100},
\]
where the second inequality uses $1+x \leq e^{x}$, and the final inequality uses $F^m\leq e^{-9m/10}$, which follows from $0 < F < e^{-9/10}$, as shown above. Hence the normalized expectation is at most $e^{-9m/10+1/100}$. This proves \eqref{eq:normalized-goal}, which, as we noted at the beginning of the proof, is equivalent to proving \eqref{eq:prefix-moment}.
\end{proof}

\begin{lemma}
\label{lemma:H-tail}
In Subcase 2.2, consider the $\ell \ge 2$ pairwise disjoint pairs of bidders as in Lemma~\ref{lemma:pair-extraction}. We have
\begin{equation}
\Pr\left[D\geq t\right] \leq
\exp\left(-\frac{9}{5}\ell + \frac{\frac{1}{10}t  - \frac{2}{5}v(G) +\frac{3}{5}V}{v_{h}} + \frac{91}{100}\right).
\label{eq:Htail-simple}
\end{equation}
\end{lemma}

\begin{proof}
For each bidder $i\in G$, let $\xi_i = 1$ if $i$ is sampled in Auction~\ref{alg:maxSample}, and $-6$ otherwise. Then $D = \sum_{i\in G}\xi_i v_i-6 U$, where recall that $U$ is the value of the highest sampled bidder. Let $U_{\rm pre}$ denote the largest sampled value among $v_1,\ldots,v_{h-1}$, or zero if none of these bidders is sampled. Then,  $U\geq U_{\mathrm{pre}}$ (these are equal unless the largest sampled value lies outside of the prefix, in which case $U_{\mathrm{pre}} = 0$ while $U$ may be positive). So, we have
\begin{align}
e^{D/(2v_{h})} &= \exp\left(
\frac{1}{2v_{h}} \cdot \left[\sum_{i\in G}\xi_i v_i-6 U\right]
\right) \nonumber\\
&=\exp\left(
\frac{1}{2v_{h}} \cdot \left[\sum_{i= 1}^{h-1}\xi_i v_i-6 U\right]
\right) \exp\left(
\frac{1}{2v_{h}} \cdot \left[\sum_{i\geq h}\xi_i v_i\right]
\right) \nonumber\\
&\leq
\exp\left(
\frac{1}{2}\left[
\sum_{i=1}^{h-1}\xi_i\frac{v_i}{v_{h}}
-6\frac{U_{\mathrm{pre}}}{v_{h}}
\right]
\right)
\exp\left(
\frac{1}{2}\sum_{i\geq h}\xi_i\frac{v_i}{v_{h}}
\right),
\label{eq:split-mgf}
\end{align}
where the third line uses $U \geq U_{\mathrm{pre}}$. The two factors depend on disjoint sets of sampling decisions and are therefore independent. We bound them separately. First, for the prefix, apply Claim~\ref{claim:prefix} with $u_i=\frac{v_i}{v_{h}}$ and $m=h-1$. Indeed, $u_1 \geq \cdots\geq u_{h-1} \geq 1$, and
$h-1\geq 3$ because $\ell \geq 2$ and $h \geq 2\ell$. Moreover, $u_1=\frac{V}{v_{h}}$. Thus
\begin{align}
\E\left[\exp\left(\frac{1}{2}\left[\sum_{i=1}^{h-1}\xi_i\frac{v_i}{v_{h}}-6\frac{U_{\mathrm{pre}}}{v_{h}}
\right]\right)\right]
&=\E\left[\exp\left(\frac{1}{2}\left[\sum_{i=1}^{h-1} \xi_i u_i-6\frac{U_{\mathrm{pre}}}{v_{h}}\right]\right)\right] \nonumber\\
&\leq \exp\left(\frac{1}{2}\sum_{i=1}^{h-1}\frac{v_i}{v_{h}} -
3\frac{V}{v_{h}}-\frac{9}{10}m +\frac{1}{100}\right)
\label{eq:prefix-factor}
\end{align}
where the second line uses Claim~\ref{claim:prefix}. 

For the second term in \eqref{eq:split-mgf}, first note that for every $i\geq h$, we have $v_i/v_{h} \in [0,1]$. Hence Claim~\ref{claim:small-mgf} gives $\E\left[e^{\xi_i v_i/(2 v_{h})}\right]
\leq e^{-2v_i/(5v_{h})}$. Thus independence gives,
\begin{align}
\E\left[\exp\left(
\frac{1}{2}\sum_{i\geq h}\xi_i\frac{v_i}{v_{h}}
\right)\right] =
\prod_{i\geq h}
\E\left[
e^{\xi_i v_i/(2v_{h})}
\right]
\leq \exp\left(-\frac{2}{5v_{h}}\sum_{i\geq h}v_i\right).
\label{eq:tail-factor}
\end{align}
Then, combining \eqref{eq:split-mgf},
\eqref{eq:prefix-factor}, and \eqref{eq:tail-factor}, we obtain
\begin{align*}
\E[e^{D/(2v_{h})}]
&\leq
\exp\left(\frac{\frac{1}{2}\sum_{i=1}^{h-1} v_i  -
3 V - \frac{2}{5}\sum_{i\geq h}v_i}{v_{h}}-\frac{9}{10}\left(h-1\right)+\frac{1}{100}\right)\\
&=\exp\left(\frac{\frac{9}{10} \sum_{i=1}^{h-1} v_i -\frac{2}{5} \sum_{i} v_i -3 V
}{v_{h}}-\frac{9}{10}\left(h-1\right) + \frac{1}{100}\right)\\
&<\exp\left(\frac{\frac{9}{10}\left(\frac{2}{3}t + 4 V\right) -\frac{2}{5} \sum_{i} v_i -3 V
}{v_{h}}-\frac{9}{10}\left(2\ell-1\right) + \frac{1}{100}\right) \\
&=\exp\left(-\frac{9}{5}\ell + \frac{\frac{3}{5}t  - \frac{2}{5}v(G) +\frac{3}{5}V}{v_{h}} + \frac{91}{100} \right)
\end{align*}
where the third line uses $\sum_{i=1}^{h-1} v_i < \frac{2}{3}t + 4V$ from the minimality of $h$ and $h \geq 2\ell$, and the last line  combines like terms. Thus, Markov inequality gives
\begin{align*}
\Pr\left[D\geq t\right] = \Pr\left[e^{D/(2v_{h})} \geq e^{t/(2v_{h})}\right] \leq \frac{\E\left[e^{D/(2v_{h})}\right]}{e^{t/(2v_{h})}} &\leq \exp\left(-\frac{9}{5}\ell + \frac{\frac{3}{5}t  - \frac{2}{5}v(G) +\frac{3}{5}V}{v_{h}} + \frac{91}{100} - \frac{t}{2v_h}\right)\\
&= \exp\left(-\frac{9}{5}\ell + \frac{\frac{1}{10}t  - \frac{2}{5}v(G) +\frac{3}{5}V}{v_{h}} + \frac{91}{100} \right).
\end{align*}
\end{proof}

\begin{lemma}
\label{lemma:L-tail}
In Subcase 2.2, consider the $\ell \ge 2$ pairwise disjoint pairs of bidders as in Lemma~\ref{lemma:pair-extraction}. We have 
\begin{equation}
\Pr\left[R\geq t/6\right] \geq
\exp\left[-\frac{9}{5}\ell+\frac{-\frac{1}{6}v(G)-\frac{1}{18}t}{v_{h}}-\frac{1}{6}
\right].
\label{eq:Ltail}
\end{equation}
\end{lemma}

\begin{proof} Let $B$ denote the sum of pair prices in Lemma \ref{lemma:pair-extraction} and $q^*$ be the minimum pair price. Thus, we have $\frac{t}{6} \leq B < \frac{t}{6}+q^*.$

Let $\mathcal{E}_\ell$ be the event that exactly one endpoint of every selected pair in $\ell$ enters the sample of Auction~\ref{alg:learnedPrices}. When the event $\mathcal{E}_\ell$ occurs, call the sampled endpoint of each selected pair its witness and the unsampled endpoint its target. This proof shows that $\mathcal{E}_\ell$ occurs with sufficient probability and generates enough welfare to prove the statement of the lemma.

First, note that since both members of each pair lie in the same bin $\left[2^r, 2^{r+1}\right)$ for some $r \in \mathbb{Z}$, we have
\begin{equation}
\Pr\left[\mathcal{E}_\ell\right] = \left[2\frac{1}{4}(1-\frac{1}{4})\right]^\ell = (3/8)^\ell,
\label{eq:witness-event}
\end{equation}
since bidders are sampled independently with probability $1/4$.

Now, let $a_r$ be the number of selected pairs with pair price $2^r$ (that is $\ell = \sum_r a_r$). On $\mathcal{E}_\ell$, each such pair consists of one sampled \emph{witness} and one unsampled \emph{target}. Thus, for every $r$, there are at least $a_r$ witnesses in bin $r$ and $a_r$ targets that can afford $2^r$. In this case, each target at level $2^r$ receives price $2^r$ with probability at least $a_r 2^r/W$, independently across targets, where $W$ is the total rounded welfare of the sampled agents, as defined in Auction~\ref{alg:learnedPrices}. Hence, conditional on $\mathcal{E}_\ell$ and the complete sample, every target at level $2^r$ receives its desired price with probability at least $a_r 2^r/W$. Now, recall that $Z$ is the accepted-price revenue in $G$ immediately after the learned offers. Let $T$ denote the complete sampled set and write $W = W(T)$. Then, since the offered prices are independent across targets, we have
\[
\Pr\left[Z\geq B\mid\mathcal{E}_\ell ,T\right]
\geq \prod_{r:a_r>0}
\left(\frac{a_r 2^r}{W(T)}\right)^{a_r}
=
\left(\prod_{r:a_r>0}(a_r 2^r)^{a_r}\right)W(T)^{-\ell},
\]
where we use $\ell=\sum_r a_r$. Thus, the first term is independent of $W$ and we can use the tower rule to write
\begin{align}
\Pr\left[Z\geq B\mid\mathcal{E}_\ell \right]
=\E\left[\Pr\left[Z\geq B\mid\mathcal{E}_\ell ,T\right] \mid \mathcal{E}_\ell\right] &\geq \left(\prod_{r:a_r>0}(a_r 2^r)^{a_r}\right) \E\left[W^{-\ell} \mid \mathcal{E}_\ell\right] \nonumber\\
&\geq \prod_{r:a_r>0}(a_r 2^r)^{a_r} \cdot \left(\E\left[W \mid\mathcal{E}_\ell\right]\right)^{-\ell},
\label{eq:cond.-prob.-Z}
\end{align}
where the final line uses Jensen's inequality since $w^{-\ell}$ is convex for $\ell > 0$. Next, let $v(G)_{\mathrm{rd}}$ be the sum of the rounded-down prices of the bidders. For every selected pair of pair price $2^r$, both endpoints have rounded value $2^r$. Thus the selected pairs contribute exactly $2B$ to $v(G)_{\mathrm{rd}}$. Conditional on $\mathcal{E}_\ell$, exactly one endpoint of each pair is sampled, so these pairs contribute exactly $B$ to $W$. Every bidder outside the selected pairs remains independently sampled with probability $1/4$. Hence
\begin{align}
\E\left[W\mid\mathcal{E}_\ell\right] 
= B+\frac{1}{4}\left(v(G)_{\mathrm{rd}}-2B\right)
=v(G)_{\mathrm{rd}}/4+B/2
\leq v(G)/4+B/2,
\label{eq:W-expectation}
\end{align}
where the inequality follows from the fact that the unrounded welfare $v(G)$ is at least as large as the rounded down welfare $v(G)_{\mathrm{rd}}$. Combining, \eqref{eq:witness-event}, \eqref{eq:cond.-prob.-Z}, \eqref{eq:W-expectation}, we obtain
\begin{align*}
\Pr\left[Z\geq B\right] \geq \Pr\left[Z \geq B \mid \mathcal{E}_\ell\right] \cdot \Pr\left[\mathcal{E}_\ell\right]
&\geq
\left(\prod_{r:a_r>0}(a_r 2^r)^{a_r}\right)
\left(v(G)/4+B/2\right)^{-\ell} \cdot \left(3/8\right)^{\ell}\\
&=
\prod_{r:a_r>0}\left(\frac{3 a_r 2^r}{2 v(G)+4B}\right)^{a_r}.
\end{align*}
It suffices to lower bound this quantity. For ease of notation, let
\[
K = \sum_{r:a_r>0} a_r \log\frac{2v(G)+4B}{3a_r 2^r}.
\]
That is, $\Pr\left[Z \geq B\right] \geq e^{-K}$. To upper bound $K$, we note that $\log x \leq c + \frac{x}{e^{c+1}}$ for any $x > 0$ and $c \in \mathbb{R}$ (since the function $g(x) = c + \frac{x}{e^{c+1}} - \log x$ has a local minimum at $x = e^{c+1}$, for which $g(x) = 0$, and $g$ is convex). Then, letting $c = \frac{9}{5}$ and applying this inequality to each term of the summation, we have
\allowdisplaybreaks
\begin{align*}
K = \sum_{r:a_r>0} a_r
\log\frac{2 v(G)+4B}{3 a_r 2^r} 
&\leq_{(1)}
\sum_{r:a_r>0} a_r \left(\frac{9}{5}+\frac{1}{e^{9/5+1}} \cdot
\frac{2 v(G)+4B}{3 a_r 2^r}\right)\\
&=_{(2)} \frac{9}{5}\ell + \frac{1}{e^{14/5}} \frac{2v(G)+4B}{3} \sum_{r:a_r>0} 2^{-r}\\
&\leq_{(3)} \frac{9}{5}\ell + \frac{2v(G)+4B}{3e^{14/5}} \cdot \frac{2}{q^*}\\
&\leq_{(4)} \frac{9}{5}\ell + \frac{4v(G)+8B}{3e^{14/5} \cdot q^*}\\
&\leq_{(5)} \frac{9}{5} \ell + 
\frac{v(G)}{12q^*} + \frac{B}{6q^*},
\end{align*}
where $(1)$ follows from $\log x \leq c + \frac{x}{e^{c+1}}$ with $c=\frac{9}{5}$, $(3)$ follows from the fact that $q^*$ is the smallest selected pair price and the occupied pair prices are distinct powers of $2$, all at least $q^*$, and $(5)$ follows from $\frac{4}{3e^{14/5}}<\frac{1}{12}$. Thus, we have
\begin{align}
K \leq \frac{9}{5} \ell+ \frac{v(G)}{12q^*} + \frac{B}{6q^*} \leq \frac{9}{5}\ell+ \frac{v(G)}{6v_h} + \frac{t}{18v_h} + \frac{1}{6}
\label{eq:final-K-bound},
\end{align}
where the second inequality uses $q^*\geq \frac{v_{h}}{2}$ and $B<\frac{t}{6}+q^*$ by Lemma~\ref{lemma:pair-extraction}. So, we conclude
\[
\Pr\left[R \geq t/6\right] \geq \Pr\left[Z \geq t/6\right] \geq \Pr\left[Z \geq B\right] \geq e^{-K} \geq \exp\left(-\frac{9}{5}\ell + \frac{-v(G)/6 - t/18}{v_h} - \frac{1}{6}\right),
\]
where the first inequality follows from the definition of $R$ given above Lemma~\ref{lemma: rev protection}, and the second inequality follows from $B \geq t/6$.
\end{proof}

We are now ready to complete the proof of Subcase 2.2.

\begin{lemma}\label{lem:tail-comp-case2.2}
    In Subcase 2.2, defined above, we have $\Pr[R \ge t/6] \ge \Pr[D \ge t]$.
\end{lemma}
\begin{proof}
    By Lemmas~\ref{lemma:pair-extraction}, \ref{lemma:H-tail}, and ~\ref{lemma:L-tail}, there exists a prefix of the ordered bidders in $G$, from which we can select $\ell$ pairs, whose members both have value at least $v_h$, such that 
\begin{equation}
\Pr\left[D\geq t\right] \leq \exp\left[-\frac{9}{5}\ell + \frac{\frac{1}{10}t  - \frac{2}{5}v(G) +\frac{3}{5}V}{v_{h}} + \frac{91}{100}\right].
\label{eq:H-final}
\end{equation}
and
\begin{equation}
\Pr[R\geq t/6] \geq \exp\left[-\frac{9}{5} \ell +
\frac{-\frac{1}{6}v(G)-\frac{1}{18}t}{v_h}-\frac{1}{6}\right].
\label{eq:L-final}
\end{equation}
It remains only to show that the exponent in \eqref{eq:H-final} is no larger than the exponent in \eqref{eq:L-final}. Equivalently, after simplifying, it suffices to show $
\frac{7}{30}v(G)-\frac{7}{45}t- \frac{3}{5}V
\geq \frac{323}{300}v_{h}$. Therefore,
\begin{align*}
\frac{7}{30}v(G)-\frac{7}{45}t- \frac{3}{5}V
&\geq
\frac{7}{30}(t+6V)
-\frac{7}{45}t - \frac{3}{5} V=
\frac{7}{90}t+\frac{4}{5}V > \frac{19}{15}V \geq \frac{19}{15}v_{h} > \frac{323}{300} v_h,
\end{align*}
where the first inequality uses $v(G) \geq t + 6 V$, and the second inequality uses  $t/6 > V \geq v_{h}$.  Thus the exponent in \eqref{eq:L-final} is at least the exponent
in \eqref{eq:H-final}, and consequently $\Pr\left[R\geq t/6\right] \geq \Pr\left[D\geq t\right].$
\end{proof}

Therefore, we are done with the proof of Lemma ~\ref{lemma:tail-comp}.
\begin{proof}[Proof of Lemma~\ref{lemma:tail-comp}]
The proof follows from Lemma \ref{lem:tail-comp-case1}, Lemma \ref{lem:tail-comp-case2.1}, and Lemma \ref{lem:tail-comp-case2.2}.
\end{proof}

\section{Improving the Approximation Factor to 19 for Disjoint Sets}
\label{app:disjoint-nineteen}

With two changes to the sampling rates and a finer geometric rounding grid, the auction in \Cref{sec:disjoint} achieves a $19$-approximation. The main change to \Cref{app:tail-comp-proof} is to pair consecutive bidders in value order. 

\subsection{The component auctions and the reduction}

In \maxSample~(\Cref{sec:max-sample}), sample each bidder
with probability $p=2/5$ in place of $3/8$. \Cref{lemma: max sample guarantee} holds for every realized sample. The winning group $G_J$ maximizes $X_j$ and contributes at least $Y_J+U_J$. In \learnPrices~(\Cref{sec:learned-prices}), use $\sigma=1/3$ in place of $1/4$ and round positive values down to powers of $b=11/8$. Thus $q(v)=b^{\lfloor\log_b v\rfloor}$ for $v>0$ and $q(0)=0$.
In \Cref{eq:price-dist-sum,eq:price-counts,eq:price-probabilities}, a level $b^r$ receives probability $c_{j,r}b^r/W_j$ when $W_j>0$ (recall $c_{j,r}=|\{i\in T\cap G_j:q(v_i)=b^r\}|$). \Cref{lemma: rev protection} still gives $\LPAwelfare \geq \max_j R_j$, and a highest-valued bidder remains active whenever she is unsampled at the start of \initializedWFCA. Hence, $\Pr\left[R_j \geq V_j\right]\geq 2/3$.

In the reduction of \Cref{sec:combined-auction}, set $\lambda=19/5$ and $D_j=X_j-\lambda(Y_j+U_j)$. The new form of \Cref{lemma:tail-comp} is, for every group $G_j$ and  $t > 0$,
\[
  \Pr\left[R_j \geq t/\lambda\right] \geq \Pr\left[D_j\geq t\right].
\]
Write $D_{\max}=\max_j D_j$. \Cref{prop:global-reduction}
compares $X_J$ with the sample from an optimal group, then uses independence across groups to integrate the local tail bound. This gives
\[
 \lambda\E\left[\MSGAwelfare\right] \geq p f(v)-\E\left[D_{\max}\right]
 \qquad \text{and} \qquad
 \lambda\E\left[\LPAwelfare\right] \geq \E\left[(D_{\max})_+\right].
\]
The fair coin in \textsc{Disjoint} therefore gives
$\mathbb E[\mathrm{SW}]\ge p f(v)/(2\lambda)=f(v)/19$. Thus, as before, it remains to prove this local comparison.

\subsection{The local tail comparison}

Fix one group and $t>0$ and suppress the group index. The first two lemmas in \Cref{app:tail-comp-proof} are virtually unchanged. For \Cref{lem:tail-comp-case1} (\textbf{Case 1}), if $V \geq t/\lambda$, then
$\Pr\left[R \geq t/\lambda\right] \geq 2/3$. On $D\geq t$ we have $\left(1+\lambda\right) X \geq t+\lambda v(G)$, so Markov's inequality gives $\Pr\left[D \geq t\right] \leq p\left(1+1/\lambda\right)=48/95<2/3$. For \Cref{lem:tail-comp-case2.1} (\textbf{Subcase 2.1}), the deterministic bound $D \leq v(G)-\lambda V$ makes the event $D \geq t$ impossible when $v(G)<t+\lambda V$. It remains to resolve \textbf{Subcase 2.2}, where $0<V<t/\lambda$ and $v(G) \geq t +\lambda V$.

\paragraph*{Selecting the pairs \Cref{lemma:pair-extraction}} This is the most significant change from the proof in \Cref{app:tail-comp-proof}. Order the positive values $V=v_1 \geq v_2 \geq \cdots$, pair consecutive bidders, and give pair $(2a-1,2a)$ price $q(v_{2a})$. Take the first $\ell$ pairs whose total price $B$ reaches $t/\lambda$. Such a sequence of pairs exists since the total pair price is 
\[
\sum_a q(v_{2a}) \geq \frac{1}{b}\sum_a v_{2a}
\geq \frac{v(G)-V}{2b}
\geq \frac{t+(\lambda-1)V}{2b}
> \frac{t}{\lambda},
\]
where the first inequality uses $q\left(v_{2a}\right) \geq v_{2a}/b$, the second inequality uses $v(G) = \sum_i v_i  \leq V+2\sum_a v_{2a}$, the third inequality uses the Subcase 2.2 assumption $v(G)\geq t+\lambda V$, and the final inequality uses $\lambda > 2b$. Each price is at most $V<t/\lambda$,
so $\ell\ge2$. Let $q_*=q\left(v_{2\ell}\right)$ and $P=\sum_{i<2\ell}v_i$. Stopping at the first crossing of $t/\lambda$ gives
\[
 t/\lambda \leq B<t/\lambda+q_*,\qquad
 P<V+2bt/\lambda,\qquad
 P_{\rm rd}:=\sum_{i<2\ell}q(v_i)\leq q(V)+2t/\lambda .
\]
Indeed, each odd-indexed value after $v_1$ is bounded by the preceding even-indexed value, and the first $\ell-1$ pair prices sum to less than $t/\lambda$. If $c$ selected pairs straddle different bins, the lower members of each pair must occupy distinct bins with prices between $q_*$ and $V/b$. Thus
$c\le 1+\log_b \left(V/v_{2\ell}\right)$.

\paragraph*{The upper tail of $D$ (\Cref{claim:small-mgf,claim:prefix} and \Cref{lemma:H-tail}).} These proofs are essentially the same as the corresponding proofs in \Cref{app:tail-comp-proof} with modified parameters. Use $\theta=183/250$, $\kappa=7/50$, $\tau=\theta +\kappa=109/125$, and $\varepsilon=3/2000$. For a sampled bidder let $\xi=1$, and otherwise let $\xi=-\lambda$. We have the following two bounds:
\[
 p e^\theta+(1-p)e^{-\lambda\theta}<0.86886<e^{-\kappa} \qquad \text{and}
 \qquad
 \left(\frac{1-p}{p}\right)^3 e^{-(2\lambda+3)\theta}<0.001441<\varepsilon .
\]
The first proves an analog of \Cref{claim:small-mgf}:  $\E\left[e^{\theta\xi u}\right]\leq e^{-\kappa u}$ for $0\leq u\leq 1$ by concavity of $x^u$. In \Cref{claim:prefix} it also gives $p+\left(1-p\right)e^{-(1+\lambda)\theta}\leq e^{-\tau}$. The second is also used to prove a version of \Cref{claim:prefix}: it bounds the correction from an empty sample on the first $2\ell-1 \geq 3$ bidders (analog of the computation in \Cref{eq:no-sample-contribution,eq:prefix-final-bracket} and the concluding inequalities). Applying the prefix and suffix bounds followed by exponential Markov, as in
\Cref{lemma:H-tail}, gives
\begin{equation}
 \Pr\left[D\geq t\right]\leq
 \exp\!\left(-2\tau\ell-
 \frac{\theta t+\kappa v(G)+\lambda\theta V-\tau P}{v_{2\ell}}
 +\tau+\varepsilon\right).
 \label{eq:disjoint-nineteen-upper}
\end{equation}

\paragraph*{The probability of recovering the deficit (\Cref{lemma:L-tail}).} This proof makes use of the new pairing scheme described above. Recall that we are interested in the event that exactly one of the members of the pair is sampled. For a pair in which both members lie in a single bin, either point can be the sampled witness. For a pair straddling two bins, require the lower valued member to be sampled so that it supplies the pair price, which the higher valued member can pay (recall that across bin-pairing was not used in the proof in \Cref{app:tail-comp-proof}). Since there are $c$ bin-straddling pairs, the probability of these orientations is $\left(2\sigma(1-\sigma)\right)^\ell 2^{-c}$. Conditional on this event, the witnesses contribute exactly $B$ to $W$. The selected pairs have total rounded value at least $2B$, so
$\E\left[W\mid\text{these orientations}\right] \leq M:=\sigma v_{\rm rd}(G)+(1-2\sigma)B$, where $v_{\rm rd}(G)=\sum_i q(v_i)$ is the rounded down welfare of the group.

Let $a_r$ count the pairs priced at $q_*b^r$ for $r\ge0$. The independent offers and Jensen's inequality in \Cref{eq:cond.-prob.-Z} give
$\Pr\left[R \geq t/\lambda\right]\geq\Pr\left[Z\geq B\right]\geq e^{-K-c\log 2}$, where
\[
 K=\sum_{r:a_r>0}a_r\log\frac{M}{2\sigma(1-\sigma)\,a_r q_*b^r}.
\]
The sharper estimate needed in place of \Cref{eq:final-K-bound} is
\[
 K\leq 2\tau\ell+\frac{\eta v_{\rm rd}(G)+\chi B}{q_*},
\]
where $\eta=\frac{99}{1000}$ and $\chi=\frac{1}{4}+\eta=\frac{349}{1000}$. To see that this holds, note that letting $\nu_r=a_r q_*b^r/B$ and $Q=e^{-2\tau}M/\left(2\sigma(1-\sigma)B\right)$, we have
\[
 K-2\tau\ell=\frac{B}{q_*}\sum_{r:a_r>0}b^{-r}\nu_r\log(Q/\nu_r).
\]
To bound the right hand side, we first note that $b^{-r}\nu_r\log(Q/\nu_r) \leq \frac{\nu_r}{4}+\frac Qe\,b^{-r}e^{-b^r/4}$. This can be seen from the fact that the function $h(u) := b^{-r}u\log(Q/u)-u/4$, for $u \geq 0$ is concave and is maximized at $u_{*} = Qe^{-1-b^r/4}$ which gives $h\left(u_{*}\right) = b^{-r}u_{*}$. Thus,
\begin{align*}
 K-2\tau\ell=\frac{B}{q_*}\sum_{r:a_r>0}b^{-r}\nu_r\log(Q/\nu_r) \leq \frac{B}{q_*}\sum_{r:a_r>0}\left(\frac{\nu_r}{4}+\frac Qe\,b^{-r}e^{-b^r/4} \right) \leq \frac{B}{4q_*}
+\frac{B}{q_*}\frac Qe\sum_{r\ge0}b^{-r}e^{-b^r/4},
\end{align*}
where the final inequality uses $\sum_r\nu_r=1$. Next, recall that $\sigma = 1/3$, which implies
\[
Q=\frac{3}{4} e^{-2\tau}\frac{v_{\rm rd}(G)+B}{B}.
\]
Thus, the coefficient of $v_{\rm rd}(G)/q_*$ is at most
\[
 \frac{3}{4}e^{-1-2\tau}
 \sum_{r\ge0}b^{-r}e^{-b^r/4}<0.0985<\eta .
\]
This follows from a numerical check since the sum is less than $2.042$, by summing $r=0,\ldots,9$ and bounding the rest by $b^{-10}e^{-b^{10}/4}/(1-b^{-1})$. The extra $B/\left(4q_{*}\right)$ makes the coefficient of $B/q_*$ larger than this by $1/4$, giving the stated $\chi$.

\paragraph*{Comparing the exponents (\Cref{lem:tail-comp-case2.2}).} This proof mimics the version given in \Cref{app:tail-comp-proof} with the sharper bounds given above and an additional numerical check. 

The modified \Cref{lemma:H-tail} gives $\Pr\left[D\geq t\right]\leq e^{E_D}$, where
\[
E_D=-2\tau\ell+ \frac{\tau P-\theta t-\kappa v(G)-\lambda\theta V}{v_{2\ell}} +\tau+\varepsilon.
\]
The modified \Cref{lemma:L-tail} gives $\Pr\left[R\geq t/\lambda\right]\geq e^{E_R}$, where
\[
E_R=-2\tau\ell-\frac{\eta v_{\rm rd}(G)+\chi B}{q_*}-c\log 2.
\]
Therefore, it suffices to show $E_D\leq E_R$. Canceling $-2\tau\ell$ and multiplying by $v_{2\ell}>0$, this is equivalent to
\begin{equation}
\tau P+\frac{v_{2\ell}}{q_*}(\eta v_{\rm rd}(G)+\chi B) +v_{2\ell}(\tau+\varepsilon+c\log 2)
\;\leq\; \theta t+\kappa v(G)+\lambda\theta V.
\label{eq:equivalent-ineq-final-comp}
\end{equation}
We first bound the left-hand side of this inequality. Since $q_*\geq v_{2\ell}/b$ and $B<t/\lambda+q_*$, we have
\[
\frac{v_{2\ell}}{q_*}(\eta v_{\rm rd}(G)+\chi B)
\leq b\eta v_{\rm rd}(G)+\frac{b\chi}{\lambda}t+\chi v_{2\ell}.
\]
For the prefix terms, we note $v(G)-v_{\rm rd}(G) \geq P-P_{\rm rd}$ since the rounding loss from the whole group is at least as large as the rounding loss from the prefix. Using $\tau>b\eta$ and applying the two prefix bounds $P < V + 2bt/\lambda$ and $P_{\mathrm{rd}} \leq q(V) + 2t/\lambda$, we obtain
\[
\begin{aligned}
\tau P+b\eta v_{\rm rd}(G)
&\leq b\eta v(G)+(\tau-b\eta)P+b\eta P_{\rm rd}\\
&\leq b\eta v(G)+(\tau-b\eta)\left(V+\frac{2bt}{\lambda}\right) +b\eta\left(V+\frac{2t}{\lambda}\right)\\
&=b\eta v(G)+\tau V+\frac{2b[\tau-\eta(b-1)]}{\lambda}\,t.
\end{aligned}
\]
Finally, since the crossing bound gives $c \leq 1+\log_b \left(V/v_{2\ell}\right)$, we have
\[
\frac{v_{2\ell}(\tau+\varepsilon+\chi+c\ln 2)}{V}
\leq \frac{\tau+\varepsilon+\chi+\ln 2+\frac{\ln 2}{\ln b} \cdot\ln \left(V/v_{2\ell}\right)}{V/v_{2\ell}}.
\]
Let $x= V/v_{2\ell} \geq 1$ and $\alpha=\tau+\varepsilon+\chi+\ln 2$. The derivative of the right-hand side with respect to $x$ is $(\log_b 2-\alpha-\left(\log_b 2\right)\ln x)/x^2$, so its maximum on $x \geq 1$ occurs at $x=e^{1-\alpha/\left(\log_b 2\right)}\approx 1.12737$. The maximum is then $\left(\log_b 2\right) e^{\alpha/\left(\log_b 2\right)-1}<1.931<97/50$. Thus setting $\zeta=97/50$, we have $v_{2\ell}\left(\tau+\varepsilon+\chi+c\ln 2\right) \leq \zeta V$.  Combining these estimates, the right-hand side of \Cref{eq:equivalent-ineq-final-comp} minus its left-hand side is at least
\[
\left(\theta-\frac{2b[\tau-\eta(b-1)]+b\chi}{\lambda}\right)t
+(\kappa-b\eta)v(G)+(\lambda\theta-\tau-\zeta)V.
\]
Now use the two defining inequalities of \textbf{Subcase 2.2}. After inserting the parameters, the preceding display bounds the scaled exponent gap $v_{2\ell}(E_R-E_D)$ from below by
\[
\frac{49}{32000}t+\frac{31}{8000}v(G)-\frac{19}{625}V \geq \frac{49}{32000}t+\frac{31}{8000} \left(t+\lambda V\right)-\frac{19}{625}V = \frac{173}{32000}t-\frac{627}{40000}V,
\]
where the first inequality uses $v(G) \geq t + \lambda V$. Since $V<t/\lambda$, we obtain
\[
\frac{173}{32000}t-\frac{627}{40000}V
> \left(\frac{173}{32000}-\frac{627}{40000\lambda}\right)t = \frac{41t}{32000}>0.
\]
This proves \Cref{eq:equivalent-ineq-final-comp}, hence $E_D\leq E_R$. Consequently,
\[
\Pr\left[D\geq t\right]\leq e^{E_D}\leq e^{E_R}\leq \Pr\left[R\geq t/\lambda\right].
\]
This proves the local comparison
in \textbf{Subcase~2.2} and completes the $19$-approximation.

\end{document}